\newif\ifarxiv\arxivtrue 
\arxivtrue

\newif\ifsubmit   
\submitfalse 

\newif\ifappendix 
\appendixfalse 

\ifarxiv
\documentclass[acmsmall,screen,nonacm]{acmart} 
\else
\documentclass[acmsmall,screen,review,nonacm]{acmart}
\fi

\usepackage{microtype}
\usepackage{graphicx}
\usepackage{hyperref}
\usepackage{color}
\usepackage{mathpartir}
\usepackage{stackrel}
\usepackage{stmaryrd}
\usepackage{wrapfig,subcaption}
\usepackage{relsize}
\usepackage{thmtools}
\usepackage{thm-restate}
\usepackage{pgf,pgfrcs}
\usepackage{algpseudocode}

\acmConference[Short Name]{Full Conference Name}{Date}{Location}

\newif\ifextra
\extratrue
\newtheorem{observe}{Observation}

\ifsubmit
\renewcommand\footnotetextcopyrightpermission[1]{} 

\fi

\ifarxiv
\renewcommand\footnotetextcopyrightpermission[1]{} 

\fi

\newcommand{\ta}[1]{\textcolor{blue}{\textit{(TA: {#1})}}}
\newcommand{\ab}[1]{\textcolor{red}{\textit{(AB: {#1})}}}

\begin{document}

\newtheorem{remark}[theorem]{Remark} 

\ifsubmit
\title{Semantic Reasoning About Probabilistic Correlations}
\else
\title{Semantic Reasoning About Probabilistic Correlations\\
\small{[Version of \today.]}}
\fi

\ifsubmit
\else
\author{Torben Amtoft}
\affiliation{\institution{Kansas State University}\country{USA}}

\author{Anindya Banerjee}
\affiliation{\institution{Dartmouth College}\country{USA}}
\fi

\newcommand{\dom}[1]{\mathit{dom}(#1)}
\newcommand{\fromtoset}[2]{\{{#1}\ldots{#2}\}}
\newcommand{\bldset}[3]{\ensuremath{\{{#1}_{{#2}}\ \mid\ {#2} \in {#3}}\}}
\newcommand{\Conf}{\ensuremath{{\mathcal C}}}
\newcommand{\Store}{\ensuremath{{\mathcal S}}}
\newcommand{\Value}{\ensuremath{{\mathcal V}}}
\newcommand{\Traces}{\ensuremath{{\mathcal T}}}
\newcommand{\Valid}[2]{\ensuremath{{#1} \rightarrow {#2}}}
\newcommand{\stotwo}[4]{\ensuremath{\{{#1} \mapsto {#2},\; {#3} \mapsto {#4}\}}}
\newcommand{\occurtr}[4]{{#1}\models_{@{#2}}^{\#{#3}}{#4}}
\newcommand{\occurtrout}[5]{{#1}\models_{@{#2}\rightarrow{#3}}^{\#{#4}}{#5}}
\newcommand{\occurtrin}[5]{{#1}\models_{@{#2}\leftarrow{#3}}^{\#{#4}}{#5}}

\newcommand{\mubsk}[3]{\ensuremath{\mu_{{#2}}^{{#3}}({#1})}}
\newcommand{\mubs}[2]{\ensuremath{\mu_{{#2}}({#1})}}
\newcommand{\musk}[2]{\ensuremath{\mu_{{#1}}^{{#2}}}}
\newcommand{\mus}[1]{\ensuremath{\mu_{{#1}}}}
\newcommand{\mubsko}[4]{\ensuremath{\mu_{{#2}\rightarrow{#3}}^{{#4}}({#1})}}
\newcommand{\mubski}[4]{\ensuremath{\mu_{{#2}\leftarrow{#3}}^{{#4}}({#1})}}

\newcommand{\mueq}[3]{\mu(\{{#1}_{{#2}}\ \mid\ {#2} \in {#3}\})}
\newcommand{\mueqi}[3]{\mu({#1}_{{#2}} = {#3})}
\newcommand{\mueqii}[5]{\mu({#1}_{{#2}} = {#3},\;{#1}_{{#4}} = {#5})}
\newcommand{\mueqiii}[7]{\mu({#1}_{{#2}} = {#3},\;{#1}_{{#4}} = {#5},\;{#1}_{{#6}} = {#7})}

\newcommand{\mugeq}[3]{\mu(\{\geq\,{#1}_{{#2}}\ \mid\ {#2} \in {#3}\})}
\newcommand{\mugeqi}[3]{\mu({#1}_{{#2}} \geq {#3})}
\newcommand{\mugeqii}[5]{\mu({#1}_{{#2}} \geq {#3},\;{#1}_{{#4}} \geq {#5})}
\newcommand{\mugeqiii}[7]{\mu({#1}_{{#2}} \geq {#3},\;{#1}_{{#4}} \geq {#5},\;{#1}_{{#6}} \geq {#7})}
\newcommand{\mupgeq}[3]{\mu'(\{\geq\,{#1}_{{#2}}\ \mid\ {#2} \in {#3}\})}
\newcommand{\mupgeqi}[3]{\mu'({#1}_{{#2}} \geq {#3})}
\newcommand{\mupgeqii}[5]{\mu'({#1}_{{#2}} \geq {#3},\;{#1}_{{#4}} \geq {#5})}
\newcommand{\mupgeqiii}[7]{\mu'({#1}_{{#2}} \geq {#3},\;{#1}_{{#4}} \geq {#5},\;{#1}_{{#6}} = {#7})}

\newcommand{\expec}[2]{\mathsf{E}_{{#1}}[{#2}]}
\newcommand{\srinivrel}[2]{\,\stackrel{{#1}\hspace*{3mm}{#2}}{\longrightarrow}\,}

\newcommand{\indpdqk}[4]{_{@#1}^{\#{#2}}\models \mathsf{Indpd}({#3},\,{#4})}
\newcommand{\indpdq}[3]{_{@#1}\models \mathsf{Indpd}({#2},\,{#3})}
\newcommand{\indpdqks}[3]{_{@#1}^{\#{#2}}\models \mathsf{Indpd}({#3})}
\newcommand{\indpdqs}[2]{_{@#1}\models \mathsf{Indpd}({#2})}

\newcommand{\posdqk}[4]{_{@#1}^{\#{#2}}\models \mathsf{Cor}^{+}({#3},\,{#4})}
\newcommand{\posdq}[3]{_{@#1}\models \mathsf{Cor}^{+}({#2},\,{#3})}
\newcommand{\posdqks}[3]{_{@#1}^{\#{#2}}\models \mathsf{Cor}^{+}({#3})}
\newcommand{\posdqs}[2]{_{@#1}\models \mathsf{Cor}^{+}({#2})}

\newcommand{\negdqk}[4]{_{@#1}^{\#{#2}}\models \mathsf{Cor}^{-}({#3},\,{#4})}
\newcommand{\negdq}[3]{_{@#1}\models \mathsf{Cor}^{-}({#2},\,{#3})}
\newcommand{\negdqks}[3]{_{@#1}^{\#{#2}}\models \mathsf{Cor}^{-}({#3})}
\newcommand{\negdqs}[2]{_{@#1}\models \mathsf{Cor}^{-}({#2})}

\newcommand{\fij}[2]{\ensuremath{f_{{#1}}^{{#2}}}}
\newcommand{\Ajr}[2]{\ensuremath{A_{{#2}}^{{#1}}}}
\newcommand{\ucorr}{$\mathsf{U}$}
\newcommand{\uneg}{$\mathsf{U}$-negative}
\newcommand{\upos}{$\mathsf{U}$-positive}
\newcommand{\uindpd}{$\mathsf{U}$-independence}
\newcommand{\ecorr}{$\mathsf{E}$}
\newcommand{\eneg}{$\mathsf{E}$-negative}
\newcommand{\epos}{$\mathsf{E}$-positive}
\newcommand{\eindpd}{$\mathsf{E}$-independence}

\newcommand{\semb}[1]{[\![{#1}]\!]}
\newcommand{\choiceC}[4]{_{{#1} \in {#2}}\| {#3} : {#4}}
\newcommand{\choiceCt}[3]{{#1}\ \|_{{#2}}\ {#3}}

\newcommand{\transition}[3]{{#1}_{{#2} \rightarrow {#3}}}
\newcommand{\trconc}{\rightsquigarrow}
\newcommand{\lasttr}{\mathsf{last}}
\newcommand{\trqk}[2]{\mathsf{Tr}_{{#1}}^{{#2}}}
\newcommand{\muqk}[2]{\mu_{{#1}}^{{#2}}}

\newcommand{\corrEneg}[2]{\mathsf{NegE}({#1},{#2})}
\newcommand{\corrEpos}[2]{\mathsf{PosE}({#1},{#2})}
\newcommand{\corrUneg}[2]{\mathsf{NegU}({#1},{#2})}
\newcommand{\corrUpos}[2]{\mathsf{PosU}({#1},{#2})}
\newcommand{\presEneg}[2]{\mathsf{PresNegE}({#1},{#2})}
\newcommand{\presEpos}[2]{\mathsf{PresPosE}({#1},{#2})}
\newcommand{\presUneg}[2]{\mathsf{PresNegU}({#1},{#2})}
\newcommand{\presUpos}[2]{\mathsf{PresPosU}({#1},{#2})}

\begin{abstract}
The article investigates probabilistic correlations (negative correlation, positive correlation, and probabilistic independence) between variables of probabilistic programs, and how to reason semantically about preservation of correlations across loop iterations. We present two definitions of probabilistic correlation: one, \ucorr-correlation, replaces equality with inequality ($\leq$ for negative correlation, $\geq$ for positive correlation) in the standard definition of probabilistic independence; another, \ecorr-correlation, is based on expected values and is a special case of the standard notion of negative association. We explore relationships between the two definitions: we provide conditions where one holds but the other doesn't, as well as conditions under which the definitions coincide. 

Our key example involves the correctness of Srinivasan's sampling process (SSP).
Surprisingly, while \uneg\ correlation will eventually be established by SSP,
it may be temporarily violated as one step of SSP may \emph{not} preserve 
\uneg\ correlation. On the other hand, 
we prove that each step of SSP \emph{does} preserve \eneg\ correlation,
which is thus a loop invariant of a probabilistic program representing the process,
and which at termination coincides with \uneg\ correlation.

We represent a probabilistic program, in particular SSP, 
as a transition system with a trace semantics 
that transforms distributions in every step.
Hence our proof that SSP establishes negative correlation is 
semantics-based and thus complements extant mathematical proofs 
of SSP based on probability theory.
We give broadly applicable conditions for when commands will preserve
negative and/or positive correlation. 
In general, our concepts and results may thus facilitate semantic reasoning 
about how program variables are correlated in probabilistic programs.


\end{abstract}

\maketitle

\section{Introduction}
\label{sec:intro}

This article investigates correlations between random variables in probabilistic programs. Correlations encompass properties such as negative correlation (the article's primary focus), positive correlation, and probablistic independence. Negative correlation, a property of a set of random variables, roughly says that if one variable assumes a high value, other variables assume low values. In other words, variables ``grow in opposite directions''. Positive correlation roughly says that if one variable assumes a high value, so do other variables: the variables ``grow in the same direction''. Finally, independence means that the variables are unrelated: a change in one does not affect others.

Negative correlation must be established in many contexts such as verification of sampling algorithms, verification of properties of probabilistic data structures (hash tables, graphs), proofs of Chernoff bounds, and generation of level set distributions~\cite{DubhashiJR07,BaoGHT22}. Our key example (Section~\ref{sec:srinivasan})
is the specification, implementation, and analysis of Srinivasan's sampling process (SSP)~\cite{Srinivasan01}. In SSP a random subset (of cardinality $q$) of elements is selected from a set (of cardinality $m$). SSP is an instance of generation of a \emph{level set} distribution where the process generates an output distribution that is concentrated on the event that any selected set has cardinality $q$. SSP satisfies negative correlation: given that some variables have been picked to be in the selected set, it is less likely that other variables have been picked. We present SSP in pseudocode as a probabilistic program containing a loop and establish negative correlation as loop invariant. A second example we analyze is the Balls and Bins process; this entails throwing balls into, say, $m$ bins with the counts of balls stored in variables $x_i,\cdots,x_m$. At the end of every throw, there is negative correlation between the variables: if one variable has a high value --hence incremented often-- others must have low values.

We advance two definitions of correlations: \ucorr-correlation and \ecorr-correlation. \ucorr-correlation generalizes probabilistic independence, replacing equality in its standard definition with inequality ($\leq$ for negative correlation, $\geq$ for positive correlation). \ecorr-correlation, on the other hand, considers expected values; it is a special case of 
the usual notion of negative association.

Accordingly, our main contributions are:
\begin{description}
\item[(A)]
We investigate two notions of correlation, and their relationships (Section~\ref{sec:def-corr}).
\item[(B)]
We give a semantics-based proof that SSP satisfies its specification (Section~\ref{sec:preserveE-Srinivasan}).
\item[(C)]
We present conditions for correlations to be \emph{preserved} across loop iterations (Section~\ref{sec:preserve}). 
\end{description}
SSP's correctness proof as well as proofs of preservation of correlations rely on modelling a probabilistic program as a transition system (Section~\ref{subsec:transitions}) with an associated trace semantics (Section~\ref{subsec:traces}).

Apropos (A), examples (and accompanying technical results) demonstrate how the two notions of correlation are related. A distribution may have \uneg\ correlation between a set of random variables but fail to have \eneg\ correlation, and vice versa. One therefore seeks conditions under which the two notions coincide. It turns out (Section~\ref{subsec:relateE-U}) that such is the case if the set of values of random variables is restricted to $\{0,1\}$, or when there are only two variables where each variable can assume only two values. Moreover, when the values are non-negative, \uneg\ correlation is stronger. 

Apropos (B), we establish that SSP satisfies \eneg\ correlation, by proving that it is a loop invariant that is preserved by each step of SSP. We further show that \uneg\ correlation is \emph{not} necessarily preserved by one step of SSP; but when SSP terminates, \eneg\ and \uneg\ correlation coincide because all random values in SSP are then restricted to $\{0,1\}$.
Such a semantics-based proof complements extant mathematical proofs 
of SSP based on probability theory, though the exact scope of our results may differ 
and are in fact incompatible with what is shown in \cite{DubhashiJR07} in that we
do \emph{not} consider \emph{conditional} correlation but \emph{do} 
allow SSP to pick pairs randomly (rather than by a predefined order).

Apropos (C), our conditions 
for preservation of \ucorr-correlation (Section~\ref{subsec:preserveU}) 
are applicable in many common situations, and enjoy (Section~\ref{subsec:frame})
a \emph{frame property}: if a
command $C$ satisfies the conditions to preserve correlation between a given set of variables
then $C$ will also preserve correlation between a larger set of variables
provided that $C$ does not modify the extra variables.
On the other hand, if the number of loop iterations depends on a random choice
then the conditions for preservation of \ucorr-correlation are no longer applicable (Section~\ref{subsec:random-guard}).

In summary, the article  provides a number of concepts and results that may facilitate semantic reasoning about how variables are correlated in a probabilistic program. Proofs of key technical results appear in \ifextra Appendix~\ref{app:proofs}\fi.

\section{Motivating Examples}

\subsection{Preliminaries}
We assume that the set $\Value$ of possible values is a subset of the integers
that has a least element (and thus only a finite number of negative values). 
A \emph{state}, ranged over by $s$, is a function from
a finite number of program variables into $\Value$.
\begin{quote}
We often represent a state $s$ over program variables $x_1 \ldots x_m$
as an $m$-tuple $t$ where for all
$i \in \fromtoset{1}{m}$, with $t(i)$ denoting the $i$'th component of $t$,
we have $s(x_i) = t(i)$.
\end{quote}
We shall reason about correlations between two or more program variables.
The notion of a correlation is with respect to a given 
probability distribution $\mu$, a function that maps each state into a real number
in $[0,1]$, 
and thus assigns a probability $\mu(s)$
to each state $s$. 
With $B$ a set of states we define
\[
\mu(B) = \sum_{s \in B} \mu(s)
\]
and demand that $\mu(U) = 1$ with $U$ the universe of states.
(If $\mu(U) < 1$ we will call $\mu$ 
a \emph{subprobability} distribution.)
\begin{definition}
\label{def:mu-var}
With $x_1,x_2,\ldots,x_m$ the program variables,
for $i \in \fromtoset{1}{m}$ and value $a_i$ we write $\mu(x_i = a_i)$
for $\sum_{s\ \mid\ s(x_i) = a_i} \mu(s)$,
and for $I \subseteq \fromtoset{1}{m}$ and values
$\{a_i\ \mid\ i \in I\}$ we write
$\mu(\{x_i = a_i\ \mid\ i \in I\})$ for
$\sum_{s\ \mid\ \forall i \in I: s(x_i) = a_i} \mu(s)$. 
\end{definition}
Viewing a probability distribution as a state-valued 
random variable, cf.~\cite{JerebS25}, we may define
the expected value of a program variable 
$x_i$ wrt.~a probability distribution $\mu$,
written $\expec{\mu}{x_i}$, as
\[
\expec{\mu}{x_i} = 
\sum_{a_i \in \Value} \left( a_i \cdot \mu(x_i = a_i) \right)
\]
which is well-defined in that
the sum converges due to the assumption that $\Value$ contains
only finitely many negative values.
\ifextra
Observe that
\[
\sum_{a \in \Value}
\left( a \cdot \mu(x_i = a) \right)
=
\sum_{a \in \Value}
\left( a \cdot \sum_{s\ \mid\ s(x_i) = a} \mu(s) \right)
=
\sum_{a \in \Value}
\sum_{(s\; \mid\; s(x_i) = a)} \left( s(x_i) \cdot \mu(s) \right)
=
\sum_{s} \left( s(x_i) \cdot \mu(s) \right)
\]
and hence 
$\expec{\mu}{x_i}$
may alternatively be defined as
\begin{equation}
\label{eq:altE}
\expec{\mu}{x_i} =
\sum_{s} \left( s(x_i) \cdot \mu(s) \right)
\end{equation}
\fi

\subsection{Examples of Correlations}
\begin{table}[htbp]
\centering

\begin{subtable}[t]{0.3\textwidth}
\centering\small
\begin{tabular}{ccr}
\toprule
$x_1$ & $x_2$ & $\mu_N(x_1,x_2)$ \\
\midrule
1 & 1 & 0.1 \\
1 & 2 & 0.4 \\
2 & 1 & 0.4 \\
2 & 2 & 0.1 \\
\bottomrule
\end{tabular}
\caption{$\mu_N$}
\end{subtable}
\hfill
\begin{subtable}[t]{0.3\textwidth}
\centering\small
\begin{tabular}{ccr}
\toprule
$x_1$ & $x_2$ & $\mu_P(x_1,x_2)$ \\
\midrule
1 & 1 & 0.4 \\
1 & 2 & 0.1 \\
2 & 1 & 0.1 \\
2 & 2 & 0.4 \\
\bottomrule
\end{tabular}
\caption{$\mu_P$}
\end{subtable}
\hfill
\begin{subtable}[t]{0.3\textwidth}
\centering\small
\begin{tabular}{ccr}
\toprule
$x_1$ & $x_2$ & $\mu_I(x_1,x_2)$ \\
\midrule
1 & 1 & 0.25 \\
1 & 2 & 0.25 \\
2 & 1 & 0.25 \\
2 & 2 & 0.25 \\
\bottomrule
\end{tabular}
\caption{$\mu_I$}
\end{subtable}

\vspace{1em}

\begin{subtable}[t]{0.3\textwidth}
\centering\small
\begin{tabular}{ccr}
\toprule
$x_1$ & $x_2$ & $\mu_4(x_1,x_2)$ \\
\midrule
0 & 0 & 0.25 \\
0 & 1 & 0.15 \\
0 & 2 & 0.1 \\
1 & 0 & 0.15 \\
1 & 1 & 0.15 \\
1 & 2 & 0.05 \\
2 & 0 & 0.1 \\
2 & 1 & 0.05\\
2 & 2 & 0\\
\bottomrule
\end{tabular}
\caption{$\mu_4$}
\end{subtable}
\hspace{1cm}
\begin{subtable}[t]{0.3\textwidth}
\centering\small
\begin{tabular}{cccr}
\toprule
$x_1$ & $x_2$ & $x_3$ & $\mu_5(x_1,x_2,x_3)$ \\
\midrule
1 & 1 & 1 & 0.20 \\
1 & 1 & 2 & 0.15 \\
1 & 2 & 1 & 0.15 \\
1 & 2 & 2 & 0.10 \\
2 & 1 & 1 & 0.15 \\
2 & 1 & 2 & 0.10 \\
2 & 2 & 1 & 0.10 \\
2 & 2 & 2 & 0.05 \\
\bottomrule
\end{tabular}
\caption{$\mu_5$}
\end{subtable}

\caption{Five example joint probability distributions.}
\label{tab:five-dist}
\end{table}

\begin{example}
\label{ex:simple-neg}
Let us consider a probability distribution $\mu_N$ specified by Table~\ref{tab:five-dist}(a)
which should (cf.~Definition~\ref{def:mu-var}) be read as saying, e.g., that
$\mu_N(x_1 = 2,x_2 = 1)$, that is
the combined probability of states $s$ with $s(x_1) = 2$
and $s(x_2) = 1$, is $0.4$.
From the above specification we further infer, e.g., that
$\mu_N(x_1 = 2)$, that is
the combined probability of
states $s$ with $s(x_1) = 2$, is $0.4 + 0.1 = 0.5$.

We would expect that $x_1$ and $x_2$ are \emph{negatively} correlated wrt.~$\mu_N$,
because a high value of $x_1$ makes it \emph{less} likely that $x_2$ has a high
value (and vice versa), for example (with $\mid$ denoting conditional
probabilities)
\[
\mu_N(x_2 = 2\ \mid\ x_1 = 2) = \frac{0.1}{0.4 + 0.1} = 
0.2 < 0.5 = \mu_N(x_2 = 2).
\]
\end{example}

\begin{example}
\label{ex:simple-pos}
Consider the probability distribution $\mu_P$ given by Table~\ref{tab:five-dist}(b).
We would expect that $x_1$ and $x_2$ are \emph{positively} correlated wrt.~$\mu_P$,
because a high value of $x_1$ makes it \emph{more} likely that $x_2$ has a high
value, and vice versa.
\end{example}

\begin{example}
\label{ex:simple-indpd}
Consider the probability distribution $\mu_I$ given by Table~\ref{tab:five-dist}(c).
We would expect that $x_1$ and $x_2$ are \emph{independent} wrt.~$\mu_I$,
because a high value of $x_1$ makes it neither more nor less likely
that $x_2$ has a high value.

\end{example}
Let us now address situations with more than two values (Example~\ref{ex:3vals-neg}), or more than two program variables (Example~\ref{ex:3vars-neg}).
\begin{example}
\label{ex:3vals-neg}
Consider the probability distribution $\mu_4$ given by Table~\ref{tab:five-dist}(d).
We would expect that $x_1$ and $x_2$ are negatively correlated
wrt.~$\mu_4$, because a high value of $x_1$ makes it less likely that
$x_2$ has a high value, and vice versa.
\end{example}

\begin{example}
\label{ex:3vars-neg}
Consider the probability distribution $\mu_5$ given by Table~\ref{tab:five-dist}(e).
We would expect that $x_1$, $x_2$ and $x_3$ are negatively correlated
wrt.~$\mu_5$, because a high value of some of the program variables appears to make it less likely
that the remaining variables have high values. 
\end{example}

The conclusions of Examples~\ref{ex:3vals-neg} and \ref{ex:3vars-neg} may appear unjustified: based on which inequalities do we claim negative correlation?
In Section~\ref{sec:def-corr} we shall present two definitions of
positive/negative correlation
and show that according to both,
the probability distributions
of Examples~\ref{ex:3vals-neg}, \ref{ex:3vars-neg}, and \ref{ex:simple-neg}
have negative correlation whereas the probability distribution
in Example~\ref{ex:simple-pos} has positive correlation.

\subsection{Examples of Correlation Preservation}
\label{subsec:corr-pres}

\begin{example}
\label{ex:addc}
We would expect that an (unconditional) assignment
$x_i \leftarrow x_i + c$, with $c$ a (positive or negative) constant, 
will preserve
any existing (positive or negative) correlation,
because a state with a ``high'' value of $x_i$
will be transformed by the assignment into a state with a
value of $x_i$ that is still (relatively) ``high''.
For example, if $x_i$ was considered ``high'' before because it was
11 with the possible values of $x_i$ ranging from 4 to 12, then after 
the assignment $x_i \leftarrow x_i - 3$, $x_i$ will still be considered
``high'' as it has value 8 with the possible
values ranging from 1 to 9.
\end{example}

\begin{example}
\label{ex:add-or-sub}
Now consider a command which (for $p$ with $0 < p < 1$)
\begin{enumerate}
\item
with probability $p$ adds 1 to each of $x_1$ and $x_2$
\item
with probability $1-p$ subtracts 1 from each of $x_1$ and $x_2$.
\end{enumerate}
We shall write such a command as
\[
\choiceCt{x_1,x_2 \leftarrow x_1+1,x_2+1}{p}{x_1,x_2 \leftarrow x_1 - 1, x_2 - 1}
\]
We would expect that command to \emph{preserve} a \emph{positive} correlation
between $x_1$ and $x_2$. To show preservation one can \emph{assume} positive correlation between $x_1$ and $x_2$ before execution, and \emph{establish} positive correlation between them after execution. Accordingly: if $x_1$ is ``high'' afterwards, then 
\begin{itemize}
\item
$x_1$ was already high before and therefore 
(given that we assumed positive correlation holds before)
 it is likely that also $x_2$ was high before. 
\item
it is likely that choice (1) was made and thus $x_2$ was made even higher.
\end{itemize}
This establishes positive correlation between $x_1$ and $x_2$ after execution.
\end{example}

\begin{example}[Balls and Bins]
\label{ex:balls-bins}
Assume that we have $m$ bins (each having an unbounded capacity), 
and repeatedly take a ball (from an unbounded supply) and throw it
into a random bin, 
where for each $i \in \fromtoset{1}{m}$, 
the probability of throwing the ball into bin $i$ is given by 
a real number $p_i$ with $p_i \geq 0$, such that
$\sum_{i = 1}^m p_i = 1$.

Along the way, we keep track
(in the program variables
$x_1 \ldots x_m$)  of the number of balls in each bin.
This can be implemented by the pseudocode
\begin{algorithmic}
\label{alg:balls-bins}
\State $x_1 \ldots x_m \leftarrow 0$ 
\While{true} 
\State $i \leftarrow$ 
random element in $\fromtoset{1}{m}$ where $i$ is chosen with probability
$p_i$ 
\State $x_i \leftarrow x_i + 1$
\EndWhile
\end{algorithmic}

We would expect that after each throw,
the resulting probability distribution
has negative correlation between $x_1,\ldots,x_m$, because if
one program variable is ``high'', that program variable 
has been incremented ``often''
and therefore other program variables have been incremented less often, 
thus likely to be ``low''.
\end{example}
The reasoning of in particular 
Examples~\ref{ex:add-or-sub} and \ref{ex:balls-bins} 
may appear ad hoc,
but in Section~\ref{sec:preserve} we shall establish general results 
about correlation preservation applicable to the above examples:
for Example~\ref{ex:addc}, preservation of correlation
is stated in Example~\ref{ex:single-preserveU}
(and when the constant $c$ is non-negative also in
Proposition~\ref{prop:add-nonneg-preservesE});
for Example~\ref{ex:add-or-sub}, preservation of
positive correlation is stated 
in Example~\ref{ex:add-or-sub-preserveUpos}
(and also in Example~\ref{ex:add-or-sub-preserveEpos});
for Example~\ref{ex:balls-bins}, preservation of negative correlation is stated 
in Example~\ref{ex:balls-bins-preserve-Uneg}
(and also in Proposition~\ref{prop:balls-bins-preserve-Eneg}).

\section{Semantics}
\label{sec:semantics}
As stated in Section~\ref{sec:intro}, a main goal of this article
is to reason about the preservation of correlations,
and hence we need to reason about
the transformation of probability distributions.
This will be done in the context of transition systems
where control transfers between certain
{\em control points}. (Often there is only one control point,
as in {\em Balls and Bins} (Example~\ref{ex:balls-bins-step})
or as in SSP (Section~\ref{sec:srinivasan}.))
A \emph{configuration} is a pair
$(q,s)$ with $q$ a control point and $s$ a state.

\subsection{Transitions}
\label{subsec:transitions}
To specify when a configuration can transition
into another configuration, 
we assume a function $P$ on pairs of configurations such that
$P((q,s), (q',s'))$, a real number in $[0,1]$,
denotes the probability that
$(q,s)$ will transition into $(q',s')$.

\begin{example}[Balls and Bins, Formalized]
\label{ex:balls-bins-step}
The {\em Balls and Bins} setting from
Example~\ref{ex:balls-bins}
can be modeled by a transition system where
(with $q_0$ the sole control point and $p_1 \ldots p_m$ 
non-negative real numbers that add up to 1)  
\[
\begin{array}{rcll}
P((q_0,s),(q_0,s')) & = & p & \mbox{when there exists } i \in 
\fromtoset{1}{m} \mbox{ such that } p = p_i, \mbox{ and } \\ & & & \hspace*{3mm}
s'(x_i) = s(x_i) + 1 \\ & & & \hspace*{3mm} s'(x_j) = s(x_j) \mbox{ for } j \neq i
\end{array}
\]
\end{example}
We say that $(q,s)$ is \emph{terminal} if 
$P((q,s),(q',s')) = 0$ for all $(q',s')$.
We demand that a non-terminal configuration 
be certain to 
transition into another configuration;
thus we require for all $(q,s)$:
\[
\sum_{(q',s')} P((q,s),(q',s')) \mbox{ be either } 0  \mbox{ or } 1.
\]
We say that $(q,s)$ is \emph{deterministic} if there exists $(q',s')$
such that $P((q,s),(q',s')) = 1$
(and thus $P((q,s),(q'',s'')) = 0$ when $(q'',s'') \neq (q',s')$). 

We say that $q$ \emph{transitions} into $q'$ if the next step from 
control point $q$
must be to control point $q'$, that is, if for all states $s$,
\ifextra
\[
\sum_{s'} P((q,s),(q',s')) = 1
\]
\fi
\begin{definition}
\label{def:mutransform}
Assume that $q$ transitions into $q'$.
This in a natural way induces a transformation $\transition{T}{q}{q'}$ 
which from a probability distribution $\mu$ on the states associated with control point $q$ 
yields a probability distribution $\transition{T}{q}{q'}(\mu)$
on the states associated with control point $q'$:
\[
\transition{T}{q}{q'}(\mu)(s') = \sum_{s} \left( \mu(s) \cdot P((q,s),(q',s')) \right)
\]
\end{definition}
\ifextra
Observe that if $\mu$ is a probability distribution on a set of pre-states,
in that $\mu(U) = 1$,
then $\transition{T}{q}{q'}(\mu)$ is a probability distribution on a set of post-states, 
because
\begin{eqnarray*}
\transition{T}{q}{q'}(\mu)(U) & = &
\sum_{s'\in U}\transition{T}{q}{q'}(\mu)(s')
\\ & = &
\sum_{s'} \sum_{s} \left( \mu(s) \cdot P((q,s),(q',s')) \right)
= \sum_{s} \left( \mu(s) \cdot \sum_{s'} P((q,s),(q',s')) \right)
\\ & = & \sum_{s} \left( \mu(s) \cdot 1 \right) 
= \mu(U).
\end{eqnarray*}
\fi
\begin{example}
\label{ex:transform1}
\ifextra
Let $g$ be a function from states to states, and let $q$, $q'$
be such that for all $s$:
\[
P((q,s), (q',g(s))) = 1
\]
Then we have
\[
\transition{T}{q}{q'}(\mu)(s') = \sum_{s\ \mid\ g(s) = s'} \mu(s).
\]
\fi
\end{example}
\begin{example}
Continuing Example~\ref{ex:transform1},
the assignment $x_1 \leftarrow x_2 + x_3$
will be implemented by the function $g$
where $g(s) = s'$ when $s'(x_1) = s(x_2) + s(x_3)$
but $s'(x_i) = s(x_i)$ for $i \neq 1$.
\end{example}

\subsection{Traces}
\label{subsec:traces}
To a given set of probabilistic transitions we shall 
assign a \emph{trace semantics} where a trace $tr$
is a finite sequence of configurations
\[
(q_0,s_0) \trconc (q_1,s_1) \trconc \ldots \trconc (q_k, s_k) \hspace*{7mm} (k \geq 0)
\]
Here $(q_0, s_0)$ is the initial configuration, shared between all traces,
and $(q_k,s_k)$ is the last configuration, denoted
$\lasttr(tr)$.

We extend $P$ into a function that for each trace gives the probability 
that it is executed all the way to its last configuration:
\begin{eqnarray*}
\mbox{ with } tr & = & (q_0,s_0) \trconc (q_1,s_1) \trconc \ldots \trconc (q_k, s_k)
\\[2mm] \mbox{ we have }
P(tr) & = & \prod_{i \in \fromtoset{1}{k}} P((q_{i-1},s_{i-1}), (q_i,s_i))
\end{eqnarray*}
We say that $tr$ is \emph{feasible} if $P(tr) > 0$,
and \emph{infeasible} if
$P(tr) = 0$ which happens if and only if
$P((q_{i-1},s_{i-1}), (q_i, s_i)) = 0$ for some $i \in \fromtoset{1}{k}$.

\begin{example}
\label{ex:balls-bins2}
Continuing Example~\ref{ex:balls-bins-step},
with $m = 3$ and $p_1 = p_2 = p_3 = \frac{1}{3}$
and all 3 bins initially empty, we have
\[
P((q_0,(0,0,0)) \trconc (q_0,(0,0,1)) \trconc (q_0,(1,0,1))) = 
\frac{1}{3} \cdot \frac{1}{3} = \frac{1}{9}.
\]
Thus $(q_0,(0,0,0)) \trconc (q_0,(0,0,1)) \trconc (q_0,(1,0,1))$
is feasible, and is a proper prefix of a longer feasible trace
such as $(q_0,(0,0,0)) \trconc (q_0,(0,0,1)) \trconc (q_0,(1,0,1))
\trconc (q_0, (1,0,2))$, and even a prefix of an infinite sequence
of configurations (which is \emph{not} called a trace) 
where each prefix is feasible. 
On the other hand, $(q_0, (0,0,0)) \trconc (q_0, (1,0,1))$ is infeasible.
\end{example}
\begin{definition}
For each control point $q$ and each $k \geq 1$,
$\trqk{q}{k}$ is a set of traces such that $tr \in \trqk{q}{k}$ iff
\begin{itemize}
\item
$\lasttr(tr)$ is a configuration whose control point is $q$
\item
the control point $q$ occurs exactly $k$ times in $tr$.
\end{itemize}
\end{definition}
We shall now define (sub)~probability distributions $\muqk{q}{k}$
such that  $\muqk{q}{k}(s)$ is the probability
that the state is $s$ when control reaches $q$ for the $k$'th time:
\begin{definition}[Trace semantics]
\label{def:muqk}
For each control point $q$ and each $k \geq 1$, we define 
$\muqk{q}{k}$ as 
\[
\muqk{q}{k}(s) = \sum_{tr \in \trqk{q}{k}\ \mid\
\lasttr(tr) = (q,s)} P(tr)
\]
\end{definition}
Observe that in the summation over traces in
$\trqk{q}{k}$, it suffices to consider feasible traces.
\begin{example}
\label{ex:balls-bins3}
Continuing Example~\ref{ex:balls-bins2}, with $m = 3$,
we have say
\begin{eqnarray*}
\ifextra
\muqk{q_0}{2}(1,0,1) & = &
\sum_{tr \in \trqk{q_0}{2}\ \mid\ \lasttr(tr) = (q_0,(1,0,1))} P(tr)
\\[2mm] & = &
P((q_0,(0,0,0)) \trconc (q_0,(1,0,1))) = 0
\\[5mm]
\fi
\muqk{q_0}{3}(1,0,1) & = &
\sum_{tr \in \trqk{q_0}{3}\ \mid\ \lasttr(tr) = (q_0,(1,0,1))} P(tr)
\\[2mm] & = &
P((q_0,(0,0,0)) \trconc (q_0,(0,0,1)) \trconc (q_0,(1,0,1))) +
\\ & &
P((q_0,(0,0,0)) \trconc (q_0,(1,0,0)) \trconc (q_0,(1,0,1))) 
\\[2mm] & = & \frac{1}{9} + \frac{1}{9} = \frac{2}{9}
\end{eqnarray*}
\ifextra
and for $k \geq 4$ we have (as no trace with four or more configurations
can end with $(q_0,(1,0,1))$) that 
$\muqk{q_0}{k}{(1,0,1)}  = 0$. \fi
\end{example}
Observe that $\muqk{q}{k}(U) < 1$ will happen
if at least one feasible trace cannot be extended into a feasible trace
that reaches $q$ for the $k$'th time\ifextra, as in:
\begin{example}
\label{ex:sub-prob}
Assume that we modify Example~\ref{ex:balls-bins} (with $m = 3$
and $p_1 = p_2 = p_3 = \frac{1}{3}$),
in that we stop throwing balls as soon as there is a ball in the second bin,
as implemented by the pseudocode
\begin{algorithmic}
\State $x_1, x_2, x_3 \leftarrow 0$ 
\While{$x_2 = 0$} 
\State $i \leftarrow$ 
random element in $\fromtoset{1}{3}$ where $i$ is chosen
with probability $\frac{1}{3}$
\State $x_i \leftarrow x_i + 1$
\EndWhile
\end{algorithmic}
Since the feasible trace
$(q_0,(0,0,0)) \trconc (q_0,(0,1,0))$ cannot be extended into a 
feasible trace that reaches $q_0$ for the third time,
$\trqk{q_0}{3}$ will not contain any feasible trace with prefix
$(q_0,(0,0,0)) \trconc (q_0,(0,1,0))$
and thus the feasible
traces in $\trqk{q_0}{3}$ are (with $q_0$ omitted)
\[
\begin{array}{lll}
(0,0,0) \trconc (1,0,0) \trconc (2,0,0) &
(0,0,0) \trconc (1,0,0) \trconc (1,1,0) &
(0,0,0) \trconc (1,0,0) \trconc (1,0,1) 
\\
(0,0,0) \trconc (0,0,1) \trconc (1,0,1) &
(0,0,0) \trconc (0,0,1) \trconc (0,1,1) &
(0,0,0) \trconc (0,0,1) \trconc (0,0,2) 
\end{array}
\]
and since the probability of each feasible trace is $\frac{1}{9}$ we infer that 
$\muqk{q_0}{3}(U) = \frac{6}{9} = \frac{2}{3} < 1$. 
\end{example}
\fi

\subsection{Inductive Reasoning about Trace Semantics}
It turns out that
Definitions~\ref{def:mutransform}
and \ref{def:muqk} interact well:
when control keeps looping around $q$, 
one loop iteration transforms the probability distribution after $k$ iterations 
into the probability distribution after $k+1$ iterations:
\ifextra
\begin{proposition}\label{prop:trace-loop}
Assume that $q$ transitions into itself.
Then for all $k \geq 1$:
\[
\muqk{q}{k+1} = \transition{T}{q}{q}(\muqk{q}{k}).
\]
\end{proposition}
\fi
Thus the trace semantics $\muqk{q}{k}$ 
can be computed by repeated applications of $\transition{T}{q}{q}$:
\[
\muqk{q}{k} = (\transition{T}{q}{q})^{k-1}(\muqk{q}{1}).
\]

\paragraph{Induction Principle}
To prove that $\muqk{q}{k}$ satisfies a certain property $Q$
(such as negative correlation)
for all $k \geq 1$, inductively it thus suffices to show that
\begin{itemize}
\item
$\muqk{q}{1}$ satisfies $Q$
\item
if a probability distribution $\mu$ satisfies $Q$
then also $\transition{T}{q}{q}(\mu)$ satisfies $Q$.
\end{itemize}
In particular, we shall use this result to prove 
(Section~\ref{sec:preserveE-Srinivasan})
that SSP establishes negative correlation.
But we can also use the result to prove that {\em Balls and Bins}
establishes negative correlation 
(as conjectured in Example~\ref{ex:balls-bins}),
since we shall show
(Example~\ref{ex:balls-bins-preserve-Uneg}, 
Proposition~\ref{prop:balls-bins-preserve-Eneg}) 
that each throw preserves (both definitions of) negative correlation.
Thus (since negative correlation obviously holds when
all bins are empty) we are justified to
augment the pseudocode from Example~\ref{ex:balls-bins}
with a loop invariant:

\begin{algorithmic}
\State $x_1 \ldots x_m \leftarrow 0$ 
\While{true} 
\\
\emph{Invariant:} with $\mu$ the probability distribution
 induced by the random choices (cf.~Definition.~\ref{def:mutransform}) 
\\ \hspace*{9mm}
  $\mu$ has negative correlation between $x_1 \ldots x_m$ 
\State $i \leftarrow$ 
random element in $\fromtoset{1}{m}$ where $i$ is chosen with probability
$p_i$ 
\State $x_i \leftarrow x_i + 1$
\EndWhile
\end{algorithmic}

\ifextra
Let us now prove Proposition~\ref{prop:trace-loop}.
\begin{proof}
Let $s'$ be given.
Obviously, if $tr \in \trqk{q}{k}$ then $tr \trconc (q,s') \in \trqk{q}{k+1}$.
Conversely,
if $tr' \in \trqk{q}{k+1}$ with $\lasttr(tr') = (q,s')$ and $k \geq 1$ and $P(tr') > 0$,
with $tr' = tr \trconc (q,s')$ we have $tr \in \trqk{q}{k}$.
(To see this, observe that
$tr$ has $k$ occurrences of $q$ and that $P(tr) > 0$;
because $q$ transitions into itself and $q$ occurs in $tr$
also the last configuration in $tr$ must have $q$ as its control point.)
This gives the desired
\begin{eqnarray*}
\muqk{q}{k+1}(s') & = &
\sum_{tr' \in \trqk{q}{k+1}\ \mid\
\lasttr(tr') = (q,s')} P(tr') \
=\
\sum_{tr \in \trqk{q}{k}} \left( P(tr) \cdot P(\lasttr(tr), (q,s')) \right)
\\ & = &
\sum_{s} \sum_{tr \in \trqk{q}{k}\ \mid\ \lasttr(tr) = (q,s)} \left( P(tr) \cdot P((q,s), (q,s')) \right)
\\ & = &
\sum_{s} \left( P((q,s),(q,s')) \cdot \sum_{tr \in \trqk{q}{k}\ \mid\ \lasttr(tr) = (q,s)} P(tr) \right)
\\ (\mathrm{Def.}~\ref{def:muqk}) & = &
\sum_{s} \left( P((q,s),(q,s')) \cdot \muqk{q}{k}(s) \right)
\\ (\mathrm{Def.}~\ref{def:mutransform}) & = &
\transition{T}{q}{q}(\muqk{q}{k})(s')
\end{eqnarray*}
\end{proof}
\fi
\section{Srinivasan's Sampling Process (SSP)}
\label{sec:srinivasan}
This section specifies, implements, and analyzes
Srinivasan's sampling process (SSP)~\cite{Srinivasan01}
for picking $q$ out of $m$ program variables, where each of the $m$ program variables has a certain probability
of being picked. We state and establish the requirements of SSP's output distribution. 

Towards that end, we view SSP as a transition system and define its trace semantics. 
In a trace of SSP, each state of a configuration will be represented as a tuple 
(indexed by program variables) of probabilities;
each component of the tuple denotes the probability
with which the corresponding program variable is picked.

Our approach will allow us to present a proof that SSP ensures negative correlation
(Section~\ref{sec:preserveE-Srinivasan}) 
which is based on semantic reasoning, rather than
\cite{Srinivasan01, DubhashiJR07} on probability theory.

\subsection{SSP: Specification}
\label{subsec:srinivasan-spec}
As input, SSP takes a tuple
$(p_1, \ldots, p_m)$ where $p_i \in [0,1]$ for each $i \in \fromtoset{1}{m}$
and where $p_1 + \ldots + p_m = q$,
and as output produces a probability distribution $\mu$ 
that satisfies three key requirements (as listed in
\cite{Srinivasan01}):
\begin{enumerate}
\item 
\label{req:sri1}
each program variable is either picked or not picked:
whenever $\mu(x_1 \ldots x_m) > 0$
then for each $i \in \fromtoset{1}{m}$,
either $x_i = 1$ (meaning $x_i$ is picked) or $x_i = 0$
(meaning $x_i$ is not picked),
and $x_i = 1$ for exactly $q$ members of $\fromtoset{1}{m}$
\item
\label{req:sri2}
the picking happens with the desired probability:
for each $i \in \fromtoset{1}{m}$,
the probability that $x_i$ is picked is $p_i$, which amounts to
$\expec{\mu}{x_i} = p_i$ 
(so if $p_i = 0$ then $x_i$ will never be picked,
and if $p_i = 1$ then $x_i$ will always be picked)
\item
\label{req:sri3}
there is negative correlation
(as to be formalized in Section~\ref{sec:def-corr})
 between $x_1\ldots x_m$,
since if we know that some variables have been picked then
it must become less likely that other variables have been picked.
\end{enumerate}
\ifextra
\begin{example}
\label{ex:sriniv-intro0}
Assume, with $m = 4$ and $q = 1$, that the probability of variable
$x_i$ ($i \in \fromtoset{1}{4}$)
being picked is $\frac{i}{10}$. 
That would be represented as the tuple
\[
(0.1, 0.2, 0.3, 0.4)
\]
whose elements indeed add up to $q = 1$.
The output of the process will be one of the tuples
\[
(1,0,0,0);\ \ (0,1,0,0);\ \ (0,0,1,0);\ \ (0,0,0,1)
\]
though the last (where $x_4$ is picked) is more likely
(will happen with probability $0.4$) than the first
(which will happen with probability $0.1$).
\end{example}
\fi
\begin{example}
\label{ex:sriniv-intro}
Assume, with $m = 4$ and $q = 2$, that the probability of variable
$x_i$ ($i \in \fromtoset{1}{4}$)
being picked is $\frac{i}{5}$. That would be represented as
the tuple 
\ifextra
\[
(0.2, 0.4, 0.6, 0.8)
\]
\fi
whose elements add up to $q = 2$.
The output of the process will be one of the tuples
\[
(1,1,0,0);\ \ (1,0,1,0);\ \ 
(1,0,0,1);\ \ (0,1,1,0);\ \ 
(0,1,0,1);\ \ (0,0,1,1)
\]
though the last (where $x_3$ and $x_4$ are picked)
is far more likely than the first (where $x_1$ and $x_2$ are picked).
More precisely, because $x_1$ must be picked with probability
0.2,  the combined probability that one of the first 3 tuples is the output
will be 0.2 (and thus the combined 
probability that one of the last 3 tuples is the output
will be 0.8).
\end{example}
Observe that it is trivial to satisfy Requirement~\ref{req:sri1} alone 
by always picking the first $q$ program variables, that is
by a $\mu$ where $\mu(x_1,\ldots x_m) = 1$ 
when $x_1 = \ldots = x_q = 1$ and $x_{q+1} = \ldots = x_m = 0$.

Also observe that it is often trivial to satisfy
not just Requirement~\ref{req:sri1} 
but also Requirement~\ref{req:sri2}.
For example when $p_1 \ldots p_m = \frac{1}{2}$ and $m = 2q$,
one could, with probability $\frac{1}{2}$, 
pick the first $q$ program variables,
and with probability $\frac{1}{2}$ pick the last $q$ program variables, 
corresponding to a $\mu$ 
where $\mu(x_1,\ldots,x_m) = \frac{1}{2}$ when
either $x_1 = \ldots = x_q = 1$ and $x_{q+1} = \ldots = x_m = 0$, 
or $x_1 = \ldots = x_q = 0$ and $x_{q+1} = \ldots = x_m = 1$.
But such a $\mu$ would obviously not have negative correlation
between the first $q$ program variables, and hence 
(as will be stated in Lemmas~\ref{lem:Uneg-smaller} and~\ref{lem:Eneg-smaller})
not between all variables.
The challenge is thus to satisfy not just
Requirements~\ref{req:sri1} and \ref{req:sri2} 
but also Requirement~\ref{req:sri3}.

\subsection{SSP: Implementation}
\label{subsec:srinivasan-impl}
To accomplish that purpose, SSP works
through a sequence of steps,
each step transforming a tuple $t$ by randomly 
replacing two 
of its components, to produce
another tuple $t'$, according to certain rules
to be described in Definition~\ref{def:ptt'}.
These rules are designed such that
\begin{itemize}
\item
if the $i$'th component of $t$ 
is \emph{settled},
that is 0 or 1, then 
it equals the $i$'th component of $t'$
\item
$t'$ has at least one more settled component than $t$ has.
\end{itemize}
(If we wanted to replace say three components in $t$,
we would need to decide whether to demand that $t'$ then has two more
settled components than $t$ or only one; in either case, it is not obvious how
to rephrase the rules in Definition~\ref{def:ptt'} so that 
the Requirements can still be established.)
\begin{example}
\label{ex:sriniv-intro2}
Consider again Example~\ref{ex:sriniv-intro},
with $t = (0.2, 0.4, 0.6, 0.8)$ containing 0 settled components.
The first step of SSP may
transform $t$ into, for example:
\begin{itemize}
\item
$t' = (0, 0.4, 0.6, 1)$ (definitely picking $x_4$ and definitely
not picking $x_1$), or 
\item
$t' = (1, 0.4, 0.6, 0)$ (definitely picking $x_1$ and definitely
not picking $x_4$)
\end{itemize}
though the former should be 4 times 
as likely as the latter, 
because 4 is the ratio of the probability of picking $x_4$ ($0.8$)
to the probability of picking $x_1$ ($0.2$).

The first step of SSP may also transform $t$ into
say $t' = (0.2, 0.4, 0.4, 1)$ (definitely picks $x_4$ while 
making it less likely but not impossible to pick $x_3$), or into
several other possible tuples but for all of these,
the sum of the tuple components must be preserved (so as to remain 2).
\ifextra

But the first step of SSP may \emph{not} transform
$t$ into say $t' = (0.1,0.5, 0.6,0.8)$ as then the number of settled
components will not increase (but remain zero).
\fi
\end{example}
\begin{example}
\label{ex:sriniv-intro3}
Continuing Example~\ref{ex:sriniv-intro2},
assume that the first step of SSP
transforms $t$ into 
$t' = (0.2, 0.4, 0.4, 1)$ (definitely picking $x_4$).

Then the second step may transform $t'$ into
$t'' = (0.2, 0, 0.8, 1)$ (definitely not picking $x_2$),
in which case the third and final step may transform (with
probability $0.2$) $t''$ into $t''' = (1,0,0,1)$.
\end{example}

\subsubsection{A trace semantics for SSP} 
The above examples hint at viewing SSP as a transition system. 
For Example~\ref{ex:sriniv-intro}, one possible trace produced by SSP is
$(0.2, 0.4, 0.6, 0.8) \trconc (0, 0.4, 0.8, 0.8) \trconc (0, 0.4, 1, 0.6) \trconc (0, 1, 1, 0)$. 
We now aim to define SSP's trace semantics. We first note that
the randomized
transformation on tuples induces, cf.~Definition~\ref{def:mutransform}, a transformation 
$F$ on probability distributions that transforms each $\mu$
into $F(\mu)$ such that for each $t'$: 
\begin{equation}
\label{eq:SSP-F}
F(\mu)(t') = \sum_{t} \left( \mu(t) \cdot p(t,t') \right)
\end{equation}
where $p(t,t')$, the probability that the tuple $t$ is transformed into 
the tuple $t'$, is given in Definition~\ref{def:ptt'}.
\begin{definition}[$\mu^j$]
\label{def:muj}
The sequence $\{\mu^j\ \mid\ j \geq 1\}$ 
of probability distributions is given by stipulating
\begin{enumerate}
\item
$\mu^1$ is the probability distribution with
$\mu^1(p_1,\ldots,p_m) = 1$ but $\mu^1(t) = 0$ when $t \neq (p_1, \ldots, p_m)$.
\item
for $i \geq 1$, $\mu^{j+1} = F(\mu^j)$, 
and thus $\displaystyle \mu^{j+1}(t') = \sum_{t} \left( \mu^j(t) \cdot p(t, t') \right)$.
\end{enumerate}
\end{definition}
SSP can thus be viewed as a transition system (with only one control point)
where the initial state is $(p_1,\ldots,p_m)$.
\begin{observe}
\label{obs:muj}
We see from
\ifextra
Proposition~\ref{prop:trace-loop}
\fi
(and the subsequent remark) that
$\mu^j$ as given in Definition~\ref{def:muj} computes the trace semantics
and thus $\mu^j(t)$ is the probability
that $t$ occurs at the end of a trace with $j$ configurations. 
\end{observe}
To prepare for Definition~\ref{def:ptt'}, we introduce some terminology.
For a tuple $t$
we let $A(t)$ be the ``active'' indices, that is those that 
are not yet settled:
\[
A(t) = \{i\ \mid\ t(i) \notin \{0,1\}\} 
\]
and let $AP(t)$ be the pairs of two active indices where the smallest is first:
\[
AP(t) = \{(i,j)\ \mid\ 1 \leq i < j \leq n,\ i,j \in A(t)\}
\]
\begin{example}
\label{ex:sriniv0}
Consider, with $m = 6$ and $q = 3$,
the tuple $t = (\frac{3}{4}, 0, \frac{1}{3}, \frac{1}{4}, 1, \frac{2}{3})$
(whose components do add up to 3)
which represents a configuration
where program variables $x_2$ and 
$x_5$ are settled, with $x_5$ definitely picked
but $x_2$ definitely not picked.
Accordingly, $A(t)  =  \{1,3,4,6\}$ and
\[
AP(t)  =  \{(1,3),(1,4),(1,6),(3,4),(3,6),(4,6)\} 
\]
\end{example}

Our definition of SSP is parameterized
with respect to a function $\alpha(t,i,j)$ that 
for a tuple $t$ with $(i,j) \in AP(t)$ denotes
the probability that the next step
will replace the $i$'th component and the $j$'th component in $t$ .
We must obviously require that for all tuples $t$
with $AP(t) \neq \emptyset$,
\begin{equation}
\label{eq:alpha-sum}
\sum_{(i,j) \in AP(t)} \alpha(t,i,j) = 1
\end{equation}
If the pair to be replaced is chosen randomly,
then for each $(i,j) \in AP(t)$ we have 
\ifextra
\[
\alpha(t,i,j) = \frac{1}{|AP(t)|}
\]
\fi
so that for $t$ as given in Example~\ref{ex:sriniv0} we will
have 
\ifextra
\[
\alpha(t,1,3) = \alpha(t,1,4) = \ldots = \frac{1}{6}.
\]
\fi
Another possible strategy is to pick the lexicographically smallest pair,
so that for $t$ as given in Example~\ref{ex:sriniv0} we have
\ifextra
\[
\alpha(t,1,3) = 1 \mbox{ and } \alpha(t,1,4) = \alpha(t,1,6) = \ldots = 0 
\]
with other strategies also possible.
\fi
We shall prove that for all strategies, that is choices of $\alpha$
such that (\ref{eq:alpha-sum}) is satisfied,
Requirements~\ref{req:sri1}, \ref{req:sri2} and \ref{req:sri3} are fulfilled.
This yields a result that 
is stronger than
\cite{DubhashiJR07}[Theorems 5.1 \& 5.2]
in that we allow for a random order
(rather than a predetermined order),
but in another sense weaker than
\cite{DubhashiJR07}[Theorem 5.2]
as we do not consider \emph{conditional} correlation.

\begin{definition}
\upshape
\label{def:ptt'}
We shall now define $p(t,t')$, 
the probability that tuple $t$ is transformed into tuple $t'$;
it is 0 except in the situations described below.

First assume that $AP(t)$ is empty,
Then $t$ cannot be further rewritten,
and thus $p(t,t) = 1$ but $p(t,t') = 0$ for all $t' \neq t$.

Next assume that $AP(t) \neq \emptyset$. For all $(i,j) \in AP(t)$,
we can in exactly two ways rewrite $t$ by changing its
$i$'th and $j$'th component;
accordingly, we shall now 
define tuples $t'_1 = T_1(t,i,j)$ and $t'_2 = T_2(t,i,j)$,
as well as probabilities $p(t,t'_1)$ and $p(t,t'_2)$
such that their sum equals $\alpha(t,i,j)$,
the probability that $(i,j)$ is chosen:
\begin{equation}
\label{eq:t1t2-alpha}
\sum_{t' \in T_1(t,i,j) \cup T_2(t,i,j)} p(t,t') = \alpha(t,i,j)
\end{equation}
We split into two cases, 
according to whether $t(i) + t(j) \leq 1$ or $t(i) + t(j) > 1$;
in each case, $T_1(t,i,j)$ and $T_2(t,i,j)$ will be as $t$
except that the $i$th and $j$th components are modified:
\begin{itemize}
\item
First assume that $t(i) + t(j) \leq 1$.
Then we want to replace one of the components by 0
(so as to definitely not pick it) and the other component
by $t(i) + t(j)$ (to preserve the sum, cf~Example~\ref{ex:sriniv-intro2}).
That is, we define 
\begin{enumerate}
\item
$t'_1 = T_1(t,i,j)$ is as $t$, except that 
its $i$'th component is 0 and its $j$'th component is $t(i) + t(j)$
\item
$t'_2 = T_2(t,i,j)$ is as $t$, except that
its $j$'th component is 0 and its $i$'th component is $t(i) + t(j)$.
\end{enumerate}
If $t(j) > t(i)$, and thus the probability
of picking $x_j$ is higher than the probability of picking $x_i$,
then $t'_1$ should be more likely than $t'_2$;
this motivates the definitions
\begin{eqnarray*}
p(t,t'_1) & = & \frac{t(j)}{t(i) + t(j)} \cdot \alpha(t,i,j)
\\[1mm]
p(t,t'_2) & = & \frac{t(i)}{t(i) + t(j)} \cdot \alpha(t,i,j)
\end{eqnarray*}
and we see that $p(t,t'_1) + p(t,t'_2)$ does indeed equal $\alpha(t,i,j)$.
\item
Next assume that $t(i) + t(j) > 1$.
Then we want to replace one of the components by 1
(so as to definitely pick it) and the other component
by $t(i) + t(j) - 1$ (to preserve the sum, 
cf~Example~\ref{ex:sriniv-intro2}).
That is, we define
\begin{enumerate}
\item
$t'_1 = T_1(t,i,j)$ is as $t$, except that
its $i$'th component is 1 and its $j$'th component is $t(i) + t(j) - 1$
\item
$t'_2 = T_2(t,i,j)$ is as $t$, except that
its $j$'th component is 1 and its $i$'th component is $t(i) + t(j) - 1$.
\end{enumerate}
If $1 - t(j) > 1 - t(i)$, and thus the probability
of picking $x_i$ is higher than the probability of picking $x_j$,
then $t'_1$ should be more likely than $t'_2$.
For example, assume that $t(j) = 0.6$ and $t(i) = 0.8$
(and thus $t(i) + t(j) - 1 = 0.4$),
then (for Requirement~\ref{req:sri2} to hold) the probability
of rewriting $t$ into a $t'$ with $t'(i) = 1$ must be
twice the probability of rewriting $t$ into a $t'$ with $t'(i) = 0.4$,
that is the ratio between $p(t,t'_1)$ and $p(t,t'_2)$ must be
$2 = \frac{1 - 0.6}{1 - 0.8}$.

This motivates that in the general case,
the ratio between $p(t,t'_1)$ and $p(t,t'_2)$ must be
$\frac{1 - t(j)}{1 - t(i)}$,
as accomplished by the definitions
\begin{eqnarray*}
p(t,t'_1) & = & \frac{1 - t(j)}{2 - t(i) - t(j)} \cdot \alpha(t,i,j)
\\[1mm]
p(t,t'_2) & = & \frac{1 - t(i)}{2 - t(i) - t(j)} \cdot \alpha(t,i,j)
\end{eqnarray*}
which also ensure that $p(t,t'_1) + p(t,t'_2)$ does indeed equal $\alpha(t,i,j)$.
\end{itemize}
We shall soon prove that these choices satisfy our requirements.
\end{definition}
\ifextra
By combining Equations~(\ref{eq:t1t2-alpha}) and (\ref{eq:alpha-sum}) we see that
the possible transformations indeed happen with a 
combined probability of one:
\[
\sum_{t'} p(t,t') = 1
\]
\fi

\begin{example}
\label{ex:sriniv0c}
Continuing Example~\ref{ex:sriniv0},
and assuming that $\alpha(t,i,j) = \frac{1}{6}$
for each $(i,j) \in AP(t)$,
let us first consider $(4,6) \in AP(t)$. 
Because the fourth component of $t$ is $\frac{1}{4}$
and the sixth component of $t$ is $\frac{2}{3}$,
with $\frac{1}{4} + \frac{2}{3} = \frac{11}{12} < 1$,
we get 
\ifextra
\begin{eqnarray*}
t'_1 = T_1(t,4,6) & = &  (\frac{3}{4}, 0, \frac{1}{3}, 0, 1, \frac{11}{12})
\\
t'_2 = T_2(t,4,6) & = &  (\frac{3}{4}, 0, \frac{1}{3}, \frac{11}{12}, 1, 0)
\end{eqnarray*}
\fi
Because $\frac{1}{4}$ is much smaller than 
$\frac{2}{3}$ it is much more likely that
the fourth component becomes 0 than that
the sixth component becomes 0; that is,
$t'_1$ is much more likely than $t'_2$
as is indeed the case: 
\ifextra
\begin{eqnarray*}
p(t, t'_1) & = & \displaystyle \frac{\frac{2}{3}}{\frac{11}{12}} \cdot \frac{1}{6} = 
\frac{8}{11} \cdot \frac{1}{6} = \frac{4}{33}
\\[1mm]
p(t, t'_2) & = & \displaystyle \frac{\frac{1}{4}}{\frac{11}{12}} \cdot \frac{1}{6} =
\frac{3}{11} \cdot \frac{1}{6} = \frac{1}{22}
\end{eqnarray*}
\fi
\end{example}

\ifextra
\begin{example}
Continuing Example~\ref{ex:sriniv0c},
with $t$ (the initial state), $t'_1, t'_2$ as defined there
and with $q_0$ the sole control point,
we see that
$(q_0,t) \trconc (q_0,t'_1)$ and $(q_0,t) \trconc (q_0,t'_2)$ are both feasible traces, 
and that (since only the pair $(4,6)$ can trigger transitions $(q_0,t) \trconc (q_0,t'_1)$ and $(q_0,t) \trconc (q_0,t'_2)$)
\[
P((q_0,t) \trconc (q_0,t'_1)) = \frac{4}{33} \mbox{ and }
P((q_o,t) \trconc (q_0,t'_2)) = \frac{1}{22}
\]
from which we infer that 
$\mu^2$ (which by Observation~\ref{obs:muj} 
equals the trace semantics $\muqk{q_0}{2}$)
will have
\begin{eqnarray*}
\mu^2(t'_1) & = & \displaystyle \frac{4}{33} \\[1mm]
\mu^2(t'_2) & = & \displaystyle \frac{1}{22} 
\end{eqnarray*}
\end{example} 
\fi

\subsubsection{SSP: Pseudocode}
\label{subsec:ssp-pseudo}
\begin{algorithmic}
\label{alg:srinivasan}
\State $t \leftarrow (p_1, \ldots, p_m)$ 
\While{$AP(t)$ is not empty}
 \\ 
\textit{Invariant:} with $\mu$ the probability distribution
 induced by the random choices: \\
 \begin{tabular}{l@{\hspace*{3mm}}l}
 \hspace*{9mm}
 $\forall i \in \fromtoset{1}{m}, \expec{\mu}{t(i)} = p_i$ 
 & (cf.~Lemma~\ref{lem:req2c}) \\
 \hspace*{9mm}
 $\mu$ has negative correlation between $t(1) \ldots t(m)$ 
 & (cf.~Proposition~\ref{prop:Srinivisan-preservesE}) \\
\textit{Variant:} $\max_{t}\{|A(t)|\ \mid\ \mu(t) > 0\}$
 decreases & (cf.~Lemma~\ref{lem:Amu-less})
 \end{tabular}
\State $(i,j) \leftarrow \mbox{ a random member of } AP(t)$ 
\State $t'_1 \leftarrow T_1(t,i,j)$ 
\State $t'_2 \leftarrow T_2(t,i,j)$ 
\State $t \leftarrow$ random choice between  \\
\hspace*{2cm} $t'_1$ with relative weight  $p(t,t'_1)$ \\
\hspace*{2cm} $t'_2$ with relative weight  $p(t,t'_2)$ 
\EndWhile \\
\Return{t}
\end{algorithmic}

\subsubsection{Experimental Results}
To illustrate what we can expect from the SSP procedure,
we have implemented it in OCaml.
For a given input, we
\begin{itemize}
\item
conduct one million simulations and count how often each combination is picked
\item
calculate the exact probability that each combination is picked
\end{itemize}
The implementation is parametrized wrt.~the $\alpha$ being used
to select from members of $AP(t)$.

\begin{example}
\label{ex:SSP-simulate}
Assume, as in Example~\ref{ex:sriniv-intro}, that $m = 4$ and $q = 2$,
with the probabilities given by 
\ifextra the tuple\fi
\[
(0.2, 0.4, 0.6, 0.8).
\] 
Then the probabilities that two given elements are eventually picked 
by SSP are given by the table

\vspace*{3mm}
\begin{tabular}{ll|llllll}
& & \multicolumn{6}{c}{picked:} \\
\multicolumn{1}{c}{$\alpha$ chooses from $AP(t)$} &
\multicolumn{1}{c}{calculation} &
$x_1,x_2$ & $x_1,x_3$ & $x_1,x_4$ & $x_2,x_3$ & $x_2,x_4$ & $x_3,x_4$  \\ \hline
random pair & exact probability & 0.0433 & 0.0622 & 0.0944 & 0.0944 & 0.2622 & 0.4433 \\
random pair & 1M simulations & 0.043 & 0.062 & 0.093 & 0.094 & 0.262 & 0.444 \\
two smallest in $A(t)$  & exact probability & 0.0000 & 0.0666 & 0.1333 & 0.1333 & 0.2666 & 0.4000 \\
two smallest in $A(t)$ & 1M simulations & 0.000 & 0.066 & 0.133 & 0.133 & 0.265 & 0.400 
\end{tabular}

\vspace*{3mm}
We see that the resulting probability distribution does depend
on the $\alpha$ used to select from the pairs in $AP(t)$,
that is pairs where both elements belong to $A(t)$
which in the first loop iteration is $\{1,2,3,4\}$.
In particular,
if $\alpha$ always chooses the first two elements of $A(t)$,
and in the first loop iteration thus
always chooses the pair $(1,2)$,
then it is impossible that both
$x_1$ and $x_2$ are picked, as any trace will start with either
\[
(0.2, 0.4, 0.6, 0.8) \trconc (0, 0.6, 0.6, 0.8)
\mbox{ or }
(0.2, 0.4, 0.6, 0.8) \trconc (0.6, 0, 0.6, 0.8)
\]
where in the former (resp.~latter) case, $x_1$ (resp.~$x_2$) will definitely not be picked.
\end{example}

\subsection{SSP: Analysis}
\label{subsec:ssp-analysis}
We claim that if we define $\mu^S = \mu^m$ (the distribution
after $m-1$ iterations) then $\mu^S$ will satisfy
our requirements, and shall now justify that claim.

\subsubsection{Requirement~\ref{req:sri1}}
\label{subsec:req1}
We first define a predicate $S_q(t)$ to mean that
$t$ is a tuple of probabilities with sum $q$, that is,
$t(i) \in [0,1]$ for all $i \in \fromtoset{1}{m}$ 
and $t(1) + \ldots t(m) = q$.
Definition~\ref{def:ptt'} is designed such that this property
is preserved under transformation:
\ifextra
\begin{lemma}
\label{lem:still-k}
\fi
If $p(t,t') > 0$
and $S_q(t)$ then $S_q(t')$.
\ifextra
\end{lemma}
\fi
For a probability distribution $\mu$ we write
$S_q(\mu)$ if $\mu$ is such that
if $\mu(t) > 0$ then $S_q(t)$.
\ifextra
\begin{restatable}{lemma}{lemmustillk}\label{lem:mu-still-k}
\fi
For all $j \geq 1$, we have
$S_q(\mu^j)$, 
in particular $S_q(\mu^S)$.
\ifextra
\end{restatable}
\fi

We extend the function $A$, denoting the set of active indices,
into a function on probability distributions that returns
the highest $A$-size of a tuple with non-zero probability:
\ifextra
\[
A(\mu) = \max_{t}\{|A(t)|\ \mid\ \mu(t) > 0\}.
\]
\fi
\begin{restatable}{lemma}{lemAmuless}\label{lem:Amu-less}
For all $j$ with $1 \leq j \leq m$ we have
$A(\mu^j) \leq m - (j - 1)$.
\end{restatable}
We conclude that $A(\mu^S) = A(\mu^m) \leq 1$, and we have also seen that $S_q(\mu^S)$.
But this yields Requirement~\ref{req:sri1}: for if $\mu^S(t) > 0$
then $S_q(t)$ and $|A(t)| \leq 1$, meaning that
$t(1) + \ldots + t(m) = q$ with at most one $t(i)$ being neither 0 or 1,
but then obviously all $t(i)$ must be either 0 or 1. Thus
Requirement~\ref{req:sri1} is satisfied.

\subsubsection{Requirement~\ref{req:sri2}}
\label{subsec:req2}
For a given $k \in \fromtoset{1}{m}$, we must prove that
$\expec{\mu^S}{x_k} = p_k$.
To do so, we state a key lemma
which expresses that $p(t,t'_1)$
and $p(t,t'_2)$ from Definition~\ref{def:ptt'}
are chosen so as to preserve the expected value of
each program variable:
\begin{lemma}
\label{lem:sri-req2-key}
For all $k \in \fromtoset{1}{m}$,
for all tuples $t$, and for all $(i,j) \in AP(t)$,
with $t'_1 = T_1(t,i,j)$ and $t'_2 = T_2(t,i,j)$ we have
\[
t'_1 (k) \cdot p(t,t'_1) + t'_2(k) \cdot p(t,t'_2)  = t(k) \cdot \alpha(t,i,j)
\]
\end{lemma}
Recall our aim of proving Requirement (2), that is, a program variable is picked with the desired probability.
To that end we first utilize Lemma~\ref{lem:sri-req2-key} to prove 
\begin{lemma}
\label{lem:sri-req2b}
For all $k \in \fromtoset{1}{m}$, and all tuples $t$, we have 
\ifextra
\[
\sum_{t'} (t'(k) \cdot p(t,t')) = t(k)
\]
\fi
\end{lemma}
\ifextra
\begin{proof}
If $AP(t) = \emptyset$, then
$p(t,t) = 1$ but $p(t,t') = 0$ for $t' \neq t$
and thus
\[
\sum_{t'} (t'(k) \cdot p(t,t')) = t(k)
\]
and if $AP(t) \neq \emptyset$, then
\begin{eqnarray*}
\sum_{t'} (t'(k) \cdot p(t,t')) & = &
\sum_{(i,j) \in AP(t)}\
\sum_{t' \in T_1(t,i,j) \cup T_2(t,i,j)}
\left(t'(k) \cdot p(t,t') \right)
\\
\mbox{Lemma}~\ref{lem:sri-req2-key} & = &
\sum_{(i,j) \in AP(t)}
\left( t(k) \cdot \alpha(t,i,j) \right)
= t(k) \cdot \left( \sum_{(i,j) \in AP(t)} \alpha(t,i,j) \right)
\\ 
\mbox{Equation}~\ref{eq:alpha-sum}
& = & t(k).
\end{eqnarray*}
\end{proof}
\fi
We can now prove that it is indeed an invariant for
the sampling process (as described by the pseudocode
in Section~\ref{subsec:ssp-pseudo})
that the expected value of a variable
is its initial probability:
\begin{lemma}
\label{lem:req2c}
For all $j \geq 1$, and all $k \in \fromtoset{1}{m}$,
we have 
\ifextra
\[
\expec{\mu^j}{x_k} = p_k.
\]
\fi
\end{lemma}
\ifextra
\begin{proof}
Induction in $j$.
For the base case $j = 1$,
since $\mu^1(p_1,\ldots,p_n) = 1$ but $\mu^1(t) = 0$ otherwise,
\[
\expec{\mu^1}{x_k} = \sum_{a \in \Value} \left( a \cdot \mu^1(x_k = a) \right)
= p_k \cdot 1 = p_k.
\]
For the inductive step
with $j \geq 1$, we have the calculation
\begin{eqnarray*}
& & \expec{\mu^{j+1}}{x_k}
\\[1mm]
\mbox{Equation}~\ref{eq:altE} & = & \sum_{t'} \left( t'(k) \cdot \mu^{j+1}(t') \right)
\\[1mm]
\mbox{Definition}~\ref{def:muj}
 &=& \sum_{t'} \left( t'(k) \cdot \sum_{t} \left( \mu^j(t) \cdot p(t,t') \right) \right) 
\\[1mm]
& = & 
\sum_{t} \left( \mu^j(t) \cdot \sum_{t'} \left(t'(k) \cdot p(t,t') \right)  \right)  
\\
\mbox{Lemma}~\ref{lem:sri-req2b} &
  = &
\sum_{t} \left( \mu^j(t) \cdot t(k)  \right)  
= \expec{\mu^j}{x_k} = p_k.
\end{eqnarray*}
\end{proof}
\fi
From Lemma~\ref{lem:req2c} we see (choosing $j$ as $m$)
that Requirement~\ref{req:sri2} is satisfied.
\ifextra
It remains to prove Lemma~\ref{lem:sri-req2-key} which we now proceed to do.

\begin{proof} (Lemma~\ref{lem:sri-req2-key}).
We split into several cases:

\begin{enumerate}
\item
if $k \neq i$ and $k \neq j$ then $t'_1(k) = t'_2(k) = t(k)$,
so the claim is that
\[
p(t,t'_1) + p(t,t'_2) = \alpha(t,i,j)
\]
which is easily seen to hold (when
$t(i) + t(j) \leq 1$ and when $t(i) + t(j) > 1$).
\item
if $k = i$ and $t(i) + t(j) \leq 1$ 
then 
\begin{eqnarray*}
t'_1(k) = 0 & \mbox{ and } & t'_2(k) = t(k) + t(j) \\[1mm]
\displaystyle
p(t,t'_1) = \frac{t(j)}{t(k) + t(j)} \cdot \alpha(t,i,j) & \mbox{ and } &
\displaystyle
p(t,t'_2) = \frac{t(k)}{t(k) + t(j)} \cdot \alpha(t,i,j) 
\end{eqnarray*}
so the claim follows because
\[
0 \cdot \frac{t(j)}{t(k) + t(j)} \cdot \alpha(t,i,j) 
+ (t(k) + t(j)) \cdot \frac{t(k)}{t(k) + t(j)} \cdot \alpha(t,i,j) 
= t(k) \cdot \alpha(t,i,j)
\]
\item
if $k = j$ and $t(i) + t(j) \leq 1$ 
then 
\begin{eqnarray*}
t'_1(k) = t(i) + t(k) & \mbox{ and } & t'_2(k) = 0 \\[1mm]
\displaystyle
p(t,t'_1) = \frac{t(k)}{t(i) + t(k)} \cdot \alpha(t,i,j) & \mbox{ and } &
\displaystyle
p(t,t'_2) = \frac{t(i)}{t(i) + t(k)} \cdot \alpha(t,i,j) 
\end{eqnarray*}
so the claim follows because
\[
(t(i) + t(k)) \cdot \frac{t(k)}{t(i) + t(k)} \cdot \alpha(t,i,j) 
+ 0 \cdot \frac{t(i)}{t(i) + t(k)} \cdot \alpha(t,i,j)  
= t(k) \cdot \alpha(t,i,j)
\]
\item
if $k = i$ and $t(i) + t(j) > 1$ 
then 
\begin{eqnarray*}
t'_1(k) = 1 & \mbox{ and } & t'_2(k) = t(k) + t(j) - 1 \\[1mm]
\displaystyle
p(t,t'_1) = \frac{1 - t(j)}{2 - t(k) - t(j)} \cdot \alpha(t,i,j) & \mbox{ and } &
\displaystyle
p(t,t'_2) = \frac{1 - t(k)}{2 - t(k) - t(j)} \cdot \alpha(t,i,j) 
\end{eqnarray*}
so the claim follows because
\begin{eqnarray*}
& &
1 \cdot \frac{1 - t(j)}{2 - t(k) - t(j)} \cdot \alpha(t,i,j) 
+ (t(k) + t(j) - 1) \cdot \frac{1 - t(k)}{2 - t(k) - t(j)} \cdot \alpha(t,i,j) 
\\ & = & \frac{1 - t(j) + t(k) - t(k)^2 + t(j) - t(j)t(k) - 1 + t(k)}%
{2 - t(k) - t(j)} \cdot \alpha(t,i,j)
\\ & = & \frac{t(k)\cdot (2 - t(k) - t(j))}{2 - t(k) - t(j)} \cdot \alpha(t,i,j)
= t(k) \cdot \alpha(t,i,j)
\end{eqnarray*}
\item
if $k = j$ and $t(i) + t(j) > 1$ 
then 
\begin{eqnarray*}
t'_1(k) = t(i) + t(k) - 1 & \mbox{ and } & t'_2(k) = 1 \\[1mm]
\displaystyle
p(t,t'_1) = \frac{1 - t(k)}{2 - t(i) - t(k)} \cdot \alpha(t,i,j) & \mbox{ and } &
\displaystyle
p(t,t'_2) = \frac{1 - t(i)}{2 - t(i) - t(k)} \cdot \alpha(t,i,j) 
\end{eqnarray*}
so the claim follows because
\begin{eqnarray*}
& &
(t(i) + t(k) - 1) \cdot \frac{1 - t(k)}{2 - t(i) - t(k)} \cdot \alpha(t,i,j) 
+
1 \cdot \frac{1 - t(i)}{2 - t(i) - t(k)} \cdot \alpha(t,i,j)  
\\ & = & \frac{t(i) - t(i)t(k) + t(k) - t(k)^2 - 1 + t(k) + 1 - t(i)}%
{2 - t(i) - t(k)} \cdot \alpha(t,i,j)
\\ & = & \frac{t(k)\cdot (2 - t(i) - t(k))}{2 - t(i) - t(k)} \cdot \alpha(t,i,j)
= t(k) \cdot \alpha(t,i,j)
\end{eqnarray*}

\end{enumerate}
\end{proof}
\fi

\subsubsection{Requirement~\ref{req:sri3}}
\label{subsec:req3}
In Section~\ref{sec:preserveE-Srinivasan},
we will prove that also that requirement is satisfied,
with respect to a suitable notion of
``negative correlation'' as to be developed
in the next section.

\section{Definitions of Correlation}
\label{sec:def-corr}
We shall present and motivate two definitions, 
\emph{\ucorr-correlation} (for correlation based on Upwards closed sets)
and \emph{\ecorr-correlation} (for correlation based on Expected values);
while they both capture much of our intuition, 
it turns out that both have some deficiencies.

\subsection{\ucorr-correlation}
When there are only two program variables, 
and each can assume only two values,
($i = 1,2$), 
Examples~\ref{ex:simple-neg}, \ref{ex:simple-pos}, 
and \ref{ex:simple-indpd}
suggest simple definitions:
\begin{definition}
\label{def:Gcor22}
With $x_1$ and $x_2$ program variables, each having two possible
values with $a_i$ the highest for $x_i$ ($i = 1,2$),
the probability distribution $\mu$ has
\ifextra
\begin{itemize}
\item
\emph{\uneg} correlation between $x_1,x_2$ iff 
\[
\mu(x_1 = a_1, x_2 = a_2) \leq \mu(x_1 = a_1) \cdot \mu(x_2 = a_2)
\]
\item
\emph{\upos} correlation between $x_1,x_2$ iff 
\[
\mu(x_1 = a_1, x_2 = a_2) \geq \mu(x_1 = a_1) \cdot \mu(x_2 = a_2)
\]
\item
\emph{\uindpd} between $x_1,x_2$ iff
\[
\mu(x_1 = a_1, x_2 = a_2) = \mu(x_1 = a_1) \cdot \mu(x_2 = a_2)
\]
\end{itemize}
\fi
\end{definition}
\ifextra
Observe that we do not require correlations to be ``strict''; hence
they have independence as a special case.
\fi
\begin{example}
For Example~\ref{ex:simple-neg}, $\mu^N$ has \uneg\ correlation
between $x_1,x_2$ because 
\[
\mu^N(x_1 = 2, x_2 = 2) = 0.1 < 0.25 = 0.5 \cdot 0.5 =
\mu^N(x_1 = 2) \cdot \mu^N(x_2 = 2).
\]
\end{example}
Now let us consider how to generalize 
Definition~\ref{def:Gcor22} to the case where program variables may assume
more than two values. For negative correlation we 
\emph{may} be tempted
to demand that $\mu(x_1 = a_1, x_2 = a_2) \leq \mu(x_1 = a_1) \cdot \mu(x_2 = a_2)$
should hold also for $a_1,a_2$ not being the highest values.
But this will not work, because in Example~\ref{ex:3vals-neg} we
expect negative correlation and yet have
\[
\mu(x_1 = 1, x_2 = 1) = 0.15 \not\leq 0.35 \cdot 0.35 = \mu(x_1 = 1) \cdot \mu(x_2 = 1).
\]
Rather, we must look at sets that are ``upwards closed'' 
in that if they contain a state they also contain all states with higher values:
\begin{definition}
\label{def:Gcor2vars}
With $x_1$ and $x_2$ program variables, 
the probability distribution $\mu$ has
\ifextra
\begin{itemize}
\item
\emph{\uneg} correlation between $x_1,x_2$ iff for all values $a_1,a_2$,
\[
\mu(x_1 \geq a_1, x_2 \geq a_2) \leq \mu(x_1 \geq a_1) \cdot \mu(x_2 \geq a_2)
\]
\item
\emph{\upos} correlation between $x_1,x_2$ iff for all values $a_1,a_2$,
\[
\mu(x_1 \geq a_1, x_2 \geq a_2) \geq \mu(x_1 \geq a_1) \cdot \mu(x_2 \geq a_2)
\]
\item
\emph{\uindpd} between $x_1,x_2$ iff for all values $a_1,a_2$,
\[
\mu(x_1 \geq a_1, x_2 \geq a_2) = \mu(x_1 \geq a_1) \cdot \mu(x_2 \geq a_2)
\]
\end{itemize}
\fi
\end{definition}
\ifextra
Observe that if $x_1$ has only two possible values, $a$ and $a'$ with $a < a'$,
in Definition~\ref{def:Gcor2vars} we can then
(with $R$ being $\leq$, $\geq$, or $=$)
do a case analysis over $a_1$:
\begin{itemize}
\item
for $a_1 \leq a$, the claims become the trivial
\[
\mu(x_2 \geq a_2)\ \ R\ \ 1 \cdot \mu(x_2 \geq a_2)
\]
\item
for $a_1 > a'$, the claims become the trivial
\[
0\ \ R\ \ 0 \cdot \mu(x_2 \geq a_2)
\]
\item
for $a_1$ with $a < a_1 \leq a'$, the claims amount to
\[
\mu(x_1 = a', x_2 \geq a_2)\ \ R\ \ \mu(x_1 = a') \cdot \mu(x_2 \geq a_2).
\]
\end{itemize}
By doing a similar case analysis on $a_2$,
we see that when there are only two possible values for each variable,
with $a'_1$ the maximum value of $x_1$ and $a'_2$ the maximum value of $x_2$,
Definition~\ref{def:Gcor2vars} is equivalent to
\[
\mu(x_1 = a'_1, x_2 = a'_2)\ R\ \mu(x_1 = a'_1) \cdot \mu(x_2 = a'_2).
\]
We thus have
\begin{observe}
Definition~\ref{def:Gcor22} is a special case of
Definition~\ref{def:Gcor2vars}
\end{observe}
and along the way also see why it would not make sense to use
strict inequalities (``$<$'' or ``$>$'') 
in Definition~\ref{def:Gcor2vars}.
\fi
\begin{example}
The probability distribution $\mu$ from Example~\ref{ex:3vals-neg} has
\uneg\ correlation between $x_1,x_2$. To see that,
first observe that for $i \in 1,2$ we have 
\ifextra
\begin{eqnarray*}
\mu(x_i \geq 2) & = & 0.15 \\
\mu(x_i \geq 1) & = & 0.5
\end{eqnarray*}
and next check the relevant inequalities
\fi
(and a symmetric for $x_1 \geq 1, x_2 \geq 2$):
\begin{eqnarray*}
\mu(x_1 \geq 2, x_2 \geq 2) & = & 0 \leq \mu(x_1 \geq 2) \cdot \mu(x_2 \geq 2)
\\
\mu(x_1 \geq 2, x_2 \geq 1) & = & 0.05 \leq 0.15 \cdot 0.5 = 
\mu(x_1 \geq 2) \cdot \mu(x_2 \geq 1)
\\
\mu(x_1 \geq 1, x_2 \geq 1) & = & 0.25 \leq 0.5 \cdot 0.5 =
\mu(x_1 \geq 1) \cdot \mu(x_2 \geq 1)
\end{eqnarray*}
\end{example}
We can naturally generalize Definition~\ref{def:Gcor2vars}
to an arbitrary number of program variables:
\begin{definition}
\label{def:Gcor}
With $x_1 \ldots x_m$ program variables,
the probability distribution $\mu$ has
\ifextra
\begin{itemize}
\item
\emph{\uneg} correlation between $x_1\ldots x_m$ iff for all values $a_1 \ldots a_m$,
\[
\mu(x_1 \geq a_1, \ldots, x_m \geq a_m) \leq 
\mu(x_1 \geq a_1) \cdot \ldots \cdot \mu(x_m \geq a_m)
\]
\item
\emph{\upos} correlation between $x_1\ldots x_m$ iff for all values $a_1 \ldots a_m$,
\[
\mu(x_1 \geq a_1, \ldots, x_m \geq a_m) \geq 
\mu(x_1 \geq a_1) \cdot \ldots \cdot \mu(x_m \geq a_m)
\]
\item
\emph{\uindpd} between $x_1 \ldots x_m$ 
iff for all values $a_1 \ldots a_m$,
\[
\mu(x_1 \geq a_1, \ldots, x_m \geq a_m) = 
\mu(x_1 \geq a_1) \cdot \ldots \cdot \mu(x_m \geq a_m)
\]
\end{itemize}
\fi
We may write $\corrUneg{\mu}{x_1 \ldots x_m}$
if $\mu$ has \uneg\ correlation between $x_1\ldots x_m$,
and write $\corrUpos{\mu}{x_1 \ldots x_m}$
if $\mu$ has \upos\ correlation between $x_1\ldots x_m$.
\end{definition}
\begin{example}
The probability distribution $\mu$ from Example~\ref{ex:3vars-neg} has
\uneg\ correlation between $x_1,x_2,x_3$. To see that,
first observe that for $i \in 1,2,3$ we have
\ifextra
\[
\mu(x_i \geq 2)  =  0.4
\]
\fi
and next check the relevant inequalities
(omitting symmetric and trivial cases):
\begin{eqnarray*}
\mu(x_1 \geq 2, x_2 \geq 2, x_3 \geq 2) & = & 0.05 \leq 0.064
= \mu(x_1 \geq 2) \cdot \mu(x_2 \geq 2) \cdot \mu(x_3 \geq 2)
\\
\mu(x_1 \geq 2, x_2 \geq 2, x_3 \geq 1) & = & 0.15 \leq 0.16
= \mu(x_1 \geq 2) \cdot \mu(x_2 \geq 2) \cdot \mu(x_3 \geq 1)
\end{eqnarray*}
\end{example}
If there is a correlation between some variables
then any subset has the same correlation:
\begin{lemma}
\label{lem:Uneg-smaller}
Let $V \subseteq V'$ be subsets of program variables, and $\mu$ a probability distribution.
\ifextra
\begin{itemize}
\item
If $\mu$ has \uneg\ correlation between $V'$
then $\mu$ has \uneg\ correlation between $V$.
\item
If $\mu$ has \upos\ correlation between $V'$
then $\mu$ has \upos\ correlation between $V$.
\item
If $\mu$ has \uindpd\ between $V'$
then $\mu$ has \uindpd\ between $V$.
\end{itemize}
\fi
\end{lemma}
\ifextra
\begin{proof}
We consider only the claim about \uneg\ correlation,
and only the case where $V = \{x_1,x_2\}$ and
$V' = \{x_1,x_2,x_3\}$; it will be obvious how to augment to the general case.

Our assumption is that $\mu$ has \uneg\ correlation between
$x_1,x_2,x_3$;
our task is to show that $\mu$ has \uneg\ correlation between
$x_1,x_2$, and for that purpose we must consider arbitrary
values $a_1$ and $a_2$. Let $a_3$ be the least possible value
 (assumed to exist); 
then we infer the desired inequality
\begin{eqnarray*}
& & 
\mu(x_1 \geq a_1, x_2 \geq a_2) \\ 
\mbox{($a_3$ least value)} & = &
\mu(x_1 \geq a_1, x_2 \geq a_2, x_3 \geq a_3) 
\\ \mbox{(assumption)} & \leq &
\mu(x_1 \geq a_1) \cdot \mu(x_2 \geq a_2) \cdot \mu(x_3 \geq a_3) 
\\ \mbox{($\mu(x_3 \geq a_3) = 1$)} & = &
\mu(x_1 \geq a_1) \cdot \mu(x_2 \geq a_2).
\end{eqnarray*}
\end{proof}
\fi
The converse of Lemma~\ref{lem:Uneg-smaller}
does \emph{not} hold, as we shall now show.
\begin{example}
\label{ex:U-pair-only}
Let $\mu$ be defined by the table (missing entries are zero)
\[
\begin{array}{ccc|r}
x_1 & x_2 & x_3 & \mu(x_1,x_2,x_3) \\
\hline \hline
1 & 1 & 2 &   0.3 \\ \hline
1 & 2 & 1 &   0.3  \\ \hline
2 & 1 & 1 &   0.3 \\ \hline
2 & 2 & 2 &   0.1 \\ \hline
\end{array}
\]
Here $\mu$ has \uneg\ correlation 
between $x_1,x_2$ (and any other pair of program variables), because say
\[
\mu(x_1 \geq 2, x_2 \geq 2) = 0.1 \leq 0.16 = 0.4 \cdot 0.4 = \mu(x_1 \geq 2) \cdot \mu(x_2 \geq 2).
\]
But $\mu$ does not have \uneg\ correlation between $x_1,x_2,x_3$,
because
\[
\mu(x_1 \geq 2, x_2 \geq 2, x_3 \geq 2) = 0.1 \not\leq (0.4)^3 = 
\mu(x_1 \geq 2) \cdot \mu(x_2 \geq 2) \cdot \mu(x_3 \geq 2).
\]
\end{example}

\begin{table}[htbp]
\centering
\[
\begin{array}{ccc|r}
\toprule
x_1 & x_2 & x_3 & \mu'(\{(x_1, x_2, x_3)\}) \\
\midrule
 \frac{0}{6} & \frac{3}{6} & \frac{3}{6} & \frac{2}{9} 
\\[1mm]
 \frac{3}{6} & \frac{0}{6} & \frac{3}{6} & \frac{1}{9} 
\\[1mm]
 \frac{0}{6} & \frac{2}{6} & \frac{4}{6} & \frac{1}{4} 
\\[1mm]
 \frac{4}{6} & \frac{2}{6} & \frac{0}{6} & \frac{1}{12}
\\[1mm]
 \frac{1}{6} & \frac{0}{6} & \frac{5}{6} & \frac{1}{5} 
\\[1mm]
 \frac{1}{6} & \frac{5}{6} & \frac{0}{6} & \frac{2}{15} 
\\
\bottomrule
\end{array}
\]

\caption{Probability distribution after one step of (random pair) SSP
with initial state 
$\displaystyle (\frac{1}{6}, \frac{2}{6}, \frac{3}{6})$ .}
\label{tab:uneg-dist}
\end{table}

\subsubsection{Deficiency of \uneg\ Correlation}
It may appear that \uneg\ correlation in a natural way
captures the essence of what we are looking for.
Unfortunately, \uneg\ correlation may \emph{not}
be preserved by one step of SSP, as we shall now show:

\begin{example}
\label{ex:Srinivasan-not-preserveU}
Consider the probability distribution $\mu$ given by
\begin{eqnarray*}
\mu(t) & = & 1 \mbox{ if } 
\displaystyle t = (\frac{1}{6}, \frac{2}{6}, \frac{3}{6})
\\[1mm]
\mu(t) & = & 0 \mbox{ otherwise }
\end{eqnarray*}
which obviously has \uneg\ correlation, even \uindpd.
It is not hard to see that one step of SSP,
as described in Section~\ref{subsec:srinivasan-impl}
(with $\alpha$ choosing randomly),
will transform $\mu$ into $\mu'$ given by Table~\ref{tab:uneg-dist}.
But $\mu'$ does \emph{not} have \uneg\ correlation, because
\[
\mu'(x_1 \geq \frac{4}{6}, x_2 \geq \frac{2}{6}, x_3 \geq 0) =
\frac{1}{12} > \frac{1}{12} \cdot \frac{31}{45} \cdot 1 =
\mu'(x_1 \geq \frac{4}{6}) \cdot \mu'(x_2 \geq \frac{2}{6}) \cdot
\mu'(x_3 \geq 0).
\]
To understand this, observe that $x_1 = \frac{4}{6}$ can only happen
if the active indices chosen are 1 and 3, in which case 
$x_2$ will not change but remain $\frac{2}{6}$; thus knowing that
$x_1 \geq \frac{4}{6}$ makes it more likely (even certain)
that $x_2 \geq \frac{2}{6}$.
\end{example}
As a remedy, we shall introduce another kind of correlation, called
\eneg\ correlation,
which \emph{is} preserved 
by one step of SSP
(as we shall show in Section~\ref{sec:preserveE-Srinivasan}).

\subsection{\ecorr-correlation}
Recall from probability theory that for probabilistically independent random
variables, taking the expected value is a multiplicative operator; 
this motivates
\begin{definition}
\label{def:Ecor2indpd}
The probability distribution $\mu$ has \eindpd\ between $x_1,x_2$ iff
\[
\expec{\mu}{x_1 \cdot x_2} = \expec{\mu}{x_1} \cdot \expec{\mu}{x_2}
\]
\end{definition}
where 
\[
\expec{\mu}{x_i \cdot x_j} =
\sum_{a_i,a_j \in \Value} a_i \cdot a_j \cdot \mu(x_i = a_i, x_j = a_j).
\]
This in turn suggests:
\begin{definition}
\label{def:Ecor2}
The probability distribution $\mu$ has
\ifextra
\begin{itemize}
\item
\emph{\eneg} correlation between $x_1,x_2$ iff 
\[
\expec{\mu}{x_1 \cdot x_2} \leq \expec{\mu}{x_1} \cdot \expec{\mu}{x_2}
\]
\item
\emph{\epos} correlation between $x_1,x_2$ iff 
\[
\expec{\mu}{x_1 \cdot x_2} \geq \expec{\mu}{x_1} \cdot \expec{\mu}{x_2}
\]
\end{itemize}
\fi
\end{definition}

\begin{example}
Let us study Examples~\ref{ex:simple-neg}, \ref{ex:simple-pos} and \ref{ex:simple-indpd}.
For $i \in 1,2$ we have
\[
\expec{\mu^N}{x_i} = \expec{\mu^P}{x_i} = \expec{\mu^I}{x_i} = 1.5
\]
We now see that
\begin{itemize}
\item
$\mu^N$ has \eneg\ correlation
between $x_1,x_2$ because 
\begin{eqnarray*}
& &
\expec{\mu^N}{x_1 \cdot x_2} = 1 \cdot 1 \cdot 0.1 +
1 \cdot 2 \cdot 0.4 + 2 \cdot 1 \cdot 0.4 + 2 \cdot 2 \cdot 0.1 =
2.1 \\ & \leq & (1.5)^2 = \expec{\mu^N}{x_1} \cdot \expec{\mu^N}{x_2}
\end{eqnarray*}
\item
$\mu^P$ has \epos\ correlation
between $x_1,x_2$ because 
\ifextra
\begin{eqnarray*}
& &
\expec{\mu^N}{x_1 \cdot x_2} = 1 \cdot 1 \cdot 0.4 +
1 \cdot 2 \cdot 0.1 + 2 \cdot 1 \cdot 0.1 + 2 \cdot 2 \cdot 0.4 = 
2.4 \\ &  \geq  &   (1.5)^2 =
 \expec{\mu^N}{x_1} \cdot \expec{\mu^N}{x_2}
\end{eqnarray*}
\fi
\item
$\mu^I$ has \eindpd\
between $x_1,x_2$ because 
\ifextra
\begin{eqnarray*}
& &
\expec{\mu^I}{x_1 \cdot x_2} = 1 \cdot 1 \cdot 0.25 +
1 \cdot 2 \cdot 0.25 + 2 \cdot 1 \cdot 0.25 + 2 \cdot 2 \cdot 0.25 = 
2.25  \\ & = &  (1.5)^2 = \expec{\mu^I}{x_1} \cdot \expec{\mu^I}{x_2}
\end{eqnarray*}
\fi
\end{itemize}
\end{example}

\begin{example}
The probability distribution $\mu$ from Example~\ref{ex:3vals-neg} has
\eneg\ correlation between $x_1,x_2$:
observe that for $i \in 1,2$ we have
\ifextra
\[
\expec{\mu}{x_i} = 0 \cdot 0.5 + 1 \cdot 0.35 + 2 \cdot 0.15 = 0.65
\]
and that
\[
\expec{\mu}{x_1 \cdot x_2} =
0 \cdot 0.75 + 1 \cdot 0.15 + 2 \cdot 0.1 + 4 \cdot 0 = 0.35
\]
\fi
so the claim follows because
$0.35 \leq (0.65)^2$.
\end{example}
Let us now extend Definitions~\ref{def:Ecor2} and \ref{def:Ecor2indpd} 
to more than two program variables. For that purpose,
we extend the definition of expected value
to a general product of program variables:
\begin{definition}
\label{def:expec-product}
With $I$ a subset of $\fromtoset{1}{m}$, 
$\expec{\mu}{\prod_{i \in I} x_i}$ is given by
\[
\expec{\mu}{\prod_{i \in I} x_i} =
\sum_{\{a_i \in \Value\ \mid\ i \in I\}} \left( \left( \prod_{i \in I}a_i \right) \cdot 
\mu(\{x_i = a_i\ \mid\ i \in I\}) \right).
\]
\end{definition}
Then we \emph{may} be tempted to declare that $\mu$ has \eneg\ correlation 
between $x_1,x_2,x_3$ iff 
\[
\expec{\mu}{x_1 \cdot x_2 \cdot x_3} \leq 
\expec{\mu}{x_1} \cdot \expec{\mu}{x_2} \cdot \expec{\mu}{x_3}.
\]
which in
\cite{BaoGHT22}[p.4] is referred as ``negative covariance''.
But now consider the $\mu$ given by
\[
\mu(x_1 = 1, x_2 = 1, x_3 = 0) = \mu(x_1 = 0, x_2 = 0, x_3 = 1) = 0.5.
\]
Then $\expec{\mu}{x_1 \cdot x_2 \cdot x_3} = 0 < 
\expec{\mu}{x_1} \cdot \expec{\mu}{x_2} \cdot \expec{\mu}{x_3}$
but because $x_1,x_2$ always have the same value
the correlation between $x_1,x_2$ is not negative but positive
(as $\expec{\mu}{x_1 \cdot x_2} = \frac{1}{2} > \frac{1}{4}
= \expec{\mu}{x_1} \cdot \expec{\mu}{x_2}$).

This motivates that we consider not just 
$x_1 \ldots x_m$ but \emph{all} subsets of $\{x_1,\ldots,x_m\}$:
\begin{definition}
\label{def:Ecor}
With $x_1 \ldots x_m$ program variables,
the probability distribution $\mu$ has
\ifextra
\begin{itemize}
\item
\emph{\eneg} correlation between $x_1\ldots x_m$ iff for all 
$I \subseteq \fromtoset{1}{m}$,
\[
\expec{\mu}{\prod_{i \in I} x_i} \leq 
\prod_{i \in I} \expec{\mu}{x_i}
\]
\item
\emph{\epos} correlation between $x_1\ldots x_m$ iff for all 
$I \subseteq \fromtoset{1}{m}$,
\[
\expec{\mu}{\prod_{i \in I} x_i} \geq 
\prod_{i \in I} \expec{\mu}{x_i}
\]
\item
\emph{\eindpd} between $x_1\ldots x_m$ iff for all 
$I \subseteq \fromtoset{1}{m}$,
\[
\expec{\mu}{\prod_{i \in I} x_i} =
\prod_{i \in I} \expec{\mu}{x_i}
\]
\end{itemize}
\fi
We may write $\corrEneg{\mu}{x_1 \ldots x_m}$
if $\mu$ has \eneg\ correlation between $x_1\ldots x_m$,
and write $\corrEpos{\mu}{x_1 \ldots x_m}$
if $\mu$ has \epos\ correlation between $x_1\ldots x_m$.
\end{definition}
\ifextra
When $I$ is a singleton or empty, the (in)equalities are trivial; hence:
\fi
\begin{observe}
In Definition~\ref{def:Ecor}, it suffices to check $I$ with
$|I| \geq 2$; hence it has Definition~\ref{def:Ecor2} (and Definition~\ref{def:Ecor2indpd})
as a special case.
\end{observe}
\begin{example}
The probability distribution $\mu$ from Example~\ref{ex:3vars-neg} has
\eneg\ correlation between $x_1,x_2,x_3$. To see that,
first observe that for $i \in 1,2,3$ we have
\[
\expec{\mu}{x_i} = 1 \cdot 0.6 + 2 \cdot 0.4 = 1.4
\]
and that for $i \neq j \in 1,2,3$ we have
\[
\expec{\mu}{x_i \cdot x_j} = 1 \cdot 0.35
+ 2 \cdot 0.5 + 4 \cdot 0.15 = 1.95
\]
and that
\[
\expec{\mu}{x_1 \cdot x_2 \cdot x_3} =
1 \cdot 0.2 + 2 \cdot 0.45 + 4 \cdot 0.3 + 8 \cdot 0.05 = 2.7
\]
so that the claim follows from the inequalities (and similar)
\begin{eqnarray*}
\expec{\mu}{x_1 \cdot x_2 \cdot x_3} = 2.7 & < & (1.4)^3 = 
\expec{\mu}{x_1} \cdot \expec{\mu}{x_2} \cdot \expec{\mu}{x_3}
\\
\expec{\mu}{x_1 \cdot x_2} = 1.95 & < & (1.4)^2 = 
\expec{\mu}{x_1} \cdot \expec{\mu}{x_2}
\end{eqnarray*}
\end{example}
It is immediate from Definition~\ref{def:Ecor} that
\ecorr-correlation satisfies (as does \ucorr-correlation, cf.~Lemma~\ref{lem:Uneg-smaller})
that if is a correlation between some variables
then any subset has the same correlation:
\begin{lemma}
\label{lem:Eneg-smaller}
Let $V \subseteq V'$ be subsets of program variables, and $\mu$ a probability distribution.
\ifextra
\begin{itemize}
\item
If $\mu$ has \eneg\ correlation between $V'$
then $\mu$ has \eneg\ correlation between $V$.
\item
If $\mu$ has \epos\ correlation between $V'$
then $\mu$ has \epos\ correlation between $V$.
\item
If $\mu$ has \eindpd\ between $V'$
then $\mu$ has \eindpd\ between $V$.
\end{itemize}
\fi
\end{lemma}

\begin{example}
Consider again Example~\ref{ex:sriniv-intro2},
with $t = (0.2, 0.4, 0.6, 0.8)$.
Appendix~\ref{subsec:exEneg} lists the probability
distribution after one step of SSP (with $\alpha$ choosing
randomly),
and verifies that it has \eneg\ correlation.
(As predicted by a general result,
stated as Proposition~\ref{prop:Srinivisan-preservesE}.)
\end{example}

Our definition of \eneg\ correlation can be viewed as a special
case, with the functions $f$ and $g$ being the identity,
of negative association as referred to in
say \cite{DubhashiJR07,BaoGHT22}.
Employing a weaker definition makes reasoning easier,
and suffices to prove negative correlation of SSP,
but causes an anomaly as we shall now describe.

\subsubsection{Deficiency of \eneg\ Correlation}
A key advantage of \eneg\ correlation is that it is
preserved (as to be shown in 
Section~\ref{sec:preserveE-Srinivasan}) by one step of SSP. 
But perhaps surprisingly, \eneg\ correlation is
\emph{not} preserved by simple subtraction:
\begin{example}
\label{ex:notEpreserve}
Recall the probability distribution $\mu$ from 
Example~\ref{ex:U-pair-only} which we saw does
\emph{not} have \uneg\ correlation between $x_1,x_2,x_3$.
But $\mu$ \emph{does} have \eneg\ correlation between $x_1,x_2,x_3$\ifextra.
To see that, 
first observe that for $i \in 1,2,3$ we have
\[
\expec{\mu}{x_i} = 2 \cdot 0.4 + 1 \cdot 0.6 = 1.4
\]
and that for $i \neq j \in 1,2,3$ we have
\[
\expec{\mu}{x_i \cdot x_j} = 2 \cdot 2 \cdot 0.1 + 2 \cdot 1 \cdot 0.6 +
1 \cdot 1 \cdot 0.3 = 1.9
\]
and that
\[
\expec{\mu}{x_1 \cdot x_2 \cdot x_3} =
2 \cdot 2 \cdot 2 \cdot 0.1 + 2 \cdot 1 \cdot 1 \cdot 0.9 = 2.6
\]
so that the claim follows from the inequalities 
\fi
\begin{eqnarray*}
\expec{\mu}{x_1 \cdot x_2 \cdot x_3} = 2.6 & < & (1.4)^3 = 
\expec{\mu}{x_1} \cdot \expec{\mu}{x_2} \cdot \expec{\mu}{x_3}
\\
\expec{\mu}{x_1 \cdot x_2} = 1.9 & < & (1.4)^2 = 
\expec{\mu}{x_1} \cdot \expec{\mu}{x_2}
\end{eqnarray*}
But now consider a command that (cf.~Example~\ref{ex:addc}) 
subtracts 1 from each program variable.
That command will transform the probability distribution $\mu$
from Example~\ref{ex:U-pair-only}
into a probability distribution $\mu'$ given by the table
\[
\begin{array}{ccc|r}
x_1 & x_2 & x_3 & \mu'(x_1,x_2,x_3) \\
\hline \hline
0 & 0 & 1 &   0.3 \\ \hline
0 & 1 & 0 &   0.3  \\ \hline
1 & 0 & 0 &   0.3 \\ \hline
1 & 1 & 1 &   0.1 \\ \hline
\end{array}
\]
\ifextra
where for each $i \in 1,2,3$ we have
\[
\expec{\mu'}{x_i} = 1 \cdot 0.4 + 0 \cdot 0.6 = 0.4
\]
and where
\[
\expec{\mu'}{x_1 \cdot x_2 \cdot x_3} = 
1 \cdot 0.1 + 0 \cdot 0.9 = 0.1
\]
so because\fi
\[
\expec{\mu'}{x_1 \cdot x_2 \cdot x_3} = 0.1 \not\leq (0.4)^3 =
\expec{\mu'}{x_1} \cdot \expec{\mu'}{x_2} \cdot \expec{\mu'}{x_3}
\]
\ifextra
we see that
$\mu'$ does \emph{not} have \eneg\ correlation between 
$x_1,x_2,x_3$.
\fi
\end{example}
On the other hand, the given command does preserve \uneg\ correlation
(cf.~Section~\ref{subsec:preserveU}).

\subsection{Relationship between E/\ucorr-correlation}
\label{subsec:relateE-U}
In this section we shall investigate the how the two notions of correlation
relate. It turns out that they coincide in two important cases:
\begin{itemize}
\item when the only values are 0 and 1, 
cf.~Proposition~\ref{prop:binary-UEcoincide}, or 
\item
when there are only two program variables,
each able to assume only two values,
cf.~Proposition~\ref{prop:negcorr-two-two-coincide}.
\end{itemize}
On the other hand, we may have \ecorr-correlation but not \ucorr-correlation
even when
\begin{itemize}
\item
there are only two program variables, but these can
assume more than two values,
as in Example~\ref{ex:EnotG2vars}
\item
each program variable may assume only two values,
but there are more than two program variables,
as in Example~\ref{ex:EnotG2vals}.
\end{itemize}
For an example with \ucorr-correlation but not \ecorr-correlation
we need negative values, as in 
Example~\ref{ex:GnotE},
because 
\uneg\ correlation implies \eneg\ correlation
where $\Value$ contains no negative values,
cf.~Proposition~\ref{prop:negcorr-nonneg-UthenE}.

\begin{restatable}{proposition}{propbinaryUEcoincide}\label{prop:binary-UEcoincide}
Assume that the values are binary, that is, $\Value = \{0,1\}$.
Then $\mu$ has \eneg\ correlation (\epos\ correlation,
\eindpd) between $x_1\ldots x_m$ iff
$\mu$ has \uneg\ correlation (\upos\ correlation,
\uindpd) between $x_1 \ldots x_m$.
\end{restatable}

\begin{restatable}{proposition}{propnegcorrtwotwocoincide}\label{prop:negcorr-two-two-coincide}
Assume that there are only two program variables, $x_1$ and $x_2$,
and that each can assume only two values.
Then $\mu$ has \eneg\ correlation (\epos\ correlation,
\eindpd) between $x_1,x_2$ iff
$\mu$ has \uneg\ correlation (\upos\ correlation,
\uindpd) between $x_1,x_2$.
\end{restatable}

\begin{restatable}{proposition}{propnegcorrnonnegUthenE}\label{prop:negcorr-nonneg-UthenE}
Assume that all values in $\Value$ are non-negative.
If $\mu$ has \uneg\ correlation 
(\upos\ correlation, \uindpd)
then $\mu$ has \eneg\ correlation
(\epos\ correlation, \eindpd).
\end{restatable}

\begin{table}[htbp]
\centering
\begin{subtable}[t]{0.3\textwidth}
\centering
\begin{tabular}{cc|r}
\toprule
$x_1$ & $x_2$ & $\mu(x_1,x_2)$ \\
\midrule
  0 &  0 &    0.04 \\[1mm]
  1 &  1 &    0.04 \\[1mm]
  1 &  2 &    0.44 \\[1mm]
  2 &  1 &   0.44 \\[1mm]
  2 &  2 & 0.04 \\
\bottomrule
\end{tabular}
\caption{$\mu$: \eneg, not \uneg}
\end{subtable}
\hspace{0.75cm}
\begin{subtable}[t]{0.3\textwidth}
\centering
\begin{tabular}{rrr|r}
\toprule
$x_1$ & $x_2$ & $x_3$ & $\mu(x_1, x_2, x_3)$ \\
\midrule
  1 &  1 &  1  &   0.01 \\[1mm]
  1 &  1 & -1  &   0.08 \\[1mm]
  1 & -1 &  1  &   0.08 \\[1mm]
  -1 &  1 &  1  &  0.08 \\[1mm]
  1 &  -1 &  -1  & 0.18 \\[1mm]
  -1 &  1 &  -1  &  0.18 \\[1mm]
  -1 &  -1 &  1  &  0.18 \\[1mm]
  -1 &  -1 &  -1  &  0.21 \\
\bottomrule
\end{tabular}
\caption{$\mu$: \uneg, not \eneg}
\end{subtable}

\caption{E/\ucorr-correlation.}
\label{tab:eu-corr}
\end{table}

\begin{example}
\label{ex:EnotG2vars}
Assume that $\mu$ is given by Table~\ref{tab:eu-corr}(a).
Then $\mu$ has \eneg\ correlation 
but \emph{not} \uneg\ correlation between $x_1,x_2$. 
(This doesn't contradict Proposition~\ref{prop:negcorr-two-two-coincide} 
since $x_1,x_2$ can assume three values.)

\ifextra
To show that $\mu$ has \eneg\ correlation between $x_1,x_2$,
observe that for $i \in \{1,2\}$,
\[
\expec{\mu}{x_i} = 
1 \cdot \mu(x_i = 1)
+ 2 \cdot \mu(x_i = 2)
= 0.48 + 2 \cdot 0.48 = \mathbf{1.44}
\]
and that
\begin{eqnarray*}
\expec{\mu}{x_1 \cdot x_2} & = & 
(1 \cdot 1) \cdot \mu(x_1 = 1, x_2 = 1) \\[1mm]
& + & 
(1 \cdot 2) \cdot \mu(x_1 = 1, x_2 = 2) \\[1mm]
& + & 
(2 \cdot 1) \cdot \mu(x_1 = 2, x_2 = 1) \\[1mm]
& + & 
(2 \cdot 2) \cdot \mu(x_1 = 2, x_2 = 2) \\[2mm]
& = & 
0.04 + 2 \cdot 0.44 + 2 \cdot 0.44 + 4 \cdot 0.04 = \mathbf{1.96}
\end{eqnarray*}
and thus we have the desired relation
\fi
\[
\expec{\mu}{x_1 \cdot x_2} = 1.96 \leq (1.44)^2 = 
\expec{\mu}{x_1} \cdot \expec{\mu}{x_2}.
\]
To show that $\mu$ does not have \uneg\ correlation
between $x_1,x_2$, observe that
\[
\mu(x_1 \geq 1, x_2 \geq 1) 
= 0.96 > (0.96)^2 =
\mu(x_1 \geq 1) \cdot
\mu(x_2 \geq 1).
\]
\end{example}

\begin{example}
\label{ex:EnotG2vals}
With $\mu$ as defined in Example~\ref{ex:U-pair-only}, 
we saw in that example that $\mu$ does not have \uneg\ correlation between
$x_1,x_2,x_3$, but
saw in Example~\ref{ex:notEpreserve}
that $\mu$ does have 
\eneg\ correlation between $x_1,x_2,x_3$.
\end{example}

\begin{example}
\label{ex:GnotE}
Assume that $\mu$ is given by Table~\ref{tab:eu-corr}(b).
Then $\mu$ has \uneg\ correlation 
but \emph{not} \eneg\ correlation.
To demonstrate that $\mu$ has \uneg\ correlation,
\ifextra
observe that
\begin{eqnarray*}
\mu(x_i \geq 1) & = & 0.35 \mbox{ for } i \in \{1,2,3\} 
\\[1mm]
\mu(x_i \geq 1, x_j \geq 1) & = & 0.09 \mbox{ for } i \neq j \in \{1,2,3\} 
\\[1mm]
\mu(x_1 \geq 1, x_2 \geq 1, x_3 \geq 1) & = & 0.01
\end{eqnarray*}
Now \fi\ consider values $a_1,a_2,a_3 \in \{-1,1\}$ to show
\[
\mu(x_1 \geq a_1, x_2 \geq a_2, x_3 \geq a_3)\ \leq\
\mu(x_1 \geq a_1) \cdot \mu(x_2 \geq a_2) \cdot \mu(x_3 \geq a_3).
\]
We must consider 4 cases:
\begin{enumerate}
\item
$a_i = 1$ for all $i \in \fromtoset{1}{3}$:
then the claim is $0.01 \leq (0.35)^3$ which is true
\item
$a_i = 1$ for exactly two $i \in \fromtoset{1}{3}$:
the claim is $0.09 \leq (0.35)^2$ which is true
\item
$a_i = 1$ for exactly one $i \in \fromtoset{1}{3}$:
the claim is $0.35 \leq (0.35)^1$ which is true
\item
$a_i = 1$ for no $i \in \fromtoset{1}{3}$:
the claim is $1 \leq 1$ which is true.
\end{enumerate}
To show that $\mu$ does not have \eneg\ correlation,
observe that
\[
\expec{\mu}{x_1 \cdot x_2 \cdot x_3} = 
1 \cdot 0.01 - 3 \cdot 0.08 + 3 \cdot 0.18 - 0.21 \\[2mm]
= 
\mathbf{0.1}
\]
and that for $i \in \{1,2,3\}$,
\[
\expec{\mu}{x_i} = 
1 \cdot \mu(x_i = 1) + (-1) \cdot \mu(x_i = -1)
= 0.35 - 0.65 = \mathbf{-0.3}
\]
and thus it is \emph{not} the case that
$\expec{\mu}{x_1 \cdot x_2 \cdot x_3} \leq 
\expec{\mu}{x_1} \cdot
\expec{\mu}{x_2} \cdot
\expec{\mu}{x_3}$.

\end{example}

\section{Completing Correctness Proof for SSP}
\label{sec:preserveE-Srinivasan}
We now revisit SSP as
introduced and described in Section~\ref{sec:srinivasan},
where one issue was left unresolved and deferred to this section:
that the process results in negative correlation between the program variables.
\begin{example}
Looking back at Example~\ref{ex:SSP-simulate},
where $x_1$ must be selected with probability $0.2$
and $x_4$ with probability $0.8$, \uneg\ correlation
demands that the probability $p_{14}$ that $x_1$ and $x_4$ are both selected 
is at most $0.2 \cdot 0.8 = 0.16$. But that is indeed the case,
no matter whether $\alpha$ picks randomly (then $p_{14} \approx 0.0944$)
or $\alpha$ always picks the smallest pair (then $p_{14} \approx 0.1333$).
\end{example}
Recall from Example~\ref{ex:Srinivasan-not-preserveU}
that we a step of SSP may not preserve \uneg\ correlation.
On the other hand, 
it is indeed a loop invariant for
the sampling process (as described by the pseudocode
in Section~\ref{subsec:ssp-pseudo})
that there is \eneg\ correlation between the variables,
in that we have
(referring to the terminology
introduced in Section~\ref{sec:srinivasan}):
\begin{restatable}{proposition}{propSrinivasanpreservesE}\label{prop:Srinivisan-preservesE}
For all $j \geq 1$,
if $\mu^j$ has \eneg\ correlation between $x_1 \ldots x_m$
then also $\mu^{j+1}$ has \eneg\ correlation between $x_1 \ldots x_m$.
\end{restatable} 
The initial distribution $\mu^1$,
where $\mu^1(p_1,\ldots,p_m) = 1$ but $\mu^1(t) = 0$ otherwise,
has \eindpd\ between $x_1 \ldots x_m$
because for all $I \subseteq \fromtoset{1}{m}$
we have 
\[
\expec{\mu^1}{\prod_{i \in I} x_i} = 
\prod_{i \in I} p_i
= \prod_{i \in I} \expec{\mu^1}{x_i}
\]
Thus $\mu^1$ also has \eneg\ correlation
between $x_1 \ldots x_m$,
so Proposition~\ref{prop:Srinivisan-preservesE} allows us 
to prove by induction that  $\mu^j$ has \eneg\ correlation
between $x_1 \ldots x_m$ for all $j \geq 1$, 
in particular 
\begin{quote}
the resulting distribution $\mu^S$ has \eneg\ correlation between $x_1 \ldots x_m$. 
\end{quote}
Because the only values relevant for $\mu^S$ are 0 and 1,
we see from Proposition~\ref{prop:binary-UEcoincide}
that 
\begin{quote}
$\mu^S$ has also \uneg\ correlation 
between $x_1 \ldots x_m$.
\end{quote}
We conclude that Requirement~\ref{req:sri3} 
from Section~\ref{subsec:srinivasan-spec} is satisfied,
which together with the results proved in
Section~\ref{subsec:ssp-analysis} establishes:
\begin{theorem}
The implementation of SSP described in Section~\ref{subsec:srinivasan-impl}
satisfies the 3 requirements put forward in Section~\ref{subsec:srinivasan-spec}.
\end{theorem}
We thus know that for any initial distribution,
the distribution $\mu^S$ eventually produced by SSP 
satisfies negative correlation, something that for a given distribution
would require time exponential in $m$ to check
(no matter whether we check for \uneg\ or \eneg\ correlation).

In particular, we know that for given $I \subseteq \fromtoset{1}{m}$,
as in \cite{Srinivasan01} we have the inequality 
\[
\mu^S(\{x_i = 1\ \mid\ i \in I\})
\leq
\prod_{i \in I} \mu^S(x_i = 1)
\]
since  with $a_i = 1$ for $i \in I$ but $a_i = 0$ for $i \notin I$,
\[
\mu^S(\{x_i = 1\ \mid\ i \in I\})
 =
\mu^S(\{x_i \geq a_i\ \mid\ i \in \fromtoset{1}{m}\})
\leq
\prod_{i \in \fromtoset{1}{m}} \mu^S(x_i \geq a_i)
=
\prod_{i \in I} \mu^S(x_i = 1)
\]
In addition, \cite{Srinivasan01} claims the inequality 
\ifextra
\[
\mu^S(\{x_i = 0\ \mid\ i \in I\})
\leq
\prod_{i \in I} \mu^S(x_i = 0)
\]
\fi
which we do not have immediately, but which we can obtain by
introducing ghost variables
$y_1 \ldots y_m$ such that at any time,
$y_i = 1 - x_i$ for all $i \in \fromtoset{1}{m}$.
Then, just as we prove that SSP preserves negative correlation
between $x_1 \ldots x_m$, in a symmetric way we can prove that 
SSP preserves negative correlation between $y_1 \ldots y_m$.
Hence
$\mu^S(\{y_i = 1\ \mid\ i \in I\}) \leq \prod_{i \in I} \mu^S(y_i = 1)$
which amounts to the desired
$\mu^S(\{x_i = 0\ \mid\ i \in I\})
\leq \prod_{i \in I} \mu^S(x_i = 0)$.

To prove Proposition~\ref{prop:Srinivisan-preservesE}
\ifextra (as done in Appendix) \fi
which states that each step of SSP preserves \eneg\ correlation,
we need the following result which provides the relevant inequality
for a fixed pair selected from $AP(t)$:
\begin{lemma}
\label{lem:sri-req3-key}
For all tuples $t$ with $S_q(t)$, and for all $(i,j) \in AP(t)$,
with $t'_1 = T_1(t,i,j)$ and $t'_2 = T_2(t,i,j)$ we have
\[
t'_1 (i) \cdot t'_1(j) \cdot p(t,t'_1) 
  + 
t'_2(i) \cdot t'_2(j) \cdot p(t,t'_2)  
     \leq
  t(i) \cdot t(j) \cdot \alpha(t,i,j).
\]
\end{lemma}
\ifextra
\begin{proof}
If $t(i) + t(j) \leq 1$ then $t'_1(i) = 0 = t'_2(j)$ 
and the claim is trivial\ifextra\ (as $S_q(t)$ and hence $t(i),t(j) \geq 0$)\fi.

Let us thus assume that $t(i) + t(j) > 1$.
Then the claim is that, with $x = t(i)$ and $w = t(j)$:
\[
1 \cdot (x + w - 1) \cdot \frac{1 - w}{2 - x - w} \cdot \alpha(t,i,j)
  +
(x + w - 1) \cdot 1 \cdot \frac{1 - x}{2 - x - w} \cdot \alpha(t,i,j)
 \leq
x \cdot w \cdot \alpha(t,i,j)
\]
so it suffices to prove
\[
x + w - 1 \leq x \cdot w
\]
which follows because 
\ifextra(as $S_q(t)$ and hence $t(i),t(j) \leq 1$)\fi
\[
x \cdot w - x - w + 1 = (1 - x) \cdot (1  - w) \geq 0.
\]
\end{proof}
\fi

\section{Preservation Properties}
\label{sec:preserve}
We shall now investigate sufficient conditions 
for a command $C$ to preserve correlation (positive or negative).
The kind of command we shall study will be a probabilistic choice
between $n$ (non-probabilistic) commands ($n \geq 1$),
each command $C_j$ chosen with probability $p_j$ (with $p_1 + \ldots p_n = 1$) 
and each updating some of the $m$ program variables ($m \geq 2$).
We write such a command as $\choiceC{j}{\fromtoset{1}{n}}{p_j}{C_j}$,
and when $n = 2$ we may (cf.~Example~\ref{ex:add-or-sub}) write it
$\choiceCt{C_1}{p}{C_2}$ which means that $C_1$ is chosen with
probability $p$ (and thus $C_2$ is chosen with probability $1 - p$).
Each $C_j$ is a \emph{state transformer}, 
that is a representation of a function that transforms a state $s$
into a state $C_j(s)$. Thus $C$ corresponds to a transition system
(cf.~Section~\ref{subsec:transitions})
with one (implicit) control point,
where the function $P$ is given by
\[
P(s,s') = \sum_{j \in \fromtoset{1}{n}\ \mid\ C_j(s) = s'} p_j
\]
The command $C$ thus induces, cf.~Definition~\ref{def:mutransform},
a transformation which
from a probability distribution $\mu$ yields a probability distribution
$\mu' = \semb{C}\mu$, given by 
\ifextra
\[
\mu'(s') =  \sum_{s} \left( \mu(s) \cdot P(s,s') \right)
\]
\fi
\begin{lemma}
\label{lem:mu-choice}
For given $s'$ we have
$\displaystyle
\mu'(s') = \sum_{j \in \fromtoset{1}{n}} \left( p_j \cdot
 \sum_{s\ \mid\ C_j(s) = s'} \mu(s) \right)$ 
\end{lemma}
\ifextra
\begin{proof}
\begin{eqnarray*}
\mu'(s') & = & \sum_{s} \left( \mu(s) \cdot P(s,s') \right)
 \\ & = & \sum_s \left( \mu(s) \cdot \sum_{j \in \fromtoset{1}{n}\ \mid\ C_j(s) = s'} p_j \right)
 \\ & = & \sum_{j \in \fromtoset{1}{n}} \left( p_j \cdot
 \sum_{s\ \mid\ C_j(s) = s'} \mu(s) \right)
\end{eqnarray*}
\end{proof}
\fi
\ifextra
We shall investigate conditions for when $C$ is such that
$\semb{C}$ preserves a certain correlation,
in the following sense:
\begin{definition}
We say that $C$ preserves \uneg\ correlation between 
the variables in $V$, written
\linebreak
$\presUneg{C}{V}$,
if for all probability distributions $\mu$
such that $\corrUneg{\mu}{V}$
also $\corrUneg{\semb{C}\mu}{V}$.

Similarly, we define that $C$ between the variables in $V$:
\begin{itemize}
\item
preserves \upos\ correlation, written
$\presUpos{C}{V}$
\item
preserves  \eneg\ correlation, written
$\presEneg{C}{V}$
\item
preserves \epos\ correlation, written
$\presEpos{C}{V}$.
\end{itemize}
\end{definition}
\fi
\ifextra
In Section~\ref{subsec:preserveE} we shall present general conditions
sufficient for \ecorr-correlation to be preserved,
and in Section~\ref{subsec:preserveU} we shall present general conditions
sufficient for \ucorr-correlation to be preserved.

In Section~\ref{subsec:frame} we shall study ``frame properties'':
if a command preserves correlation between some variables,
will it then also preserve correlation between a larger set of 
variables where those added are not touched by the command?

Whereas all of the above assumes a loop that goes on forever,
in Section~\ref{subsec:random-guard} we shall study what may happen
if the loop may randomly terminate.
\fi

\ifextra
\subsection{Conditions for Preserving \ecorr-correlation}
\label{subsec:preserveE}
We have seen (Section~\ref{sec:preserveE-Srinivasan})
that \eneg\ correlation is preserved 
by one step of SSP. 
We shall now investigate sufficient conditions
for a command
$C = \choiceC{j}{\fromtoset{1}{n}}{p_j}{C_j}$ 
to preserve \eneg\ correlation.

Let us first consider the situation where $n = 1$,
and $C$ (that is, $C_1$) adds a constant
to each program variable 
(cf.~Example~\ref{ex:addc}).
In general, such a command may not
preserve \eneg\ correlation,
as we saw in Example~\ref{ex:notEpreserve} which involved
adding a negative number.
On the other hand, in the absence of negative constants,
\ecorr-correlation is preserved:
\begin{restatable}{proposition}{propaddnonnegpreservesE}\label{prop:add-nonneg-preservesE}
Assume that the effect of the command $C$ 
is that to each program variable $x_i$ a non-negative number $c_i$ 
is added.
(That is: for all stores $s$, and all $i \in \fromtoset{1}{m}$,
$C(s)(x_i) = s(x_i) + c_i$.)

Then, whenever the command $C$
transforms the probability distribution $\mu$ into
the probability distribution $\mu'$,
if $\mu$ has \eneg\ correlation (\epos\ correlation,
\eindpd) between $x_1 \ldots x_m$
then also $\mu'$ has \eneg\ correlation
(\epos\ correlation, \eindpd) between $x_1 \ldots x_m$.
\end{restatable}

We shall now consider probabilistic choice, 
and first investigate the special case where there are 
only two program variables and only two choices, each adding a constant 
to each program variable. 
Then we can phrase simple conditions
for \ecorr-correlation to be preserved:
\begin{restatable}{proposition}{propbinarypreserveE}\label{prop:binary-preserveE}
Assume that $C_1$ and $C_2$ each adds a constant to each of the program
variables $x_1$, $x_2$; thus there exists $c_1, c_2, d_1, d_2$ such 
that we can write (using standard notation for parallel assignment)
\[
\begin{array}{clll}
C_1: & x_1,\;x_2 & \leftarrow & x_1 + c_1 + d_1,\; x_2 + c_2 + d_2
\\[2mm]
C_2: & x_1,\;x_2 & \leftarrow & x_1 + c_1, \; x_2 + c_2
\end{array}
\]
Then, with $\mu' = \semb{\choiceCt{C_1}{p}{C_2}}\, \mu$,
\begin{itemize}
\item
if $d_1 \cdot d_2 \leq 0$ then:
if $\mu$ has \eneg\ correlation between $x_1,x_2$
then so has $\mu'$
\item
if $d_1 \cdot d_2 \geq 0$ then:
if $\mu$ has \epos\ correlation between $x_1,x_2$
then so has $\mu'$.
\end{itemize}
\end{restatable}
\ifextra
\begin{example}
From Proposition~\ref{prop:binary-preserveE},
we see that a probabilistic choice between
\begin{eqnarray*}
x_1,\;x_2 & \leftarrow & x_1 + 5,\; x_2 + 3 
\\
x_1,\;x_2 & \leftarrow & x_1 - 2,\;  x_2 + 5
\end{eqnarray*}
preserves \eneg\ correlation since
with $d_1 = 7$ and $d_2 = -2$ we have
$d_1 \cdot d_2 \leq 0$.
\end{example}
\fi
\begin{example}
\label{ex:add-or-sub-preserveEpos}
Recall that in Example~\ref{ex:add-or-sub}
we considered a probabilistic choice between
\begin{eqnarray*}
x_1,\;x_2 & \leftarrow & x_1+1,\;x_2+1 \\
x_1,\;x_2 & \leftarrow & x_1 - 1,\;x_2 - 1
\end{eqnarray*}
From Proposition~\ref{prop:binary-preserveE},
with $d_1 = d_2 = 2$ and thus $d_1 \cdot d_2 \geq 0$,
we see that this does indeed preserve
\epos\ correlation.
\end{example}
We conjecture that one can generalize Proposition~\ref{prop:binary-preserveE}
in various ways, but that will not be needed for
the purposes of this article, so we shall state only
a rather modest generalization:
\begin{restatable}{proposition}{propballsbinspreserveEneg}[Balls and Bins preserves \eneg\ correlation]\label{prop:balls-bins-preserve-Eneg}
A probabilistic choice between $C_1,\ldots,C_m$, where
for each $i \in \fromtoset{1}{m}$, command $C_i$ adds 1 to the 
non-negative program variable $x_i$
(leaving all other program variables unchanged)
will preserve \eneg\ correlation between $x_1 \ldots x_m$.
\end{restatable}
\begin{observe}
When $m = 2$, Proposition~\ref{prop:balls-bins-preserve-Eneg}
is a special case of 
Proposition~\ref{prop:binary-preserveE},
with $c_1 = 0$, $c_2 = 1$, $d_1 = 1$, and $d_2 = -1$
and thus $d_1 \cdot d_2 \leq 0$.
\end{observe}
\fi

\subsection{Conditions for Preserving \ucorr-correlation}
\label{subsec:preserveU}
We shall look at a general setting where each choice
increments or decrements one or more variables.
\ifextra
Let us first address preservation of negative correlation.
\fi

\begin{example}
Assume that $n = 2$, with the commands $C_1$ and $C_2$ given by
\ifextra
\begin{eqnarray*}
C_1: & \ldots ;\ x_3 \leftarrow x_3 + 7\ ;\ \ldots 
& ;\  x_5 \leftarrow x_5 - 3\ ; \ldots
  \\
C_2: & \ldots ;\ x_3 \leftarrow x_3 + 4\ ;\ \ldots
 & ;\ x_5 \leftarrow x_5 - 8\ ; \ldots
\end{eqnarray*}
\fi

Then we can {\bf not} expect the probabilistic choice to preserve
negative correlation between $x_3$ and $x_5$:
because $x_3$ is increased strictly more
in $C_1$ than in $C_2$ (as $7 > 4$) and also $x_5$ is increased strictly more
in $C_1$ than in $C_2$ (as $-3 > -8$),
a high final value of $x_3$ suggests that $C_1$ was chosen
which suggests that also the final value of $x_5$ will be 
(relatively) high.
\end{example}
On the other hand, we have 
\begin{proposition}[Preservation of \uneg\ correlation]
\label{prop:preserveUneg0}
Assume that there does {\bf not} exist $u,w \in \fromtoset{1}{n}$
and $i \neq j \in \fromtoset{1}{m}$ such that
\begin{itemize}
\item
$x_i$ is increased strictly more in $C_u$ than in $C_w$, and
\item
$x_j$ is increased strictly more in $C_u$ than in $C_w$.
\end{itemize}
Then a probabilistic choice between $C_1 \ldots C_n$
will preserve \uneg\ correlation between $x_1 \ldots x_m$.
\end{proposition}
\ifextra
We may phrase Proposition~\ref{prop:preserveUneg0} in an
equivalent way:

\noindent
{\bf Proposition~\ref{prop:preserveUneg0}}
Assume that for all $u,w \in \fromtoset{1}{n}$
and $i \neq j \in \fromtoset{1}{m}$,
\begin{itemize}
\item
if $x_i$ is increased strictly more in $C_u$ than in $C_w$
\item
then $x_j$ is {\bf not} increased strictly more in $C_u$ than in $C_w$.
\end{itemize}
Then a probabilistic choice between $C_1 \ldots C_n$
will preserve \uneg\ correlation between $x_1 \ldots x_m$.
\hfill $\qed$.
\fi
\ifextra
\begin{example}
Assume that the commands are 
\begin{eqnarray*}
C_1: & x_1 \leftarrow x_1 - 1 
\\[2mm]
C_2: & x_2 \leftarrow x_2 - 1 
\\[2mm]
C_3: & \mathbf{skip}
\end{eqnarray*}
Then Proposition~\ref{prop:preserveUneg0}
tells us that
a probabilistic choice between $C_1$, $C_2$ and 
$C_3$ will preserve \uneg\ correlation between $x_1$ and $x_2$.
To see this, observe that if $u,w \in \{1,2,3\}$ are such
that $x_1$ is increased strictly more in $C_u$ than in $C_w$,
then we have $w = 1$ (as $C_1$ is the only command that decrements $x_1$)
and thus $x_2$ is not increased strictly more in $C_u$ than in $C_w$.
\end{example}
\fi

\begin{example}[Balls and Bins preserves \uneg\ correlation]
\label{ex:balls-bins-preserve-Uneg}
Let us reconsider ``balls and bins'' from Example~\ref{ex:balls-bins-step},
and therefore assume that $n = m$, and that for each
$i \in \fromtoset{1}{n}$,
the command $C_i$ will add 1 to $x_i$ but leave
all other program variables unchanged.
Then Proposition~\ref{prop:preserveUneg0}
tells us that
a probabilistic choice between $C_1 \ldots C_n$
will preserve \uneg\ correlation between $x_1 \ldots x_n$.
To see this, observe that if $u,w,i \in \fromtoset{1}{n}$ are such
that $x_i$ is increased strictly more in $C_u$ than in $C_w$,
then we have $u = i$ and thus, when $j \neq i$,  
$x_j$ cannot be increased strictly more in $C_u$ than in $C_w$.
\end{example}
\ifextra
Let us next address preservation of positive correlation. 
\begin{example}
Assume that $n = 2$, with the commands $C_1$ and $C_2$ given by
\begin{eqnarray*}
C_1: & \ldots ;\ x_3 \leftarrow x_3 + 7\ ;\ \ldots 
& ;\  x_5 \leftarrow x_5 - 8\ ; \ldots
  \\
C_2: & \ldots ;\ x_3 \leftarrow x_3 + 4\ ;\ \ldots
 & ;\ x_5 \leftarrow x_5 - 3\ ; \ldots
\end{eqnarray*}
Then we can {\bf not} expect the probabilistic choice to preserve
positive correlation between $x_3$ and $x_5$:
a high final value of $x_3$ suggests that $C_1$ was chosen
which suggests that the final value of $x_5$ will be 
(relatively) low.
\end{example}
On the other hand, a probabilistic choice between $C_1 \ldots C_n$
will preserve \upos\ correlation between $x_1 \ldots x_m$,
provided that $u < w$ implies that
each $x_i$ is increased at least as much (from initial value to final value) 
in $C_u$ as in $C_w$.

More generally, not requiring $C_1 \ldots C_n$ to be listed
in a particular order, we have:
\begin{proposition}[Preservation of \upos\ correlation]
\label{prop:preserveUpos0}
Assume that there exists a linear order $\prec$ 
on $\fromtoset{1}{n}$ such that if $u \prec w$ then
for all $i \in \fromtoset{1}{m}$,
\begin{quote}
$x_i$ is increased at least as much in $C_u$ as in $C_w$.
\end{quote}
Then a probabilistic choice between $C_1 \ldots C_n$
will preserve \upos\ correlation between $x_1 \ldots x_m$.
\end{proposition}
\begin{example}
\label{ex:single-preserveU}
An (unconditional) assignment
$x_i \leftarrow x_i + c$, with $c$ a (positive or negative) constant,
will indeed (as expected in Example~\ref{ex:addc})
preserve both negative and positive \ucorr-correlation.

For when $n = 1$, the condition for
Proposition~\ref{prop:preserveUneg0} is fulfilled
as we  must have $u = w$ but then it is impossible
for a variable to be increased strictly more in $C_u$ than in $C_w$,
and the condition for 
Proposition~\ref{prop:preserveUpos0} is vacuously fulfilled
as $u \prec w$ is impossible.
\end{example}

\begin{example}
\label{ex:add-or-sub-preserveUpos}
Recall Example~\ref{ex:add-or-sub} where the commands are
\begin{eqnarray*}
C_1: & x_1 \leftarrow x_1 + 1 ; & x_2 \leftarrow x_2 + 1
\\[1mm]
C_2: & x_1 \leftarrow x_1 - 1 ; & x_2 \leftarrow x_2 - 1
\end{eqnarray*}
Then Proposition~\ref{prop:preserveUpos0} tells us that
a probabilistic choice between $C_1$ and $C_2$ will preserve 
\upos\ correlation.
To see this, define $\prec$ such that $1 \prec 2$;
then we must show that $x_1$ as well as $x_2$ is increased
at least as much in $C_1$ as in $C_2$, but that is the case
since $1 \geq -1$.
\end{example}

\begin{example}
Assume that the commands are 
\begin{eqnarray*}
C_1: & x_2 \leftarrow x_2 - 1 ; & x_3 \leftarrow x_3 - 2
\\[2mm]
C_2: & x_1 \leftarrow x_1 + 1 ; & x_3 \leftarrow x_3 - 1 
\\[2mm]
C_3: & x_1 \leftarrow x_1 + 2 ; & x_2 \leftarrow x_2 + 1
\end{eqnarray*}
We would expect a probabilistic choice between
$C_1, C_2, C_3$ to preserve a \upos\ correlation between $x_1$, $x_2$ and $x_3$, because
if some of these program variables are high, the probabilistic choice favored the last command(s)
and hence the rest of them are also likely to be high.
And Proposition~\ref{prop:preserveUpos0} tells us that this is the case:
with $3 \prec 2 \prec 1$ we do have that
when $u \prec w$ and $i \in \{1,2,3\}$ then
$x_i$ is increased as much (actually strictly more) in $C_u$ than in $C_w$,
as can be seen by a case analysis with one case being
that $x_2$ is increased strictly more in $C_3$ than in $C_2$.
\end{example}
\fi
\ifextra
We must
\fi
formalize ``increased strictly more than''\ifextra\ and
``increased at least as much as''\fi.
One situation where this is possible is when
for each state transformer $C_j$
there exists a function $f_j$ that expresses weakest 
preconditions
of upwards closed sets, in the following sense:
\begin{definition}
\label{def:rulef}
Given a state transformer $C$, we say that $f$
\emph{computes weakest upwards preconditions} (``wup'' for short) for $C$ iff
$f$ takes a ``post-value'' $a$
and a program variable $x_i$ ($i \in \fromtoset{1}{m}$)
and returns a ``pre-value''
$f(i,a)$ such that $x$ becomes at least $a$
after $C$ iff $x$ was at least $f(i,a)$ before $C$.
That is, if a command $C$ transforms the state $s$ into the state $s'$ then
\[
s'(x_i) \geq a \mbox{ iff } s(x_i) \geq f(i,a).
\]
\end{definition}
\ifextra
\begin{example}
Assume that $C_1$ adds the constant $c$ to $x_2$ but leaves
the other program variables unchanged. Then we can define $f_1$ as
\begin{eqnarray*}
f_1(2,a) & = & a - c \\
f_1(i,a) & = & a \mbox{ for } i \neq 2.
\end{eqnarray*}
which makes $f_1$ compute weakest upwards preconditions for $C_1$, because
\[
s'(x_2) \geq a \mbox{ iff } s(x_2) \geq a - c = f_1(2,a)
\]
and for $i \neq 2$ we have
\[
s'(x_i) \geq a \mbox{ iff } s(x_i) \geq a = f_1(i,a).
\]
\end{example}
\fi
\begin{example}
\label{ex:no-weakest}
Assume that $C_1$ is the assignment $x_1 \leftarrow x_1 \cdot x_1$.
Then \emph{no} function will compute weakest upwards preconditions
for $C_1$,
because say $s'(x_1) \geq 9$ iff $s(x_1) \geq 3$ \emph{or} $s(x_1) \leq -3$.
\end{example}
Example~\ref{ex:no-weakest} suggests that monotonicity is a key condition
for the existence of weakest upwards preconditions, as is indeed the case:
\begin{restatable}{lemma}{lemmonoweakest}
Assume that $C$ is a state transformer with the property that
for all $i \in \fromtoset{1}{m}$, there exists a function $g_i$ from values to values
such that 
\begin{itemize}
\item
for all states $s$, $C(s)(x_i) = g(s(x_i))$
\item
$g_i$ is non-decreasing (in that if $a \leq a'$ then $g_i(a) \leq g_i(a')$)
\item
$g_i$ is unbounded (in that for all values $a'$ there exists $a$ with $g_i(a) \geq a'$).
\end{itemize}
Then there exists a function $f$ that computes weakest upwards precondition for $C$,
given by
\[
f(i,a') = \mathsf{min}(\{a\ \mid\ g_i(a) \geq a'\}).
\]
\end{restatable}

\begin{definition}
Given state transformers $C_1 \ldots C_n$,
such that for all $j \in \fromtoset{1}{n}$,
$f_j$ computes weakest upwards preconditions for $C_j$.
Then for $i \in \fromtoset{1}{m}$, and $u,w \in \fromtoset{1}{n}$ 
we say that
\ifextra
\begin{itemize}
\item
\fi
$x_i$ is increased strictly more in $C_u$ than in $C_w$
if for all values $a$,
\[
f_u(i,a) < f_w(i,a)
\]
(as then $a - f_u(i,a) > a - f_w(i,a)$, meaning that the
increase from pre-value to post-value is larger
in $C_u$ than in $C_w$)
\ifextra
\item
$x_i$ is increased at least as much in $C_u$ as in $C_w$
if for all values $a$,
\[
f_u(i,a) \leq f_w(i,a).
\]
(as then $a - f_u(i,a) \geq a - f_w(i,a)$).
\end{itemize}
\fi
\end{definition}
\begin{example}
Assume that $C_1$ adds 7 to $x_5$ while $C_2$ adds 4 to $x_5$,
with $f_1$ and $f_2$ computing their weakest preconditions
(here $f_1(5,a) = a - 7$, etc).
Then $x_5$ is increased strictly more in $C_1$ than in $C_2$ because
for all $a$ we have 
\[
f_1(5,a) = a - 7\; \mathbf{<}\; a - 4 = f_2(5,a)
\]
\end{example}
\ifextra
We can now combine Propositions~\ref{prop:preserveUneg0}
and \ref{prop:preserveUpos0} into a general formal proposition:

\begin{restatable}{proposition}{propgencorrxyz}\label{prop:gen-corr_xyz}
\mbox{ }

Given state transformers $C_1 \ldots C_n$,
where for each $j \in \fromtoset{1}{n}$
there exists a function $f_j$ that computes weakest upwards preconditions 
for $C_j$.
\begin{enumerate}
\item
\label{gen-negcorr}
Assume that
for all $u \neq w \in \fromtoset{1}{n}$,
and all $i \neq j \in \fromtoset{1}{m}$
and all values $a$ and $b$, 
\[
\mbox{if } f_u(i,a) <  f_w(i,a) 
\mbox{ then } f_u(j,b)  \geq  f_w(j,b).
\]
Then, with $\mu' = \semb{\choiceC{j}{\fromtoset{1}{n}}{p_j}{C_j}}\, \mu$,
if $\mu$ has \uneg\ correlation between $x_1 \ldots x_m$
then also $\mu'$ has \uneg\ correlation between $x_1 \ldots x_m$.
\item
\label{gen-poscorr}
Assume that
there exists a linear order $\prec$
on $\fromtoset{1}{n}$ such that whenever $u \prec w$
then for all $i \in \fromtoset{1}{m}$
and all values $a$,
\[
f_u(i,a)  \leq  f_w(i,a).
\]
Then, with $\mu' = \semb{\choiceC{j}{\fromtoset{1}{n}}{p_j}{C_j}}\, \mu$,
if $\mu$ has \upos\ correlation between $x_1 \ldots x_m$
then also $\mu'$ has \upos\ correlation between $x_1 \ldots x_m$.
\end{enumerate}

\end{restatable}
\fi
\ifextra
When there are only two variables we
can specialize Proposition~\ref{prop:gen-corr_xyz} into: 

\begin{restatable}{proposition}{propgencorrxy}\label{prop:gen-corr_xy}
\mbox{ }

Given state transformers $C_1 \ldots C_n$,
where for each $j \in \fromtoset{1}{n}$
there exists a function $f_j$ that computes weakest upwards preconditions 
for $C_j$.
\begin{enumerate}
\item
\label{gen-negcorr2}
Assume that for all $u \neq w \in \fromtoset{1}{n}$,
and all values $a$ and $b$,
\[
\mbox{if } f_u(1,a) < f_w(1,a)
\mbox{ then } f_u(2,b) \geq f_w(2,b).
\]
Then, with $\mu' = \semb{\choiceC{j}{\fromtoset{1}{n}}{p_j}{C_j}}\, \mu$,
if $\mu$ has \uneg\ correlation between $x_1,x_2$
then also $\mu'$ has \uneg\ correlation between $x_1,x_2$.
\item
\label{gen-poscorr2}
Assume that 
for all $u \neq w \in \fromtoset{1}{n}$,
and all values $a$ and $b$,
\[
\mbox{if } f_u(1,a) < f_w(1,a)
\mbox{ then } f_u(2,b) \leq f_w(2,b).
\]
Then, with $\mu' = \semb{\choiceC{j}{\fromtoset{1}{n}}{p_j}{C_j}}\, \mu$,
if $\mu$ has \upos\ correlation between $x_1,x_2$
then also $\mu'$ has \upos\ correlation between $x_1,x_2$.
\end{enumerate}

\end{restatable}
In Appendix~\ref{app:proofs}, we shall prove 
Proposition~\ref{prop:gen-corr_xyz}
but before that we shall prove
Proposition~\ref{prop:gen-corr_xy}
as this involves much less heavy machinery.
For those proofs, 
we observe that if each command $C_j$ 
is executed with probability $p_j$
where each $p_j$ belongs to $(0,1)$ with $p_1 + \ldots + p_n = 1$,
then with 
$\mu' = \semb{\choiceC{j}{\fromtoset{1}{n}}{p_j}{C_j}}\, \mu$
it for all values $a_1 \ldots a_m$ holds that
\begin{eqnarray*}
& & \mu'(x_1 \geq a_1, \ldots, x_m \geq a_m) \\
& = & \sum_{a'_1,\ldots,a'_m\ \mid\ a'_1 \geq a_1,\ldots,a'_m \geq a_m}
 \mu'(x_1 = a'_1,\ldots, x_m = a'_m)
\\
\mbox{Lemma } \ref{lem:mu-choice}
& = &
\sum_{a'_1,\ldots,a'_m\ \mid\ a'_1 \geq a_1,\ldots,a'_m \geq a_m}\;
\sum_{j \in \fromtoset{1}{n}} \left( p_j \cdot
\sum_{s\ \mid\  \forall i \in \fromtoset{1}{m}: C_j(s)(i) = a'_i} \mu(s) \right) 
\\
& = &
\sum_{j \in \fromtoset{1}{n}} \left( p_j \cdot
\sum_{s\ \mid\  \forall i \in \fromtoset{1}{m}: C_j(s)(i) \geq a_i} \mu(s) \right) 
\\
f_j \mbox{ wup of } C_j
& = &
\sum_{j \in \fromtoset{1}{n}} \left( p_j \cdot
\sum_{s\ \mid\  \forall i \in \fromtoset{1}{m}: s(i) \geq f_j(i,a_i)} \mu(s) \right) 
\\[2mm]
& = &
\sum_{j \in \fromtoset{1}{n}} \left( p_j \cdot 
\mu(x_1 \geq f_j(1,a_1), \ldots, x_m \geq f_j(m,a_m) \right).
\end{eqnarray*}
\fi

\ifextra
We can use
Proposition~\ref{prop:gen-corr_xy}
to prove a counterpart to Proposition~\ref{prop:binary-preserveE}:
\begin{proposition}
\label{prop:binary-preserveU}
Assume that $C_1$ and $C_2$ each adds a constant to each of the program
variables $x_1$, $x_2$; thus there exists $c_1, c_2, d_1, d_2$ such 
that we can write 
\[
\begin{array}{clll}
C_1: & x_1,\;x_2 & \leftarrow & x_1 + c_1 + d_1,\; x_2 + c_2 + d_2
\\[2mm]
C_2: & x_1,\;x_2 & \leftarrow & x_1 + c_1, \; x_2 + c_2
\end{array}
\]
Then, with $\mu' = \semb{\choiceCt{C_1}{p}{C_2}}\, \mu$,
\begin{itemize}
\item
if $d_1 \cdot d_2 \leq 0$ then:
if $\mu$ has \uneg\ correlation between $x_1,x_2$
then so has $\mu'$
\item
if $d_1 \cdot d_2 \geq 0$ then:
if $\mu$ has \upos\ correlation between $x_1,x_2$
then so has $\mu'$.
\end{itemize}
\end{proposition}
\begin{proof}
The weakest upwards preconditions for $C_1,C_2$ are $f_1,f_2$ given by
\begin{eqnarray*}
f_1(1,a) & = & a - c_1 - d_1
\\[1mm]
f_1(2,b) & = & b - c_2 - d_2
\\[1mm]
f_2(1,a) & = & a - c_1
\\[1mm]
f_2(2,b) & = & b - c_2
\end{eqnarray*}
First consider the case where $d_1 \cdot d_2 \leq 0$.
To show that 
if $\mu$ has \uneg\ correlation between $x_1,x_2$
then so has $\mu'$,
assume for $u \neq w \in \{1,2\}$ 
that $f_u(1,a) < f_w(1,a)$, so as to
show $f_u(2,b) \geq f_w(2,b)$. 
If $u = 1$ and $w = 2$
our assumption implies $d_1 > 0$ and thus $d_2 \leq 0$
which implies the desired $f_1(2,b) \geq f_2(2,b)$.
If $u = 2$ and $w = 1$ our assumption implies
$d_1 < 0$ and thus $d_2 \geq 0$ which
implies the desired $f_2(2,b) \geq f_1(2,b)$.

Next consider the case where $d_1 \cdot d_2 \geq 0$.
To show that if $\mu$ has \upos\ correlation between $x_1,x_2$
then so has $\mu'$,
assume for $u \neq w \in \{1,2\}$ 
that $f_u(1,a) < f_w(1,a)$, so as to
show $f_u(2,b) \leq f_w(2,b)$. 
If $u = 1$ and $w = 2$
our assumption implies $d_1 > 0$ and thus $d_2 \geq 0$
which implies the desired $f_1(2,b) \leq f_2(2,b)$.
If $u = 2$ and $w = 1$ our assumption implies
$d_1 < 0$ and thus $d_2 \leq 0$ which
implies the desired $f_2(2,b) \leq f_1(2,b)$.
\end{proof}
\fi

\subsection{Frame Property}
\label{subsec:frame}

We might expect a ``frame property'' that roughly states
(cf.~the ``NA frame rule'' in \cite{BaoGHT22}[p.17])
\begin{quote}
if $C$ preserves negative (positive) correlation between the variables in $V$ \\
and does not affect the variables in $V_0$ (disjoint from $V$) \\
then $C$ preserves negative (positive) correlation between the variables in $V \cup V_0$.
\end{quote}
But such a result will not hold unless we put restrictions on $C$,
as illustrated by:
\begin{example}
Assume that $C$ is a state transformer that implements
the assignment $x_1 \leftarrow 3 - x_1$ (that is: $C(s)(x_1) = 3 - s(x_1)$
but $C(s)(x_2) = s(x_2)$ when $x_1 \neq x_2$.)
Then we observe that
\begin{itemize}
\item
$C$ preserves negative correlation between the variables in $\{x_1\}$
(as all probability distributions trivially have negative correlation between
the variables in a singleton set)
\item
$C$ does not preserve negative correlation between the variables
in $\{x_1,x_2\}$, as it 
transforms the probability distribution $\mu_N$ from Example~\ref{ex:simple-neg}
into the probability distribution $\mu_P$ from Example~\ref{ex:simple-pos}.
\end{itemize}
\end{example}
We infer that for the frame property to hold,
$C$ must satisfy some kind of monotonicity property
(also required by the NA frame rule in \cite{BaoGHT22}[p.17]), 
as will for example be the case if 
$C$ is a probabilistic choice between state transformers
that each has a weakest upwards precondition (cf.~Definition~\ref{def:rulef}).
Then it is indeed the case that
\ifextra
\begin{enumerate}
\item
if
Proposition~\ref{prop:gen-corr_xyz}
can be applied to show
that $C$ preserves negative (positive) \ucorr-correlation between the variables in $V$, and
\item $C$ does not modify the variables in $V_0$ 
\end{enumerate}
then $C$ also preserves negative (positive) \ucorr-correlation between the variables in 
$V \cup V_0$.
\fi
\ifextra
This is expressed 
in Proposition~\ref{prop:framingU} below; 
before that a few remarks:
\begin{itemize}
\item
Our results on preservation of \ecorr-correlation are not as general
as Proposition~\ref{prop:gen-corr_xyz}
(on preservation of \ucorr-correlation);
therefore a frame property for \ecorr-correlation would be less interesting
and for now we shall refrain from phrasing it.
\item
Observe that we do \emph{not} claim that if a probability distribution
$\mu$ has a correlation between the variables in $V$
then $\mu$ has the correlation also between the variables in $V \cup V_0$,
as this will hold only in special cases; rather if $C$ \emph{preserves} a
correlation between $V$ then it also preserves a correlation between $V \cup V_0$.
\end{itemize}
\begin{proposition}[Frame Property]
\label{prop:framingU}
Assume that $C_1\ldots C_n$ are such that for each $j \in \fromtoset{1}{n}$:
\begin{itemize}
\item
$C_j$ does not modify $x_{m+1} \ldots x_r$,
that is $C_j(s)(x_i) = s(x_i)$ when $i \in \fromtoset{m+1}{r}$
\item
there exists $f_j$ that computes weakest upwards preconditions for $C_J$.
\end{itemize}
Then, referring to
Proposition~\ref{prop:gen-corr_xyz}:
\begin{enumerate}
\item
Assume that 
\[
\presUneg{\choiceC{j}{\fromtoset{1}{n}}{p_j}{C_j}}{x_1 \ldots x_m}
\]
because $f_1 \ldots f_n$ satisfies
condition~\ref{gen-negcorr}
with respect to $x_1 \ldots x_m$.

Then $f_1 \ldots f_n$ satisfies
condition~\ref{gen-negcorr}
also with respect to $x_1 \ldots x_r$,
and thus 
\[
\presUneg{\choiceC{j}{\fromtoset{1}{n}}{p_j}{C_j}}{x_1 \ldots x_r}.
\]
\item
Assume that
\[
\presUpos{\choiceC{j}{\fromtoset{1}{n}}{p_j}{C_j}}{x_1 \ldots x_m}
\]
because $f_1 \ldots f_n$ satisfies condition~\ref{gen-poscorr},
with respect to $x_1 \ldots x_m$. 

Then $f_1 \ldots f_n$ satisfies condition~\ref{gen-poscorr}
also with respect to $x_1 \ldots x_r$,
and thus 
\[
\presUpos{\choiceC{j}{\fromtoset{1}{n}}{p_j}{C_j}}{x_1 \ldots x_r}.
\]
\end{enumerate}
\end{proposition}
\fi
\ifextra
\begin{proof}
For all $u \in \fromtoset{1}{n}$ and all $i \in \fromtoset{m+1}{r}$,
if $C_u(s) = s'$ then for all $a$ we have
$s'(x_i) \geq a$ iff $s(x_i) \geq f_u(i,a)$,
and since $s'(x_i) = s(x_i)$ thus $f_u(i,a) = a$.

Hence for all $u,w \in \fromtoset{1}{n}$,
and all $i \in \fromtoset{m+1}{r}$,
for all $a$ we have $f_u(i,a) = f_w(i,a)$.

Accordingly, 
if condition~\ref{gen-negcorr}
is satisfied for $x_1 \ldots x_m$ then
it is also satisfied for $x_1 \ldots x_r$,
and if condition~\ref{gen-poscorr}
is satisfied for $x_1 \ldots x_m$ then
it is also satisfied for $x_1 \ldots x_r$.
\end{proof}
\fi

\subsection{Loops with Random Guards}
\label{subsec:random-guard}
Earlier in this section, we have developed results for when a loop iteration preserves a given correlation, in the context of loops that potentially go on forever (though they may eventually ``stabilize'', as does SSP).
  
On the other hand, if we allow loops to exit randomly then in general those results do \emph{not} carry over, as we shall now illustrate by an example: a version of {\em Balls and Bins} where before each throw, the throwing stops with probability $\frac{1}{2}$,
as expressed by the pseudocode

\begin{algorithmic}
\label{alg:balls-bins-random}
\State $x_1 \ldots x_m \leftarrow 0$ 
\While{fair coin toss yields ``head''} 
\State $i \leftarrow$ 
random element in $\fromtoset{1}{m}$ where $i$ is chosen with probability
$\frac{1}{m}$ 
\State $x_i \leftarrow x_i + 1$
\EndWhile
\end{algorithmic}
This can be modeled by a transition system
with two control points, the initial $q$ and the final $f$,
and for the case when there are only two bins, $x_1$ and $x_2$, 
determined by the equations (with $P$ being 0 otherwise)
\begin{equation}
\label{eq:bb-exit}
P((q,s),(f,s)) = \frac{1}{2} \mbox{ for all states $s$ }
\end{equation}
\begin{equation}
\label{eq:bb-add1}
P((q,s),(f,s')) = \frac{1}{4} \mbox{ when } 
s'(x_1) = s(x_1) + 1 \mbox{ and } s'(x_2) = s(x_2)
\end{equation}
\begin{equation}
\label{eq:bb-add2}
P((q,s),(f,s')) = \frac{1}{4} \mbox{ when } 
s'(x_1) = s(x_1) \mbox{ and } s'(x_2) = s(x_2) + 1
\end{equation}
where (\ref{eq:bb-exit}) allows the loop to exit,
whereas each of (\ref{eq:bb-add1}) and (\ref{eq:bb-add2}) 
adds a ball to a bin.
\begin{example}
The trace $tr = (q,(0,0)) \trconc (q,(0,1)) \trconc (q,(1,1)) \trconc (q,(2,1)) \trconc(f, (2,1))$
is feasible, with $P(tr) = \frac{1}{4} \cdot \frac{1}{4} \cdot \frac{1}{4} \cdot \frac{1}{2} = \frac{1}{128}$.
\end{example}
Let us now investigate the final probability distribution,
the one at the first (and only) occurrence of $f$, that is
that is $\muqk{f}{1}$.
Since there are two traces ending in $(f,(1,1))$:
\begin{eqnarray*}
tr_1 & = & (q,(0,0)) \trconc (q,(1,0)) \trconc (q,(1,1)) \trconc (f,(1,1))
\\[1mm]
tr_2 & = & (q,(0,0)) \trconc (q,(0,1)) \trconc (q,(1,1)) \trconc (f,(1,1)) 
\end{eqnarray*}
where $P(tr_1) = P(tr_2) = \frac{1}{4} \cdot \frac{1}{4} \cdot \frac{1}{2} = \frac{1}{32}$,
we infer that
\[
\muqk{f}{1}(1,1) = P(tr_1) + P(tr_2) = \frac{1}{32} + \frac{1}{32} = \frac{1}{16}.
\] 
Recall (cf.~Example~\ref{ex:balls-bins-preserve-Uneg} and
Proposition~\ref{prop:balls-bins-preserve-Eneg})
that for the original {\em Balls and Bins} setting, 
at any point there will be negative correlation between $x_1$ and $x_2$.
But this is \emph{not} the case here,
intuitively because if $x_1$ is high then the loop iterated
many times before loop exit, making it likely that also $x_2$ is high.
In particular, 
there is \emph{not} \uneg\ correlation between $x_1$ and $x_2$ since
\[
\muqk{f}{1}(x_1 \geq 1, x_2 \geq 1) >
\muqk{f}{1}(x_1 \geq 1) \cdot
\muqk{f}{1}(x_2 \geq 1)
\]
as we shall now show that 
\ifextra
\begin{eqnarray*}
\muqk{f}{1}(x_1 \geq 1) =
\muqk{f}{1}(x_2 \geq 1) & = &  \frac{1}{3} 
\\[2mm]
\muqk{f}{1}(x_1 \geq 1, x_2 \geq 1) & = & \frac{1}{6}
\end{eqnarray*}
\fi

To argue for 
$\muqk{f}{1}(x_1 \geq 1) =  \frac{1}{3}$
(the case for $\muqk{f}{1}(x_2 \geq 1) =  \frac{1}{3}$ is symmetric),
observe that 
$x_1$ will end up with a value $\geq 1$ iff
rule~(\ref{eq:bb-add1}) is applied before
rule~(\ref{eq:bb-exit}) which will happen with probability
\ifextra
\[
\frac{\frac{1}{4}}{\frac{1}{4} + \frac{1}{2}} = \frac{1}{3}.
\]
\fi
 To argue for
$\muqk{f}{1}(x_1 \geq 1, x_2 \geq 1) = \frac{1}{6}$,
observe that
$x_1,x_2$ will both end up with a value $\geq 1$ iff
either
\begin{itemize}
\item
first rule~(\ref{eq:bb-add1}) is applied, and after that
rule~(\ref{eq:bb-add2}) is applied before
rule~(\ref{eq:bb-exit}), or
\item
first rule~(\ref{eq:bb-add2}) is applied, and after that
rule~(\ref{eq:bb-add1}) is applied before
rule~(\ref{eq:bb-exit})
\end{itemize}
each of which will happen with probability
\ifextra
\[
\frac{1}{4} \cdot \frac{\frac{1}{4}}{\frac{1}{4} + \frac{1}{2}} = \frac{1}{12}
\]
\fi
Finding conditions that ensure that negative correlation is preserved
in the presence of random loop guards is left for future work.

\section{Related Work}\label{sec:relw}
This article is primarily influenced by the works of Bao et al.~\cite{BaoGHT22} and Dubhashi et al.~\cite{DubhashiJR07}, both of which consider the property of negative dependence.

Bao et al. develop LINA, a sound and complete program logic for establishing negative dependence in probabilistic programs that manipulate hash-based data structures (such as Bloom filters) and that model balls and bins processes. Their definition of negative dependence is based on (and extends) the notion of negative association~\cite{JoagdevP83} which enjoys pleasant mathematical properties, including closure under composition. 
LINA's assertion language, M-BI, extends BI, the logic of bunched implications~\cite{Pym02} with two separating conjunctions: one is used to reason about independence and the other to reason about negative dependence. The two properties, independence and negative dependence, are also captured in M-BI's probabilistic model. Apart from the frame rule of probabilistic separation logic (PSL)~\cite{BartheHL20} which is used to reason about independence, LINA has a novel frame rule to reason about negative association as well as preservation of monotone operations. The program logic is used to establish e.g., bounds of the false positive rate of Bloom filters. 
The authors mention SSP as an example of negative dependence but do not provide a proof that SSP satisfies the property. Their program logic largely considers non-randomized loop guards. Their example of repeated balls and bins uses a randomized loop guard (cf.~Section~\ref{subsec:random-guard}) but as their loop invariant employs conditioning they may treat the guard as deterministic~\cite{BaoGHT22}[Appendix F.4]. 

Dubhashi et al.\cite{DubhashiJR07} use the same definition of negative association as do Bao et al.\cite{BaoGHT22} and aim to prove that the distribution produced by a SSP satisfies this property. They view SSP as ``carrying out a series of matches betweeen a pair of individual unfixed variables $X_i$ and $X_j$. Each such match $m$ has a winner and a loser \dots Each such match results in a transfer of probability mass from the loser to the winner. The amount transferred depends on whether $p_i+p_j$ exceeds 1 \dots'' (cf.~our Definition~\ref{def:ptt'} which depends on whether $t(i) + t(j) \leq 1$ or not). Their proof makes use of the conditional covariance formula, whereas our proof does not but has a more explicit and ``language-based'' structure: for example, Lemma~\ref{lem:req2c} establishes as \emph{invariant} of the SSP pseudocode that the expected value of a variable is its initial probability. Dubhashi et al. assume that the ``match schedule'' is predetermined (whereas we handle a random schedule because the $\alpha$ function needn't return either 1 or 0), but they prove the stronger property of \emph{conditional} negative association.

This article defines \eneg\ correlation as a special case of negative covariance 
and explores the consequences of this choice. While weaker than the negative dependence definition used by both Bao et al.\ and Dubhashi et al., our definition suffices to establish the requirements of SSP as outlined in Srinivasan's original paper~\cite{Srinivasan01}. We model a probabilistic program as a transition system with a trace semantics. We provide a probabilistic program for SSP in pseudocode, and establish \eneg\ correlation as a loop invariant of the probabilistic program.  Our notion of \uneg\ correlation does not have an analogue in either of the papers, and we found (Example~\ref{ex:Srinivasan-not-preserveU}) that a step of SSP may not preserve it; yet SSP eventually establishes \uneg\ correlation as at the end it coincides with \eneg\ correlation. In contrast to Bao et al., we have not developed a program logic for reasoning about negative correlation. Nor have we worked out their Bloom filter and repeated balls and bins examples; this is left to future work.

Negative correlation itself has been described in Pemantle's lecture notes~\cite{Pemantle94}, a model of clear exposition. Section 1.2 of the notes mentions uniform random spanning trees as one example of structures satisfying negative correlation, but to prove that this is indeed the case is non-obvious and apparently must involve (as later observed in \cite{DubhashiJR07}[Section 4.3]) ``elaborate connections between spanning trees, random walks and electrical networks''. 
 To our knowledge, Dubhashi and Ranjan~\cite{DubhashiR98} are the first to systematically investigate balls and bins processes and how they satisfy negative dependence. That paper also demonstrates the use of negative dependence in probability theory, to establish Chernoff bounds and other martingale inequalities.

\section{Conclusion}
This article investigates correlations among variables in probabilistic programs. 
We focus on negative correlation and have advanced two notions: \uneg\ correlation and \eneg\ correlation, while also giving dual definitions of \upos\ correlation and \epos\ correlation.
We prove correctness of SSP, our main example, by establishing \eneg\ correlation as a loop invariant; this alternative proof complements extant mathematical proofs in the literature. 
We explore the relationship between \uneg\ and \eneg\ correlations, stating properties that hold \emph{mutatis mutandis} for positive correlation and independence.
We provide conditions under which negative (or positive) correlation are preserved under loop iterations, and demonstrate the preservation of negative correlations for the Balls and Bins example; the conditions for preservation of \ucorr-correlations are phrased using ``weakest upwards preconditions'' which essentially are order-preserving weakest preconditions and which will exist under certain monotonicity conditions.

Beyond the reported progress, much work remains: 
(a) Explore \emph{conditional} negative correlation (akin to Dubhashi et al.'s conditional negative association). 
(b) Develop a program logic for reasoning about probabilistic correlations, and apply the logic to verify a variety of probabilistic programs; a key consideration will be the choice of an appropriate assertion language. 
(c) Develop Frame Rules~\cite{YangO02,CalcagnoOY07,JerebS25} for the program logic,
and apply them in the verification of randomized data structures;
this will involve extending the current frame property (Proposition~\ref{prop:framingU}) for preservation of \uneg\ correlation, 
and/or developing a version for preservation of \eneg\ correlation.

\bibliographystyle{ACM-Reference-Format}

\bibliography{biblio}

\appendix

\section{Example of SSP Preserving \eneg\ Correlation}
\label{subsec:exEneg}

\begin{table}[htbp]
\centering
\[
\begin{array}{rrrr|r}
\toprule
x_1 & x_2 & x_3 & x_4 & \mu'(\{(x_1, x_2, x_3, x_4)\}) \\
\midrule
 0  & 0.6 & 0.6 & 0.8 & \frac{1}{9}
\\[1mm]
 0.6 & 0  & 0.6 & 0.8 & \frac{1}{18}
\\[1mm]
 0  & 0.4 & 0.8 & 0.8 & \frac{1}{8}
\\[1mm]
 0.8 & 0.4 & 0 & 0.8 & \frac{1}{24}
\\[1mm]
 0  & 0.4 & 0.6 & 1 & \frac{2}{15}
\\[1mm]
 1 & 0.4 & 0.6 & 0 & \frac{1}{30}
\\[1mm]
 0.2 & 0 & 1 & 0.8 & \frac{1}{10}
\\[1mm]
 0.2 & 1 & 0 & 0.8 & \frac{1}{15}
\\[1mm]
 0.2 & 0.2 & 0.6 & 1 & \frac{1}{8}
\\[1mm]
 0.2 & 1 & 0.6 & 0.2 & \frac{1}{24}
\\[1mm]
 0.2 & 0.4 & 0.4 & 1 & \frac{1}{9}
\\[1mm]
 0.2 & 0.4 & 1 & 0.4 & \frac{1}{18}
\\
\bottomrule
\end{array}
\]

\caption{Probability distribution after one step of (random pair) SSP
with initial state 
$(0.2, 0.4, 0.6, 0.8)$.}
\label{tab:sriniv1}
\end{table}

Table~\ref{tab:sriniv1} shows the probability
distribution resulting from one step of SSP,
as described in Section~\ref{subsec:srinivasan-impl}
(with $\alpha$ choosing randomly),
on the initial state
$t = (0.2, 0.4, 0.6, 0.8)$
(cf.~Example~\ref{ex:sriniv-intro2}).

The calculations in Table~\ref{tab:sriniv1Eneg}
(generated by our OCaml tool for simulating SSP)
show that the distribution from Table~\ref{tab:sriniv1}
does indeed have \eneg\ correlation (as predicted by
Proposition~\ref{prop:Srinivisan-preservesE}).

\begin{table}[htbp]
\centering
\[
\begin{array}{l|lcl}
\toprule
I & \expec{\mu}{\prod_{i \in I} x_i} &  & \prod_{i \in I} \expec{\mu}{x_i} \\
\midrule
\{1 , 2 , 3 , 4\}  & 0.00933 & \leq &   0.0384
\\[1mm]
\{1 , 2 , 3\}  & 0.024 & \leq &  0.048
\\[1mm]
\{1 , 2 , 4\}  & 0.03867 & \leq &  0.064
\\[1mm]
\{1 , 2\}  & 0.06667 & \leq &   0.08
\\[1mm]
\{1 , 3 , 4\}  & 0.06133 & \leq & 0.096
\\[1mm]
\{1 , 3\}  &  0.1 & \leq &   0.12
\\[1mm]
\{1 , 4\}  & 0.13333 & \leq &   0.16
\\[1mm]
\{2 , 3 , 4\}  & 0.14267 & \leq &  0.192
\\[1mm]
\{2 , 3\}  & 0.2 & \leq &   0.24
\\[1mm] 
\{2 , 4\}  & 0.3 & \leq &   0.32
\\[1mm]
\{3 , 4\}  & 0.46667 & \leq &   0.48
\\
\bottomrule
\end{array}
\]

\caption{Verifying that the probability distribution 
from Table~\ref{tab:sriniv1} has \eneg\ correlation.}
\label{tab:sriniv1Eneg}
\end{table}

\section{Proofs}
\label{app:proofs}

\ifextra
\lemmustillk*
\begin{proof}
We do induction in $j$.
\begin{description}
\item[base case]
By the definition of $\mu^1$ we have $S_q(\mu^1)$.
\item[inductive step]
For $j \geq 1$, assume that  $S_q(\mu^j)$.
To show that $S_q(\mu^{j+1})$,
assume that $t'$ is such that $\mu^{j+1}(t') > 0$, so as to show $S_q(t')$.
Because $\mu^{j+1} = F(\mu^j)$, there exists $t$ with 
$p(t,t') > 0$ such that $\mu^j(t) > 0$
which because $S_q(\mu^j)$ shows $S_q(t)$ and 
by Lemma~\ref{lem:still-k} thus the desired $S_q(t')$.
\end{description}
\end{proof}

\noindent
\lemAmuless*
\begin{proof}
We do induction in $j$.
\begin{description}
\item[base case]
the claim is that $A(\mu^1) \leq m$ which is trivial.
\item[inductive step]
For $j$ with $1 \leq j < m$, assume that  $A(\mu^j) \leq m - (j - 1)$
to show that $A(\mu^{j+1}) \leq m - j$.
For that purpose, 
assume that $t'$ is such that $\mu^{j+1}(t') > 0$, so as to show $|A(t')| \leq m - j$.
Because $\mu^{j+1} = F(\mu^j)$, there exists $t$ with 
$p(t,t') > 0$ such that $\mu^j(t) > 0$
which because $A(\mu^j) \leq m - (j-1)$ shows $|A(t)| \leq m - (j-1)$. We now 
split into two cases:
\begin{itemize}
\item
if $|A(t)| \geq 2$ it is easy to see that because $p(t,t') > 0$
we have $|A(t')| < |A(t)|$ and thus $|A(t')| \leq m - j$, as desired.
\item
if $|A(t)| \leq 1$ and thus $AP(t) = \emptyset$ we from $p(t,t') > 0$
get $t' = t$ and thus $|A(t')| \leq 1 \leq m - j$, as desired.
\end{itemize}
\end{description}
\end{proof}

\noindent
\propbinaryUEcoincide*
\begin{proof}
We shall only prove the claim about negative correlations;
the other two claims will follow by replacing ``$\leq$'' with
``$\geq$'' (for positive correlation) or ``$=$'' (for independence).

We shall first do ``only if''. So assume that $\mu$ has \eneg\
correlation between $x_1\ldots x_m$, 
and let $a_1 \ldots a_m \in \{0,1\}$ be given,
so as to prove 
\[
\mu(x_1 \geq a_1,\ldots,x_m \geq a_m) \leq\ 
\prod_{i \in \fromtoset{1}{m}} \mu(x_i).
\]
Let $I = \{i\ \mid\ a_i = 1\}$; 
the claim then follows from the below calculation
where the ``$\leq$'' is due to $\mu$ having \eneg\ correlation.
\begin{eqnarray*}
\mu(x_1 \geq a_1, \ldots, x_m \geq a_m)
& = &
\mu(\{x_i = 1\ \mid\ i \in I\})
=
\expec{\mu}{\prod_{i \in I} x_i}
\\ 
& \leq &
\prod_{i \in I} \expec{\mu}{x_i}
=
\prod_{i \in I} \mu(x_i = 1)
=
\prod_{i \in \fromtoset{1}{m}} \mu(x_i \geq a_i).
\end{eqnarray*}
We shall next do ``if''. So assume that $\mu$ has \uneg\
correlation between $x_1 \ldots x_m$, and let $I$ be given, 
so as to prove
\[
\expec{\mu}{\prod_{i \in I}x_i} 
\leq \prod_{i \in I} \expec{\mu}{x_i}.
\]
Define $a_1 \ldots a_m$ by letting
$a_i = 1$ if $i \in I$, but $a_i = 0$ otherwise.
The claim then follows from the below calculation
where the ``$\leq$'' is due to $\mu$ having \uneg\ correlation
between $x_1 \ldots x_m$:
\begin{eqnarray*}
\expec{\mu}{\prod_{i \in I}x_i}
& = &
\mu(\{x_i = 1\ \mid\ i \in I\})
 =
\mu(x_1 \geq a_1,\ldots,x_m \geq a_m)
\\ & \leq\ &
\prod_{i \in \fromtoset{1}{m}} \mu(x_i \geq a_i)
=
\prod_{i \in I} \mu(x_i = 1)
=
\prod_{i \in I} \expec{\mu}{x_i}.
\end{eqnarray*}
\end{proof}

\noindent
\propnegcorrtwotwocoincide*
\begin{proof}
We shall only prove the claim about negative correlations;
the other two claims will follow by replacing ``$\leq$'' with
``$\geq$'' (for positive correlation) or ``$=$'' (for independence).

By assumption, there exists $d_1,d_2 > 0$ and $a_1,a_2$ 
such that $x_1$ is either $a_1$ or $a_1 + d_1$,
and such that $x_2$ is either $a_2$ or $a_2 + d_2$.
Let $\mu$ be given by the table
\[
\begin{array}{l|l||r}
x_1 & x_2 & \mu(x_1, x_2) \\ \hline
 a_1 &  a_2  &   m \\[1mm]
 a_1 &  a_2 + d_2  &  m' \\[1mm]
 a_1 + d_1 &  a_2  &  m'' \\[1mm]
 a_1 + d_1 &  a_2 + d_2  &  m'''
\end{array}
\]
where $m + m' + m'' + m''' = 1$.
We can now calculate
\begin{eqnarray*}
\expec{\mu}{x_1} & = & 
a_1 \cdot (m + m') + (a_1 + d_1) \cdot (m'' + m''')
= a_1 + d_1 \cdot (m'' + m''')
\\[2mm]
\expec{\mu}{x_2} & = & 
a_2 \cdot (m + m'') + (a_2 + d_2) \cdot (m' + m''')
= a_2 + d_2 \cdot (m' + m''')
\\[2mm]
\expec{\mu}{x_1 \cdot x_2} & = &
a_1 a_2 m + a_1(a_2+d_2)m' + (a_1+d_1)a_2 m'' + (a_1+d_1)(a_2 + d_2) m'''
\\ & = &
a_1 a_2  + a_1 d_2 (m' + m''') + d_1 a_2 d(m'' + m''')
+ d_1 d_2 m'''
\end{eqnarray*}
and because
\[
\expec{\mu}{x_1} \cdot \expec{\mu}{x_2} =
a_1 a_2 + a_1 d_2 (m' + m''')  + d_1 a_2 (m'' + m''')
+ d_1 d_2 (m'' + m''') (m' + m''')
\]
we see that $\mu$ has \eneg\ correlation between $x_1,x_2$ iff
$d_1 d_2 m''' \leq d_1 d_2 \cdot (m'' + m''')(m' + m''')$, which
because $d_1, d_2 > 0$ is equivalent to
$m''' \leq (m'' + m''')(m' + m''')$
which amounts to
\[
\mu(x_1 \geq a_1 + d_1, x_2 \geq a_2 + d_2)
\leq
\mu(x_1 \geq a_1 + d_1) \cdot \mu(x_2 \geq a_2 + d_2)
\]
which is exactly the non-trivial part of $\mu$ having
\uneg\ correlation between $x_1,x_2$.
\end{proof}

\noindent
\propnegcorrnonnegUthenE*
\begin{proof}
We shall only prove the claim about negative correlations;
the other two claims will follow by replacing ``$\leq$'' with
``$\geq$'' (for positive correlation) or ``$=$'' (for independence).

Our assumption is that $\Value = \{a_1 \ldots a_n\}$
with $0 \leq a_1 < \ldots < a_n$.
Thus there exists non-negative $d_1\ldots d_n$ such that
for all $j \in \fromtoset{1}{n}$ we have $a_j = d_1 + \ldots + d_j$,
that is
\[
a_j = \sum_{k \in \fromtoset{1}{n}} 1_{k \leq j} \cdot d_k.
\]
Now further assume that $\mu$ has \uneg\
correlation, and let $I \subseteq \fromtoset{1}{m}$ be given, 
so as to prove
\[
\expec{\mu}{\prod_{i \in I} x_i}
\leq \prod_{i \in I} \expec{\mu}{x_i}.
\]
For $i \in \fromtoset{1}{m}$ we have
\begin{eqnarray*}
\expec{\mu}{x_i} & = &
\sum_{j \in \fromtoset{1}{n}} 
\left( a_j \cdot \mu(x_i = a_j) \right)
\\[1mm]
& = &
\sum_{j \in \fromtoset{1}{n}} 
\left( \left( \sum_{k \in \fromtoset{1}{n}} 
1_{k \leq j} \cdot d_k \right) 
\cdot \mu(x_i = a_j) \right)
\\[1mm]
& = &
\sum_{k \in \fromtoset{1}{n}}
\left( d_k \cdot \sum_{j \in \fromtoset{1}{n}} \left( 
1_{k \leq j} \cdot \mu(x_i = a_j) \right) \right)
\\[1mm] 
& = &
\sum_{k \in \fromtoset{1}{n}}
\left( d_k \cdot \mu(x_i \geq a_k) \right).
\end{eqnarray*}
We also have
\begin{eqnarray*}
\expec{\mu}{\prod_{i \in I} x_i} & = & 
\sum_{\{a_{j_i} \in \Value\ \mid\ i \in I\}} \left( \left(\prod_{i \in I} a_{j_i} \right) 
\cdot \mu(\{x_i = a_{j_i}\ \mid\ i \in I\}) \right)
\\[1mm] 
& = &
\sum_{\{a_{j_i} \in \Value\ \mid\ i \in I\}} \left(
\mu(\{x_i = a_{j_i}\ \mid\ i \in I\}) \cdot \left(\prod_{i \in I} \sum_{k_i \in \fromtoset{1}{n}}
\left( 1_{k_i \leq j_i} \cdot d_{k_i} \right) \right) \right)
\\[1mm] 
& = &
\sum_{\{a_{j_i} \in \Value\ \mid\ i \in I\}} \left(
\mu(\{x_i = a_{j_i}\ \mid\ i \in I\}) \cdot \left(\sum_{\{k_i \in \fromtoset{1}{n}, i \in I\}} \prod_{i \in I} 
\left( 1_{k_i \leq j_i} \cdot d_{k_i} \right) \right) \right)
\\[1mm] 
& = &
\sum_{\{a_{j_i} \in \Value\ \mid\ i \in I\}} 
\sum_{\{k_i \in \fromtoset{1}{n}, i \in I\}} \left(
\mu(\{x_i = a_{j_i}\ \mid\ i \in I\}) \cdot \left(
\prod_{i \in I} 
\left( 1_{k_i \leq j_i} \cdot d_{k_i} \right) \right) \right)
\\[1mm] 
& = &
\sum_{\{k_i \in \fromtoset{1}{n}, i \in I\}} 
\sum_{\{a_{j_i} \in \Value\ \mid\ i \in I\}} \left(
\mu(\{x_i = a_{j_i}\ \mid\ i \in I\}) \cdot \left(
\prod_{i \in I} 
\left( 1_{k_i \leq j_i} \cdot d_{k_i} \right) \right) \right)
\\[1mm] 
& = &
\sum_{\{k_i \in \fromtoset{1}{n}, i \in I\}} 
\sum_{\{a_{j_i} \in \Value\ \mid\ i \in I\}} \left(
\left( \prod_{i \in I} d_{k_i}\right) \cdot
\mu(\{x_i = a_{j_i}\ \mid\ i \in I\})  \cdot \left(
\prod_{i \in I} 
 1_{k_i \leq j_i} \right) \right)
\\[1mm]
& = &
\sum_{\{k_i \in \fromtoset{1}{n}, i \in I\}} \left( 
\left( \prod_{i \in I} d_{k_i}\right) \cdot
\sum_{\{a_{j_i} \in \Value\ \mid\ i \in I\}} \left(
\mu(\{x_i = a_{j_i}\ \mid\ i \in I\}) \cdot \left(
\prod_{i \in I} 
1_{k_i \leq j_i} \right) \right) \right)
\\[1mm]
& = &
\sum_{\{k_i \in \fromtoset{1}{n}, i \in I\}} \left( 
\left(\prod_{i \in I} d_{k_i}\right) \cdot
\mu(\{x_i \geq a_{k_i}\ \mid\ i \in I\}) \right)
\end{eqnarray*}
Because $\mu$ has \uneg\ correlation, we know
that
\[
\mu(\{x_i \geq a_{k_i}\ \mid\ i \in I\}) \leq\ \prod_{i \in I} 
\mu(x_i \geq a_{k_i})
\]
which entails, due to our assumption that each $d_j$ is non-negative,
that
\[
\left( \prod_{i \in I} d_{k_i} \right) \cdot 
\mu(\{x_i \geq a_{k_i} \mid\ i \in I\}) 
\leq\ 
\prod_{i \in I} \left( d_{k_i} \cdot \mu(x_i \geq a_{k_i}) \right).
\]
But this implies the desired inequality
\begin{eqnarray*}
\expec{\mu}{\prod_{i \in I}x_i} & = & 
\sum_{\{k_i \in \fromtoset{1}{n}, i \in I\}} \left( 
\left(\prod_{i \in I} d_{k_i}\right) \cdot
\mu(\{x_i \geq a_{k_i}\ \mid\ i \in I\}) \right)
\\[1mm] & \leq &
\sum_{\{k_i \in \fromtoset{1}{n}, i \in I\}} \left( 
\prod_{i \in I} \left( d_{k_i} \cdot \mu(x_i \geq a_{k_i}) \right)
\right)
\\[1mm] & = &
\prod_{i \in I} \left( \sum_{k_i \in \fromtoset{1}{n}}
\left( d_{k_i} \cdot \mu(x_i \geq a_{k_i}) \right) \right)
\\[1mm] & = &
\prod_{i \in I} \expec{\mu}{\{x_i\}}.
\end{eqnarray*}
\end{proof}

\propSrinivasanpreservesE*
\begin{proof}
We shall establish a series of Lemmas:

\begin{lemma}
\label{lem:req3c}
For all tuples $t$ with $S_q(t)$, for all $(i,j) \in AP(t)$,
and for all $I \subseteq \fromtoset{1}{m}$,
with $t'_1 = T_1(t,i,j)$ and $t'_2 = T_2(t,i,j)$ we have
\[
p(t,t'_1) \cdot \prod_{k \in I} t'_1(k)
  +
p(t,t'_2) \cdot \prod_{k \in I} t'_2(k)
   \leq  \alpha(t,i,j) \cdot \prod_{k \in I} t(k)
\]
\end{lemma}
\begin{proof}
We do a case analysis on whether $i$ and/or $j$ belongs to $I$.

If $i \notin I$ and $j \notin I$ then the claim follows from the calculation
\begin{eqnarray*}
& & p(t,t'_1) \cdot \prod_{k \in I} t'_1(k)
  +
p(t,t'_2) \cdot \prod_{k \in I} t'_2(k)
\\ & = &
p(t,t'_1) \cdot \prod_{k \in I} t(k)
  +
p(t,t'_2) \cdot \prod_{k \in I} t(k)
\\ \mbox{Equation}~(\ref{eq:t1t2-alpha}) & = &
\alpha(t,i,j) \cdot \prod_{k \in I} t(k).
\end{eqnarray*}
If $i \in I$ but $j \notin I$ (the case for $j \in I$ but $i \notin I$
is symmetric) then the claim follows from the calculation
\begin{eqnarray*}
& & p(t,t'_1) \cdot \prod_{k \in I} t'_1(k)
  +
p(t,t'_2) \cdot \prod_{k \in I} t'_2(k)
\\ & = &
 p(t,t'_1) \cdot t'_1(i) \cdot \prod_{k \in I \setminus \{i\}} t(k)
  +
p(t,t'_2) \cdot t'_2(i) \cdot \prod_{k \in I \setminus \{i\}} t(k)
\\ \mbox{Lemma}~\ref{lem:sri-req2-key} & = & 
t(i) \cdot \alpha(t,i,j) \cdot \prod_{k \in I \setminus \{i\}} t(k)
= \alpha(t,i,j) \cdot \prod_{k \in I} t(k).
\end{eqnarray*}
Finally, if $i,j \in I$ then the claim follows from the calculation
\begin{eqnarray*}
& & p(t,t'_1) \cdot \prod_{k \in I} t'_1(k)
  +
p(t,t'_2) \cdot \prod_{k \in I} t'_2(k)
\\ & = &
 p(t,t'_1) \cdot t'_1(i) \cdot t'_1(j) \cdot \prod_{k \in I \setminus \{i,j\}} t(k)
  +
p(t,t'_2) \cdot t'_2(i) \cdot t'_2(j) \cdot \prod_{k \in I \setminus \{i,j\}} t(k)
\\ \mbox{Lemma}~\ref{lem:sri-req3-key} & \leq & 
t(i) \cdot t(j) \cdot \alpha(t,i,j) \cdot \prod_{k \in I \setminus \{i,j\}} t(k)
= \alpha(t,i,j) \cdot \prod_{k \in I} t(k).
\end{eqnarray*}

\end{proof}

\begin{lemma}
\label{lem:req3b}
For all tuples $t$ with $S_q(t)$, 
and for all $I \subseteq \fromtoset{1}{m}$, 
\[
\sum_{t'} \left( p(t,t') \cdot \prod_{i \in I} t'(i) \right)
\leq \prod_{i \in I} t(i) 
\]
\end{lemma}
\begin{proof}
If $AP(t) = \emptyset$, then
$p(t,t) = 1$ but $p(t,t') = 0$ for $t' \neq t$
which yields the claim (even with ``$=$'' rather than ``$\leq$'').
If $AP(t) \neq \emptyset$, then
\begin{eqnarray*}
\sum_{t'} \left( p(t,t') \cdot \prod_{i \in I} t'(i) \right)
& = &
\sum_{(i,j) \in AP(t)}\
\sum_{t' \in T_1(t,i,j) \cup T_2(t,i,j)}
\left( p(t,t') \cdot \prod_{k \in I} t'(k) \right)
\\
\mbox{Lemma}~\ref{lem:req3c}) & \leq &
\sum_{(i,j) \in AP(t)}
\left( \alpha(t,i,j) \cdot \prod_{k \in I} t(k) \right)
= \left( \prod_{i \in I} t(k) \right) \cdot 
\left( \sum_{(i,j) \in AP(t)} \alpha(t,i,j) \right) 
\\
\mbox{Equation}~\ref{eq:alpha-sum}
& = & \prod_{k \in I} t(k)
\end{eqnarray*}

\end{proof}

\begin{lemma}
\label{lem:req3a}
For all $j \geq 1$, and all $I \subseteq \fromtoset{1}{m}$,
\[
\expec{\mu^{j+1}}{\prod_{i \in I} x_i}
\leq
\expec{\mu^j}{\prod_{i \in I} x_i}.
\]
\end{lemma}
\begin{proof}
This follows from the calculation
\begin{eqnarray*}
\expec{\mu^{j+1}}{\prod_{i \in I} x_i}
& = &
\sum_{t'} \left( \left( \prod_{i \in I} t'(i) \right) \cdot \mu^{j+1}(t') \right)
\\ & = &
\sum_{t'} \left( \left( \prod_{i \in I} t'(i) \right) \cdot \sum_{t} \left( \mu^j(t) \cdot p(t,t') \right) \right) 
 \\ & = &
\sum_{t} \left( \mu^j(t) \cdot \sum_{t'} \left( p(t,t') \cdot
\prod_{i \in I} t'(i) \right) \right)
\\ \mbox{Lemma}~\ref{lem:req3b} & \leq &
\sum_{t} \left( \mu^j(t) \cdot \prod_{i \in I} t(i) \right)
= 
\expec{\mu^j}{\prod_{i \in I} x_i}
\end{eqnarray*} 
\end{proof}

We can now finish the proof of
Proposition~\ref{prop:Srinivisan-preservesE}.
For a given $j$ such that $\mu^j$ has \eneg\ correlation
between $x_1 \ldots x_m$, the claim follows because for a
given $I \subseteq \fromtoset{1}{m}$ 
we have the calculation
\begin{eqnarray*}
& & \expec{\mu^{j+1}}{\prod_{i \in I} x_i} 
\\ \mbox{Lemma}~\ref{lem:req3a}
& \leq & 
\expec{\mu^j}{\prod_{i \in I} x_i}.
\\ \mbox{assumption} & \leq &
\prod_{i \in I} \expec{\mu^j}{x_i}
\\ \mbox{Lemma}~\ref{lem:req2c}
& = & \prod_{i \in I} p_i = 
\prod_{i \in I} \expec{\mu^{j+1}}{x_i}
\end{eqnarray*}
\end{proof}

\propaddnonnegpreservesE*
\begin{proof}
We shall only prove the claim about negative correlations;
the other two claims will follow by replacing ``$\leq$'' with
``$\geq$'' (for positive correlation) or ``$=$'' (for independence).

For $I \subseteq \fromtoset{1}{m}$, we have
\begin{eqnarray*}
\expec{\mu'}{\prod_{i \in I} x_i}
& = & \expec{\mu}{\prod_{i \in I}(x_i + c_i)}
\\ & = & 
\expec{\mu}{\sum_{I' \subseteq I}
\left( \left( \prod_{i \in I'} x_i \right) \cdot 
\left( \prod_{i \notin I'} c_i \right)  \right)}
\\ & = &
\sum_{I' \subseteq I}
\left( \left( \prod_{i \notin I'} c_i \right)
\cdot \expec{\mu}{\prod_{i \in I'} x_i} \right)
\end{eqnarray*}
and also 
\begin{eqnarray*}
\prod_{i \in I} \expec{\mu'}{x_i}
& = &
\prod_{i \in I} \expec{\mu}{x_i + c_i}
\\ & = &
\prod_{i \in I} \left( \expec{\mu}{x_i} + c_i \right)
\\ & = &
\sum_{I' \subseteq I} \left(
\left( \prod_{i \notin I'} c_i \right) \cdot 
\left( \prod_{i \in I'} \expec{\mu}{x_i} \right) \right).
\end{eqnarray*}
We can now show that
$\mu'$ has \eneg\ correlation between $x_1 \ldots x_m$,
because for a given $I \subseteq \fromtoset{1}{m}$ we have the calculation
\begin{eqnarray*}
& & \expec{\mu'}{\prod_{i \in I} x_i}
\\ & = &
\sum_{I' \subseteq I}
\left( \left( \prod_{i \notin I'} c_i \right)
\cdot \expec{\mu}{\prod_{i \in I'} x_i} \right)
\\ & \leq &
\sum_{I' \subseteq I}
\left( \left( \prod_{i \notin I'} c_i \right)
\cdot \left( \prod_{i \in I'} \expec{\mu}{x_i} \right) \right)
\\ & = &
\prod_{i \in I} \expec{\mu'}{x_i}
\end{eqnarray*}
where the $\leq$ is justified due to our assumption
that $\mu$ has \eneg\ correlation
between $x_1\ldots x_m$ as then
$\expec{\mu}{\prod_{i \in I'}x_i} \leq \prod_{i \in I'}\expec{\mu}{x_i}$,
and due to our assumption that each $c_i$ is non-negative
as then also $\prod_{i \notin I'} c_i$ is non-negative.
\end{proof}
\propbinarypreserveE*

\begin{proof}
With $p_i$ the probability that $C_i$ is chosen (so $p_1 + p_2 = 1$),
we have 
\begin{eqnarray*}
& & \expec{\mu'}{x_1 \cdot x_2} 
\\ & = &
p_1 \cdot \expec{\mu}{(x_1 + c_1 + d_1) \cdot (x_2 + c_2 + d_2)}
  +
 p_2 \cdot \expec{\mu}{(x_1 + c_1) \cdot (x_2 + c_2)}
\\ & = & \expec{\mu}{x_1 \cdot x_2} +
 p_1 \cdot c_2 \cdot \expec{\mu}{x_1} +
 p_1 \cdot d_2 \cdot \expec{\mu}{x_1} +
 p_2 \cdot c_2 \cdot \expec{\mu}{x_1} +
\\ & &
 p_1 \cdot c_1 \cdot \expec{\mu}{x_2} +
 p_1 \cdot d_1 \cdot \expec{\mu}{x_2} +
 p_2 \cdot c_1 \cdot \expec{\mu}{x_2} +
\\ & & 
  c_1 \cdot c_2 + 
   p_1 \cdot c_1 \cdot d_2 + 
   p_1 \cdot d_1 \cdot c_2 + 
   p_1 \cdot d_1 \cdot d_2 
\end{eqnarray*} 
whereas
\begin{eqnarray*}
& & \expec{\mu'}{x_1} \cdot \expec{\mu'}{x_2}
\\ & = & 
\left(\expec{\mu}{x_1} + c_1 + p_1 \cdot d_1 \right)
\cdot \left (\expec{\mu}{x_2} + c_2 + p_1 \cdot d_2 \right)
\\ & = &
\expec{\mu}{x_1} \cdot \expec{\mu}{x_2} +
c_2 \cdot \expec{\mu}{x_1} + p_1 \cdot d_2 \cdot \expec{\mu}{x_1} +
\\ & &
c_1 \cdot \expec{\mu}{x_2} + p_1 \cdot d_1 \cdot \expec{\mu}{x_2} + 
\\ & & 
 c_1 \cdot c_2 + p_1 \cdot c_1 \cdot d_2 +
 p_1 \cdot d_1 \cdot c_2 + p_1 \cdot d_1 \cdot p_1 \cdot d_2
\end{eqnarray*}
and we observe that, with $R$ being ``$\leq$'' or ``$\geq$'',
that the desired
\[
\expec{\mu'}{x_1 \cdot x_2}\ \ R\ \ \expec{\mu'}{x_1} \cdot \expec{\mu'}{x_2}
\]
will happen if and only if
\begin{equation}
\label{eq:binary-preserveE}
\expec{\mu}{x_1 \cdot x_2} + p_1\cdot d_1 \cdot d_2\ \
R\  \
\expec{\mu}{x_1} \cdot \expec{\mu'}{x_2}
+ p_1\cdot p_1 \cdot d_1 \cdot d_2. 
\end{equation}
\begin{itemize}
\item
For the claim about negative correlation, where $R$ is ``$\leq$'',
we have assumed
$\expec{\mu}{x_1 \cdot x_2} \leq \expec{\mu}{x_1} \cdot \expec{\mu}{x_2}$
so a sufficient condition for (\ref{eq:binary-preserveE}) is
\[
p_1\cdot d_1 \cdot d_2\ 
\leq
p_1\cdot p_1 \cdot d_1 \cdot d_2\ 
\]
which because $p_1 \leq 1$ and thus $p_1 \geq p_1 \cdot p_1$
will happen if $d_1 \cdot d_2$ is negative or zero.
\item
For the claim about positive correlation, where $R$ is ``$\geq$'',
we have assumed
$\expec{\mu}{x_1 \cdot x_2} \geq \expec{\mu}{x_1} \cdot \expec{\mu}{x_2}$
so a sufficient condition for (\ref{eq:binary-preserveE}) is
\[
p_1\cdot d_1 \cdot d_2\ 
\geq
p_1\cdot p_1 \cdot d_1 \cdot d_2\ 
\]
which because $p_1 \leq 1$ and thus $p_1 \geq p_1 \cdot p_1$
will happen if $d_1 \cdot d_2$ is positive or zero.
\end{itemize}
\end{proof}

\propballsbinspreserveEneg*
\begin{proof}
With $p_i$ the probability of choosing command $C_i$, 
so that $p_1 + \ldots + p_m = 1$, the claim follows
because for a given $I \subseteq \fromtoset{1}{m}$ 
we have the calculation
\begin{eqnarray*}
& & \expec{\mu'}{\prod_{i \in I}{x_i}}
\\ & = & 
\sum_{j \in I} \left( p_j \cdot 
\expec{\mu}{(x_j + 1) \cdot \prod_{i \in I \setminus \{j\}} x_i} \right)
 +
\sum_{j \notin I} \left( p_j \cdot 
\expec{\mu}{\prod_{i \in I} x_i} \right)
\\ & = & 
\sum_{j \in I} \left( p_j \cdot 
\expec{\mu}{\prod_{i \in I} x_i} \right)
 +
\sum_{j \in I} \left( p_j \cdot 
\expec{\mu}{\prod_{i \in I \setminus \{j\}} x_i} \right)
 +
\sum_{j \notin I} \left( p_j \cdot 
\expec{\mu}{\prod_{i \in I} x_i} \right)
\\
\mbox{(assumption)}
& \leq &
\sum_{j \in I} \left( p_j \cdot 
\prod_{i \in I} \expec{\mu}{x_i} \right)
 +
\sum_{j \in I} \left( p_j \cdot 
\prod_{i \in I \setminus \{j\}} \expec{\mu}{x_i} \right)
 +
\sum_{j \notin I} \left( p_j \cdot 
\prod_{i \in I} \expec{\mu}{x_i} \right)
\\
(p_1 + \ldots p_m = 1)
& = &
\prod_{i \in I} \expec{\mu}{x_i} 
+ 
\sum_{j \in I} \left( p_j \cdot 
\prod_{i \in I \setminus \{j\}} \expec{\mu}{x_i} \right)
\\ 
\mbox{(add non-neg terms)} & \leq &
\prod_{i \in I} \left( \expec{\mu}{x_i} + p_i \right)
\\
& = & \prod_{i \in I} \expec{\mu'}{x_i}.
\end{eqnarray*}
    
\end{proof}

\lemmonoweakest*
\begin{proof}
For all states $s$, with $s' = C(s)$ we must show for all $i \in \fromtoset{1}{m}$
and all values $a'$:
\[
 s'(x_i) \geq a' \mbox{ iff } s(x_i) \geq f(i,a')
\]
which amounts to
\[
g_i(s(x_i)) \geq a' \mbox{ iff } s(x_i) \geq \mathsf{min}(\{a\ \mid\ g_i(a) \geq a'\}).
\]
For ``if'', assume that 
$s(x_i) \geq a_0$ where
 $a_0$ is the smallest element in the non-empty set
$\{a\ \mid\ g_i(a) \geq a'\}$; then from $g_i$ being non-decreasing
we get the desired
$g_i(s(x_i)) \geq g_i(a_0) \geq a'$.

For ``only if'', assume that
$g_i(s(x_i)) \geq a'$;
thus $s(x_i)$ belongs to the set
$\{a\ \mid\ g_i(a) \geq a'\}$ and hence is greater than or equal
its minimum, as desired.
\end{proof}

\propgencorrxy*
\begin{proof}
In each case, our goal is to prove for given $a,b$ that
\[
  \mu'(x_1 \geq a, x_2 \geq b)\ R\ \mu'(x_1 \geq a) \cdot \mu'(x_2 \geq b)
\]
where $\mathsf{R}$ is ``$\leq$'' for the case of condition~\ref{gen-negcorr2},
and $\mathsf{R}$ is ``$\geq$'' for the case of condition~\ref{gen-poscorr2}.

Because $\{f_1(a), \ldots f_n(a)\}$ is a finite set,
it splits the possible values into at most $n+1$ partitions;
with $J_A$ indexing those partitions,
we can thus write the set of states
as the disjoint union of non-empty sets
$\{A_j\ \mid\ j \in J_A\}$
where for each $j \in J_A$ and each $i \in \fromtoset{1}{n}$,
either $s(x) \geq f_i(1,a)$ for all $s \in A_j$
(in which case we write $A_j \geq f_i(1,a)$)
or $s(x) < f_i(1,a)$ for all $s \in A_j$
(in which case we write $A_j < f_i(1,a)$).
We can thus write
\[
\mu(x_1 \geq f_i(1,a)) = \sum_{j \in J_A}
1_{A_j \geq f_i(1,a)} \cdot \mu(A_j).
\]
Similarly, we can write the set of states
as the disjoint union of non-empty sets
$\{B_j\ \mid\ j \in J_B\}$
where for each $j \in J_B$ and each $i \in \fromtoset{1}{n}$,
either $s(x) \geq f_i(2,b)$ for all $s \in B_j$
(in which case we write $B_j \geq f_i(2,b)$)
or $s(x) < f_i(2,b)$ for all $s \in A_j$
(in which case we write $B_j < f_i(2,b)$), and thus
\[
\mu(x_2 \geq f_i(2,b)) = \sum_{j \in J_B}
1_{B_j \geq f_i(2,b)} \cdot \mu(B_j).
\]
With $p_i$ the probability that command $C_i$ is chosen, 
we can now write
\begin{eqnarray*}
\mu'(x_1 \geq a)
& = & \sum_{i \in \fromtoset{1}{n}} \left( p_i \cdot \mu(x_1 \geq f_i(1,a)) \right)
\\ 
& = & \sum_{i \in \fromtoset{1}{n}} \left( p_i \cdot \sum_{j \in J_A} \left( 1_{A_j \geq f_i(1,a)} \cdot \mu(A_j)
\right) \right)
\end{eqnarray*}
and similarly (with renaming)
\[
\mu'(x_2 \geq b)
= \sum_{i' \in \fromtoset{1}{n}} \left( p_{i'} \cdot \sum_{j' \in J_B} \left( 1_{B_{j'} \geq f_{i'}(2,b)} \cdot \mu(B_{j'}) 
\right) \right)
\]
so that
\begin{eqnarray*}
& & \mu'(x_1 \geq a) \cdot \mu'(x_2 \geq b) \\[1mm]
& = & 
\sum_{j \in J_A,\, j' \in J_B,\, i, i' \in \fromtoset{1}{n}} 
\left(
p_{i} \cdot p_{i'} \cdot 1_{A_j \geq f_i(1,a)} \cdot 1_{B_{j'} \geq f_{i'}(2,b)} \cdot
\mu(A_j) \cdot \mu(B_{j'}) \right).
\end{eqnarray*}
Because in both cases we assume $\mu$ to have the correlation
we want to prove for $\mu'$, we also have the calculation
\begin{eqnarray*}
& & \mu'(x_1 \geq a, x_2 \geq  b) \\
\\ & = & \sum_{i \in \fromtoset{1}{n}} 
\left( p_i \cdot \mu(x_1 \geq f_i(1,a), x_2 \geq f_i(2,b)) \right)
\\  & \mathsf{R} &
\sum_{i \in \fromtoset{1}{n}} \left( p_i \cdot \mu(x_1 \geq f_i(1,a)) \cdot \mu(x_2 \geq f_i(2,b)) \right)
\\ & = &
\sum_{i \in \fromtoset{1}{n}} \left( p_i \cdot 
\sum_{j \in J_A} \left( 1_{A_j \geq f_i(1,a)} \cdot \mu(A_j) \right) \cdot
\sum_{j' \in J_B} \left( 1_{B_{j'} \geq f_i(2,b)} \cdot \mu(B_{j'}) \right) \right)
\\ & = &
\sum_{j \in J_A,\, j' \in J_B,\, i \in \fromtoset{1}{n}} 
\left(
p_i \cdot 1_{A_j \geq f_i(1,a)} \cdot 1_{B_{j'} \geq f_i(2,b)} \cdot
\mu(A_j) \cdot
\mu(B_{j'}) \right).
\end{eqnarray*}
By comparing the two results above, we see that to accomplish our goal
it suffices for given $j \in J_A$ and $j' \in J_B$ to prove:
\[
\sum_{i \in \fromtoset{1}{n}} 
\left(
p_i \cdot 1_{A_j \geq f_i(1,a)} \cdot 1_{B_{j'} \geq f_i(2,b)} \right)
\ \ \mathsf{R}\
\sum_{i, i' \in \fromtoset{1}{n}} 
\left(
p_{i} \cdot p_{i'} \cdot 1_{A_j \geq f_i(1,a)} \cdot 1_{B_{j'} \geq f_{i'}(2,b)} \right)
\]
which with
\begin{eqnarray*}
I & = & \{i \in \fromtoset{1}{n}\ \mid\ A_j \geq f_i(1,a),\; B_{j'} \geq f_i(2,b) \} \\
I' & = & \{(u,w)\ \mid u,w \in \fromtoset{1}{n},\; A_j \geq f_u(1,a),\; B_{j'} \geq f_w(2,b) \} 
\end{eqnarray*}
amounts to proving:
\begin{equation}
\label{goal_cor2}
\sum_{i \in I} p_i\ \ \mathsf{R}\  \sum_{(u,w) \in I'} (p_u \cdot p_w).
\end{equation}
To establish our goal (\ref{goal_cor2}), we 
state a number of auxiliary results.
\begin{lemma}
\label{lemmai1i2i1i2}
For $u,w \in \fromtoset{1}{n}$,
$u \in I$ and $w \in I$ iff $(u,w) \in I'$ and $(w,u) \in I'$.
\end{lemma}
\begin{proof}
Each side of the biconditional states that
$A_j \geq f_u(1,a)$, $B_{j'} \geq f_u(2,b)$,
$A_j \geq f_w(1,a)$, $B_{j'} \geq f_w(2,b)$.
\end{proof}
\begin{lemma}
\label{lemmai1i2cond1}
Assume that condition~\ref{gen-negcorr2} of Proposition~\ref{prop:gen-corr_xy} holds. 
Then for all $u,w \in \fromtoset{1}{n}$: 
if $u \in I$ and $w \notin I$
then  $(u,w) \in I'$ or $(w,u) \in I'$.
\end{lemma}
\begin{proof}
To get a contradiction, assume that
$(u,w) \notin I'$ and $(w,u) \notin I'$, that is
\begin{enumerate}
\item
\label{cor2n-line1}
$A_j < f_u(1,a)$ or $B_{j'} < f_w(2,b)$
\item
\label{cor2n-line2}
$A_j < f_w(1,a)$  or $B_{j'} < f_u(2,b)$
\end{enumerate}
but from $u \in I$ we have 
$A_j \geq f_u(1,a)$ and
$B_{j'} \geq f_u(2,b)$ 
so from line~\ref{cor2n-line1} we infer that
$B_{j'} < f_w(2,b)$
and from line~\ref{cor2n-line2} we infer that
$A_j < f_w(1,a)$. Transitivity now gives us
$f_u(1,a) < f_w(1,a)$ and $f_u(2,b) < f_w(2,b)$ which
contradicts condition~\ref{gen-negcorr2}.
\end{proof}

\begin{lemma}
\label{lemmai1i2cond2}
Assume that condition~\ref{gen-poscorr2} of Proposition~\ref{prop:gen-corr_xy} holds. 
Then for all $u,w \in \fromtoset{1}{n}$: 
if $(u,w) \in I'$ then $u \in I$ or $w \in I$.
\end{lemma}
\begin{proof}
To get a contradiction, assume that $u \notin I$ and $w \notin I$,
that is
\begin{enumerate}
\item
\label{cor2p-line1}
$A_j < f_u(1,a)$ or $B_{j'} < f_u(2,b)$
\item
\label{cor2p-line2}
$A_j < f_w(1,a)$  or $B_{j'} < f_w(2,b)$
\end{enumerate}
but from $(u,w) \in I'$ we have 
$A_j \geq f_u(1,a)$ and
$B_{j'} \geq f_w(2,b)$
so from line~\ref{cor2p-line1} we infer that
$B_{j'} < f_u(2,b)$
and from line~\ref{cor2p-line2} we infer that
$A_j < f_w(1,a)$. 
Transitivity now gives us
$f_u(1,a) < f_w(1,a)$ and $f_w(2,b) < f_u(2,b)$ which
contradicts condition~\ref{gen-poscorr2}.
\end{proof}
We can now show that if condition~\ref{gen-negcorr2} holds 
then we have (\ref{goal_cor2}) with ``$\leq$'' for $R$:
\begin{eqnarray*}
& & \sum_{i \in I} p_i = \sum_{u \in I} p_u \\
\mbox{(as $\sum_{w = 1}^n p_w = 1$)} & = &
\sum_{u \in I} p_u \cdot \left( \sum_{w \in \fromtoset{1}{n}} p_w \right)
\\ & = &
\sum_{u \in I,\, w \in I} \left( p_u \cdot p_w \right)
+
\sum_{u \in I,\, w \notin I} \left( p_u \cdot p_w \right)
\\ \mbox{(by Lemma \ref{lemmai1i2cond1})}\
 & \leq &
\sum_{u \in I,\, w \in I} \left( p_u \cdot p_w \right)
+ \\ & &
\sum_{(u,w) \in I'\; \mid\; u \in I,\, w \notin I} \left( p_u \cdot p_{w} \right)
+
\sum_{(w,u) \in I'\; \mid\; u \in I,\, w \notin I} \left( p_u \cdot p_{w} \right)
\\ \mbox{(by Lemma \ref{lemmai1i2i1i2})}\
 & = &
\sum_{(u,w) \in I'\; \mid\; u \in I,\, w \in I} \left( p_u \cdot p_{w} \right)  +
\\ & &
\sum_{(u,w) \in I'\; \mid\; u \in I,\, w \notin I} \left( p_u \cdot p_{w} \right)
+
\sum_{(u,w) \in I'\; \mid\; u \notin I,\, w \in I} \left( p_u \cdot p_{w} \right)
\\ \mbox{(include $u,w \notin I$)}
& \leq &
 \sum_{(u,w) \in I'} (p_u \cdot p_{w}).
\end{eqnarray*}
And we can show that if condition~\ref{gen-poscorr2} holds
then we have (\ref{goal_cor2}) with ``$\geq$'' for $R$:
\begin{eqnarray*}
\sum_{(u,w) \in I'} (p_u \cdot p_{w}) & = &
\sum_{(u,w) \in I'\; \mid\; (w,u) \in I'} (p_u \cdot  p_{w}) +
\\ &  &
\sum_{(u,w) \in I'\; \mid\; (w,u) \notin I'} (p_u \cdot p_{w})
\\ \mbox{(by Lemma \ref{lemmai1i2i1i2})}\
& \leq &
\sum_{u \in I,\; w \in I} (p_u \cdot  p_{w}) +
\\ \mbox{(by Lemma \ref{lemmai1i2cond2})}\
&  &
\sum_{u \in I,\; w \notin I} (p_u \cdot p_{w})
\\ & = &
\sum_{u \in I} p_u \cdot \left( \sum_{w \in \fromtoset{1}{n}} p_{w} \right)
\ = \
\sum_{u \in I} p_u.
\end{eqnarray*}
This concludes the proof of Proposition~\ref{prop:gen-corr_xy}.
\end{proof}

\propgencorrxyz*
\begin{proof}
In each case, our goal is to prove for given $a_1,\ldots a_m$ that
\[
  \mu'(x_1 \geq a_1, \ldots, x_m \geq a_m)\ R\ 
\mu'(x_1 \geq a_1) \cdot \ldots \cdot \mu'(x_m \geq a_m)
\]
where $\mathsf{R}$ is ``$\leq$'' for the case of condition~\ref{gen-negcorr},
and $\mathsf{R}$ is ``$\geq$'' for the case of condition~\ref{gen-poscorr}.

Because the set $\{f_j(i,a_i)\ \mid\ j \in \fromtoset{1}{n}, i \in \fromtoset{1}{m}\}$
is a finite set, it splits (cf.~the proof of Proposition~\ref{prop:gen-corr_xy}) 
the possible values into (at most $nm+1$) partitions,
and hence further splits the states into (at most $(nm+1)^m$) partitions.
With $K$ indexing those partitions,
we can thus write the set of states
as the disjoint union of non-empty sets
$\{A_k\ \mid\ k \in K\}$
where for each $k \in K$ and each $j \in \fromtoset{1}{n}$ and each $i \in \fromtoset{1}{m}$,
either $s(x_i) \geq f_j(i,a_i)$ for all $s \in A_k$
(in which case we write $A_k(i) \geq f_j(i,a_i)$)
or $s(x_i) < f_j(i,a_i)$ for all $s \in A_k$
(in which case we write $A_k(i) < f_j(i,a_i)$).

With $p_j$ the probability that command $C_j$ is chosen,
for $i \in \fromtoset{1}{m}$ we can thus write
\begin{eqnarray*}
\mu'(x_i \geq a_i) & = & \sum_{j \in \fromtoset{1}{n}} \left( p_j \cdot \mu(x_i \geq f_j(i,a_i)) \right)
\\
& = & \sum_{j \in \fromtoset{1}{n}} \left( p_j \cdot \sum_{k \in K} \left( 1_{A_k(i) \geq f_j(i,a_i)} \cdot \mu(A_k)
\right) \right)
\end{eqnarray*}
which shows that
\begin{eqnarray*}
& & \mu'(x_1 \geq a_1) \cdot \ldots \cdot \mu'(x_m \geq a_m) \\[1mm]
& = & 
\sum_{k_1 \ldots k_m \in K,\ j_1\ldots j_m \in \fromtoset{1}{n}} 
\left(\prod_{i \in \fromtoset{1}{m}} \left( p_{j_i} \cdot 1_{A_{k_i}(i) \geq f_{j_i}(i,a_i)} \cdot \mu(A_{k_i})
\right) \right).
\end{eqnarray*}
Because in both cases we assume $\mu$ to have the correlation
we want to prove for $\mu'$, we also have the calculation
\begin{eqnarray*}
& & \mu'(x_1 \geq a_1, \ldots, x_m \geq a_m) = \sum_{j \in \fromtoset{1}{n}} \left( p_j \cdot
\mu(x_1 \geq f_j(1,a_1), \ldots, x_n \geq f_j(m,a_m)) \right)
\\  & \mathsf{R} &
\sum_{j \in \fromtoset{1}{n}} \left( p_j \cdot \prod_{i \in \fromtoset{1}{m}} \mu(x_i \geq f_j(i,a_i)) \right)
\\ & = &
\sum_{j \in \fromtoset{1}{n}} \left( p_j \cdot \prod_{i \in \fromtoset{1}{m}} 
\left( \sum_{k \in K} 1_{A_k(i) \geq f_j(i,a_i)} \cdot \mu(A_k) \right) \right)
\\ & = &
\sum_{k_1 \ldots k_m \in K,\ j \in \fromtoset{1}{n}} \left(p_j \cdot
\left(\prod_{i \in \fromtoset{1}{m}} \left( 1_{A_{k_i}(i) \geq f_j(i,a_i) } \cdot  \mu(A_{k_i}) \right) \right) \right)
\end{eqnarray*}
By comparing the two results above, we see that to accomplish our goal
it suffices for given $k_1 \ldots k_m \in K$ to prove:
\[
\sum_{j \in \fromtoset{1}{n}} 
\left(
p_j \cdot \prod_{i \in \fromtoset{1}{m}} \left( 1_{A_{k_i}(i) \geq f_j(i,a_i)}
\right) \right)
\ \ \mathsf{R}\
\sum_{j_1 \ldots j_m \in \fromtoset{1}{n}} 
\left(
\prod_{i \in \fromtoset{1}{m}} \left( p_{j_i} \cdot 1_{A_{k_i}(i) \geq f_{j_i}(i,a_i)} \right) \right) 
\]
which with
\begin{eqnarray*}
J & = & \{j \in \fromtoset{1}{n}\ \mid\ \forall i \in \fromtoset{1}{m}: A_{k_i}(i) \geq f_j(i,a_i)\}
\\
J' & = & \{(j_1 \in \fromtoset{1}{n},\ldots, j_m \in \fromtoset{1}{n})\ \mid\ 
\forall i \in \fromtoset{1}{m}: 
A_{k_i}(i) \geq f_{j_i}(i,a_i) \}
\end{eqnarray*}
amounts to proving:
\[
\sum_{j \in J} p_j\ \ \mathsf{R}\  \sum_{(j_1,\ldots,j_m) \in J'} \left( \prod_{i \in \fromtoset{1}{m}} p_{j_i} \right)
\]
which because $p_1 + \ldots + p_n = 1$ and thus
\[
\sum_{j \in J} p_j = \left( \sum_{j_1 \in J} p_{j_1} \right) \cdot 
\left( \sum_{j_2 \in \fromtoset{1}{n}} p_{j_2} \right) \cdot \ldots
\cdot \left( \sum_{j_m \in \fromtoset{1}{n}} p_{j_m} \right)
= \sum_{j_1 \in I, j_2 \ldots j_m \in \fromtoset{1}{n}} 
\left( \prod_{i \in \fromtoset{1}{m}} p_{j_i} \right)
\]
amounts to proving:
\[
\sum_{j_1 \in J, j_2 \ldots j_m \in \fromtoset{1}{n}} \left( \prod_{i \in \fromtoset{1}{m}} p_{j_i} \right)
\ \mathsf{R}\  \sum_{(j_1,\ldots,j_m) \in J'} \left( \prod_{j \in \fromtoset{1}{m}} p_{j_i} \right).
\]
To do so, it suffices for each multiset $M$ to
show (with equality on multisets defined such that say
$\{4,7,4\} = \{4,4,7\} \neq \{4,7,7\}$) that
\[
\sum_{j_1 \in J, j_2 \ldots j_m \in \fromtoset{1}{n}\ \mid\ \{j_1,j_2,\ldots,j_m\} = M}
\left( \prod_{i \in \fromtoset{1}{m}} p_{j_i} \right)\
\ \mathsf{R}\  \sum_{(j_1,\ldots,j_m) \in J'\ \mid\ \{j_1,\ldots,j_m\} = M} \left(
\prod_{i \in \fromtoset{1}{m}} p_{j_i} \right).
\]
To do so, it suffices to show that (with $\left| S \right|$ denoting
the cardinality of a set $S$)
\begin{eqnarray*}
& & 
\left| \{(j_1,\ldots,j_m)\ \mid j_1 \in J, j_2 \ldots j_m \in \fromtoset{1}{n},\
 \{j_1,j_2,\ldots,j_m\} = M\} \right|
\\ &
\mathsf{R}\ & \left| \{(j_1,\ldots,j_m) \in J'\ \mid\ \{j_1,\ldots,j_m\} = M\} \right|.
\end{eqnarray*}
To do so, it suffices for given $(j_1,\ldots,j_m)$ with
$\{j_1,\ldots,j_m\} = M$ to show that
\begin{eqnarray*}
& &
\left|\{\Pi\ \mid\ \Pi(j_1,\ldots,j_m) \in J \times \fromtoset{1}{n} \times \ldots \times 
\fromtoset{1}{n} \}\right| \\
& \mathsf{R}\ &
\left|\{\Pi\ \mid\ \Pi(j_1,\ldots,j_m) \in J'\}\right|
\end{eqnarray*}
where $\Pi$ ranges over permutations
of $m$-tuples (observe that if $(j_1,\ldots,j_m)$
has duplicates then several permutations 
will yield the same tuple).
With 
\[
s = \left| \{i \in \fromtoset{1}{m}\ \mid\ j_i \in J\} \right|
\]
we have
\[
\left|\{\Pi\ \mid\ \Pi(j_1,\ldots,j_m) \in J \times \fromtoset{1}{n} \times \ldots \times 
\fromtoset{1}{n} \}\right| = s \cdot (m-1)!
\]
We conclude that to establish our goal,
it suffices to show
\begin{equation}
\label{goal_cor2gen}
s \cdot (m-1)!\ \ \mathsf{R}\ \
\left|\{\Pi\ \mid\ \Pi(j_1,\ldots,j_m) \in J'\}\right|.
\end{equation}
Proposition~\ref{prop:gen-corr_xyz} therefore follows from 
Lemmas~\ref{goal_cor2neg} and
\ref{goal_cor2pos} below.

\begin{lemma}
\label{goal_cor2neg}
Assume that condition~\ref{gen-negcorr} of Proposition~\ref{prop:gen-corr_xyz} holds. 
Then 
\[
\left|\{\Pi\ \mid\ \Pi(j_1,\ldots,j_m) \in J'\}\right|\
\geq\ s \cdot (m-1)!
 \]
\end{lemma}
\begin{proof}
If $J = \emptyset$, the claim is trivial as $s=0$,
so assume that there exists $u \in J$.

Observe that for $j \notin J$ there exists one $i \in \fromtoset{1}{m}$
such that 
\[
A_{k_i}(i) < f_j(i,a_i)  
\]
and that $i$ is unique
for assume that also $w \in \fromtoset{1}{m}$ with $w \neq i$ is such that
$A_{k_w} < f_j(w,a_w)$;
from $u \in J$ we have
$A_{k_i}(i) \geq f_u(i,a_i)$ and
$A_{k_w}(w) \geq f_u(w,a_w)$,
implying
$f_u(i,a_i) < f_j(i,a_i)$ and
$f_u(w,a_w) < f_j(w,a_w)$
which because $w \neq i$ contradicts Condition~\ref{gen-negcorr}.

We shall now show how to construct permutations $\Pi$
such that $\Pi(j_1,\ldots,j_m) 
= (u_1,\ldots,u_m) \in J'$.
This will be the case if for all 
$w \in \fromtoset{1}{m}$ we have
\[
A_{k_w}(w) \geq f_{u_w}(w,a_w)
\]
which will hold if for all $i \in \fromtoset{1}{m}$ we have
\[
A_{k_{\Pi(i)}}(\Pi(i)) \geq
f_{u_{\Pi(i)}}(\Pi(i),a_{\Pi(i)})
=
f_{j_i}(\Pi(i),a_{\Pi(i)})
\]
We infer:
\begin{itemize}
\item
If $i$ is such that $j_i \notin J$, we know from the above
that any value of $\Pi(i)$ except one will do.
\item
If $i$ is such that $j_i \in J$, any value of $\Pi(i)$ will do.
\end{itemize}
To place the $m - s$ values of $i$ where $j_i \notin J$,
we thus have at least 
$(m-1) \cdot (m-2) \cdot \ldots \cdot (s+1) \cdot s$ options;
to place the remaining $s$ values of $i$ where $j_i \in J$,
we have $s!$ options.

The total number of possible permutations is thus at least
$(m-1) \cdot \ldots \cdot s \cdot s! = s \cdot (m-1)!$,
yielding the claim.
\end{proof}

\begin{lemma}
\label{goal_cor2pos}
Assume that condition~\ref{gen-poscorr} of Proposition~\ref{prop:gen-corr_xyz} holds. 
Then 
\[
\left|\{\Pi\ \mid\ \Pi(j_1,\ldots,j_m) \in J'\}\right|\
\leq\ s \cdot (m-1)!
\]
\end{lemma}
\begin{proof}
If $s = m$, the claim is obvious (as $m \cdot (m-1)! = m!$ 
is the total number of permutations).
Otherwise, there exists $w$ in $\fromtoset{1}{m}$ such that $j_w \notin J$;
Condition~\ref{gen-poscorr} allows us to assume that $w$ is chosen
such that if $j_i \notin J$
for $i \in \fromtoset{1}{m}$
then $j_w \prec j_i$ or $j_w = j_i$.
Because $j_w \notin J$ there must exist $v \in \fromtoset{1}{m}$ such that
\[
  A_{k_v}(v) < f_{j_w}(v,a_v) 
\]
and we infer that for all $i \in \fromtoset{1}{m}$ with $j_i \notin J$
we have (because $j_w \prec j_i$ or $j_w = j_i$)
\[
  A_{k_v}(v) < f_{j_i}(v,a_v).
\]
Now assume that $\Pi$ is such that $\Pi(j_1,\ldots,j_m) 
= (u_1,\ldots,u_m) \in J'$.
Then, by definition of $J'$,
\[
A_{k_v}(v) \geq f_{u_v}(v,a_v)
\]
and from the above we infer that 
if $i \in \fromtoset{1}{m}$ is such that $u_v = j_i$ then $j_i \in J$.
There are thus at most $s$ choices for the $i$ that $\Pi$ should associate
$v$ with. For each such choice, there are at most $(m-1)!$
possible choices for the remaining $m-1$ positions, yielding the claim.

\end{proof}
\end{proof}

\fi

\end{document}